\documentclass[aps,prd,twocolumn,superscriptaddress,nofootinbib]{revtex4}
\usepackage[T1]{fontenc}
\usepackage{lmodern}
\usepackage{amsmath}
\usepackage{amssymb}			
\usepackage{cancel}
\usepackage{siunitx}
\usepackage{enumitem}
\usepackage{multirow}
\usepackage{booktabs}     

\usepackage{graphicx}
\usepackage[above]{placeins} 
\usepackage[usenames]{xcolor}

\usepackage{hyperref}

\begin{document}

\title{Radiation transport in dynamical spacetimes via spherical harmonics}

\author{Erik Wessel}
\affiliation{Department of Astronomy, University of Arizona, Tucson, AZ}

\author{Vasileios Paschalidis}
\affiliation{Departments of Astronomy and Physics, University of Arizona, Tucson, AZ}

\date{\today}

\begin{abstract}
  We present a new method for directly solving the frequency-integrated radiation transport equations in dynamical spacetimes based on spherical harmonic decompositions.
  Our scheme generalizes the $FP_N$ approach, previously developed in flat space, to arbitrary spacetimes by introducing new operators that account for the red-shifting and ray-bending effects.
  The latter are derived via the spin-weighted spherical harmonic formalism.
  This generalized $FP_N$ system is solved by a highly efficient finite-volume scheme employing a custom Riemann solver, which we implement in the Einstein Toolkit.
  In this paper we confine our focus to the vacuum regime, which is challenging for $FP_N$ schemes owing to negative intensity artifacts that arise there.
  We devise a novel adaptive pre-limiter that guarantees the satisfaction of the weak energy condition at little computational expense.
  We also identify optimal filtering parameters that minimize the activity of the pre-limiter while keeping the filtering opacity low.
  A suite of original convergence tests are developed and performed to verify the performance of this code under the full set of local non-inertial coordinate effects.
  Beam propagation and self-convergence tests are also carried out in non-inertial and dynamical coordinates as well as a black hole spacetime, and the robustness of our scheme is demonstrated.
  By developing this radiation transport method, we aim to bring the natural efficiency advantages of a spherical harmonic-based approach to the rigorous astrophysical modeling challenges of numerical relativity.
\end{abstract}


\maketitle

\section{Introduction\label{section:intro}}
In strongly gravitating astrophysical systems modeled by numerical relativity simulations, the heating of matter to high temperatures is a common feature.
When the radiation produced by hot matter can propagate enough to escape or be re-absorbed it can transport substantial amounts of energy and momentum in the process, greatly influencing the dynamics and presenting a formidable challenge for realistic simulations. This is the case for many commonly studied astrophysical settings. The impact of photon radiation on accretion disks has long been an area of analytical study~\cite{abramowicz_foundations_2013,abramowicz_accretion_2014} and numerical investigation~\cite{hirose_radiation-dominated_2009,jiang_thermal_2013,zhang_radiation_2025,zhang_radiation_2026}.
Accretion onto binary black holes is far less studied, and requires methods that work with a dynamically changing spacetime. 
Neutrino radiation is known to play a crucial dynamical role in supernovae~\cite{bethe_revival_1985,mezzacappa_physical_2020}, as well as binary neutron star post-merger evolution~\cite{shibata_merger_2019,fernandez_delayed_2013,metzger_red_2014,perego_neutrino-driven_2014,just_comprehensive_2015,wu_production_2016,lippuner_signatures_2017,siegel_three-dimensional_2017,radice_dynamical_2016,foucart_impact_2016,bauswein_systematics_2013,collins_3d_2023}, affecting the observable properties of the resulting kilonova~\cite{metzger_kilonovae_2019}.
The neutrinos in such systems may also undergo rapid flavor transformations~\cite{volpe_neutrinos_2024,richers_neutrino_2021}, further complicating their dynamics.
To model these dynamical spacetime systems realistically, radiation feedback must be accounted for.

The impact of radiation on many astrophysical systems can be approximated by simple cooling or leakage schemes~\cite{rosswog_high-resolution_2003,paschalidis_merger_2011,deaton_black_2013,neilsen_magnetized_2014}.
However, a model of the movement of radiation through space is necessary to simulate radiative heating and feedback effects.
Moment-based methods, such as two moment M1 schemes, have a long history in numerical relativity and are popular due to their simplicity and computational efficiency~\cite{shibata_truncated_2011}.
Unfortunately, such methods depend on cutting off the infinite hierarchy of moment equations~\cite{thorne_relativistic_1981} by assuming a closure, and, although well-motivated choices exist~\cite{minerbo_maximum_1978,smit_closure_2000}, such closures are not physically valid in all cases~\cite{chan_class_2011}, resulting in inaccuracies in the absence of spherical symmetry outside the optically thick limit (see e.g. Figure 4 of~\cite{foucart_monte_2018} for the case of crossing beams).
In addition, fast flavor transformations and the neutrino-annihilation mechanism for GRBs~\cite{kawaguchi_neutrino_2025} depend sensitively on information about the angular distribution which such methods do not accurately model~\cite{akaho_comparative_2025}.

To solve radiation transport without such approximations, a pioneering approach in numerical relativity has been to use Monte Carlo methods~\cite{foucart_implementation_2021,foucart_monte-carlo_2020}.
In addition to being relatively straightforward to develop, methods based on random sampling are a natural choice for equations with high-dimensional domains.
However, they are not without some serious drawbacks.
Chief among these is the presence of statistical noise, which poses challenges when such schemes are coupled to deterministic hydrodynamics.
Techniques exist to ameliorate these issues somewhat~\cite{foucart_implementation_2021}, and hybrid moment-Monte Carlo schemes have also been put forward as potential remedies~\cite{foucart_monte_2018,izquierdo_guided_2024}, but the only guaranteed way to resolve these problems at present is to reduce noise by increasing the number of samples significantly, which can come at impractical computational costs (e.g. Section 5.3 of~\cite{davis_radiation_2012}).

These challenges motivate solving the radiation transport equations directly, via a deterministic method in which the intensity distribution over phase space is stored and evolved.
The lack of sampling noise means hydrodynamic coupling is straightforward.
In addition, direct transport schemes more reliably resolve the intensity distributions at each point~\cite{foucart_neutrino_2023,foucart_difficulty_2025}, and the convergence with increasing parameter count can be more rapid than the $\mathcal{O}(N^{-1/2})$ convergence of Monte Carlo.
The main difficulty comes from the high dimensionality of the phase space.
Three momentum and three position coordinates at each moment in time result in a 6+1 dimensional problem, so the number of parameters needed to store the intensity distribution increases rapidly with resolution.

A common approximation is to evolve a frequency integrated, or ``gray'', intensity, thereby eliminating one dimension.
Since radiation particles are assumed to move at approximately the speed of light, the movement of radiation energy can be computed exactly in  vacuum without any frequency information.
When matter interaction is dominated by scattering processes with little dependence on frequency~\cite{jiang_iron_2016}, so calculations using only frequency-averaged quantities can still be accurate.
Even when matter interactions that have a substantial dependence on energy are dominant, there are often physical arguments that can be used to estimate the radiation spectrum and compute the frequency-averaged interaction effects, keeping the error of the ``gray approximation'' manageable~\cite{foucart_post-merger_2015}.
Finally, a set of gray transport schemes can be coupled together to produce a full frequency-dependent solver, so developing an efficient gray radiation transport solver is a first step to tackling the full problem.

Even with the gray approximation, direct radiation transport can be computationally expensive.
Successful schemes must represent angular intensity patterns efficiently: for astrophysical simulations, there are presently gray direct transport codes that do this via a finite set of sample rays, as well as ones that work via finite angle discretizations, for dynamical spacetimes~\cite{olsen_general-relativistic_2025,zhu_finite-solid-angle_2026}, \textit{static} curved spacetimes~\cite{white_extension_2023,wallace_direct_2025,akaho_multidimensional_2021,asahina_numerical_2020}, and flat space~\cite{jiang_algorithm_2014,chang_time-dependent_2020,ohsuga_numerical_2016,weih_beyond_2020,jiang_implicit_2021}.
However, spherical harmonic decompositions are a particularly natural choice for radiation transport in astrophysical simulations.
The system of equations derived by decomposing the angular intensity pattern in spherical harmonics are called the $P_N$ equations, and date back to foundational work by Chandrasekhar~\cite{chandrasekhar_radiative_1944-1}.
In the presence of matter, processes that scatter radiation preferentially erode finer angular structure, and this drives the radiation distribution towards patterns that are readily approximated by low-order spherical harmonics.
Thus, the $P_N$ approach has the potential to achieve greater accuracy at lower resolution than ray-based or finite angle approaches.
Due to the rotational invariance of spherical harmonics, the $P_N$ approach is also free from the ``ray-effects'' which afflict ray-based schemes (and finite-angle schemes to a lesser extent).
Additionally, $P_N$ equations are a spectral method in angle, which can in principle achieve spectral convergence for sufficiently smooth angular dependence.
Spectral convergence can also be achieved by ray-based methods when the ray angles are chosen to produce a pseudo-spectral scheme~\cite{chandrasekhar_radiative_1944}, however at any given resolution spherical harmonics are in principle more parameter efficient, and this advantage is most pronounced at low resolutions~\cite{beentjes_quadrature_2015}.
For these reasons the $P_N$ approach promises to unlock greater efficiency than other methods, and many flat space $P_N$ solvers have been implemented~\cite{brunner_two-dimensional_2005,olson_alternate_2012,radice_new_2013,sun_asymptotic_2015,palanque_higher_2026}.

However, astrophysical simulations also contain regions of relative vacuum, where the scattering processes that make spherical harmonic decompositions favorable are largely absent.
In vacuum regions, the $P_N$ equations experience well-documented difficulties~\cite{olson_alternate_2012,radice_new_2013,garrett_eigenstructure_2016,olson_positivity_2019,olson_stretched_2020,xu_positive_2021,plumridge_data-driven_2025}.
These issues are fundamentally due to the tendency of free-streaming radiation to evolve into highly collimated distributions, which are too sharp to resolve. Such sharp unresolvable patterns are a challenge for any method with finite angular resolution, but especially for spectral methods for which they induce oscillatory artifacts related to aliasing and Gibbs phenomena.
In the case of the $P_N$ equations, these artifacts can become severe enough to drive the intensity distribution into unphysical configurations dominated by negative intensities.
For spherical harmonic radiation transport to be useful for relativistic astrophysics, the difficulties presented by the vacuum regime must be mitigated.

In this work, we present a novel spherical harmonic radiation transport scheme for dynamical spacetimes designed to overcome the known issues.
We extend the $P_N$ equations to full dynamical spacetimes for the first time, resulting in a set of source operators that we derive using the spin-weighted spherical harmonic formalism.
To overcome the difficulties of the vacuum regime, we rely upon two complementary techniques: passive filtering and adaptive pre-limiting.
Passive filtering schemes\footnote{Data-driven adaptive filtering has also been investigated~\cite{plumridge_data-driven_2025}, however this requires a training set of simulations similar to any that the code will ultimately run.} for the $P_N$ equations that reduce the severity of artifacts have been developed and studied in prior works~\cite{radice_new_2013,frank_convergence_2016}, and the resulting methods are called filtered $P_N$ ($FP_N$).
Adaptive pre-limiting modifies the intensity patterns prior to each timestep in order to prevent unphysical artifacts from emerging~\cite{laiu_positive_2019}.
This technique has previously been successful at preventing negative average intensities from arising in $FP_N$ radiation transport schemes~\cite{xu_positive_2021}, but it has not been brought to a relativistic context.
We develop a more general pre-limiter scheme that is able to guarantee the satisfaction of the full weak energy condition, and can be run with little computational overhead.
By tuning the filter parameters to reduce the amount of artifacts that must be prevented by the limiter, we demonstrate how these two methods work together to deter and prevent unphysical artifacts that have plagued spherical harmonic-based radiation transport in the vacuum regime.

In Section~\ref{sec:rt_eq_formulation} we introduce the radiation transport equation and its spherical harmonic-based formulation that is solved by our code, with full derivations deferred to Appendices~\ref{appendix:rt_eq_derivation} and \ref{appendix:swsh_operators}.
Notational conventions used throughout the paper are also established in this section.
Section~\ref{sec:numerical_method} describes the numerical method, focusing on details unique to this solver: efficient application of source and flux operators (Section~\ref{sec:efficient_ops}), the Riemann solver (Section~\ref{sec:riemann_problem}), filtering prescription (Section~\ref{sec:filtering}), and our novel limiting mechanism that prevents unphysical artifacts (Section~\ref{sec:phys_cond}).
The details of the implementation of this scheme in the Einstein Toolkit~\cite{loffler_einstein_2012} are summarized in Section~\ref{sec:implementation}.
We subject the code to a series of convergence tests described in Section~\ref{sec:convergence_tests}, including a large number of original tests that assess the code's handling of all local non-inertial coordinate effects.
An array of beam-propagation self-convergence tests are presented in Section~\ref{sec:beam_prop_tests} further demonstrating the code's performance in non-inertial coordinates, and Section~\ref{sec:BH_plunge_test} showcases the code operating in a black hole spacetime.
Finally, we conclude in Section~\ref{sec:conclusion} with a discussion of the performance of this method, and an outline of our plans for its future development.
Throughout we adopt geometrized units in which $G=c=1$.

\section{Radiation transport equations in dynamical spacetime\label{sec:rt_eq_formulation}}
In the regimes of interest to this work, radiation may be modeled as a large number of \textit{packets}: particles or groups of particles with well-defined position and momentum\footnote{This assumption holds in the geometric optics limit. This limit is not applicable if packets are poorly localized due to quantum effects, or if the radiation is coherent or the wavelengths are not small compared to other scales in the system. For most realistic astrophysical situations involving photon or neutrino radiation, however, the geometric optics limit is appropriate.}.
If $f$ gives the expected number of packets at each phase space point (the total number of packets multiplied by the one-particle distribution function), this distribution is governed by the Boltzmann equation,
\begin{equation}\label{eq:boltzmann}
  \frac{D f}{d\tau} = C(f).
\end{equation}
$D/d\tau$ is the material derivative with respect to some natural flow of packets through phase space, and the collision operator $C(f)$ accounts for all processes that absorb or emit packets, or scatter them from one momentum to another.

We adopt the following conventions, which are close to those of~\cite{davis_covariant_2020}.
Greek letters denote indices that run from 0--3 (0 corresponds to the time coordinate), while lower-case Latin letter indices run from 1--3.
The coordinates covering the spacetime manifold are $x^\mu$, and at each constant time $t \equiv x^0$ the spatial slice is covered by coordinates $x^i$.
The tangent space at each spacetime point contains all possible four-momentum vectors a packet may have, which we will denote $\mathbf{k}$, with $k^\mu$ being its components in the spacetime coordinate basis.
It simplifies matters greatly to use an orthonormal basis for vectors in the momentum space.
This basis is defined at each point by a tetrad of vectors $\mathbf{e}_{A}$; we will use capital Latin letters that come before ``I'' in the alphabet to denote indexes running from 0--3, while ``I'' and greater will run from 1--3.
In this way, we may use capital Latin indexes to indicate components in the tetrad basis\footnote{Note that we \textit{do not} use abstract index notation in this paper: indexed terms always denote components in the indicated basis, they never stand for general basis-independent geometric objects. When we wish to refer to geometric quantities themselves we will use a bold font and omit indices for the relevant vector space.}.
For example, the components of $\mathbf{k}$ in this basis can be written as,
\begin{subequations}\label{eq:k_tetrad_comps}
  \begin{align}
    k_A &\equiv \mathbf{k} \cdot \mathbf{e}_{A} = k^\mu g_{\mu \rho} e^\rho_{A} = k_\rho e^\rho_{A} \\
    k^A &\equiv \mathbf{k} \cdot \mathbf{e}^{A} = k_\mu \eta^{AB} e^\mu_{B} = \eta^{AB} k_B.\label{eq:k_tetrad_up}
  \end{align}
\end{subequations}
Note that in (\ref{eq:k_tetrad_up}) we implicitly define $\mathbf{e}^A \equiv \eta^{AB} \mathbf{e}_B$.
As shown in (\ref{eq:k_tetrad_comps}), the metric is always the Minkowski metric, $\eta_{AB}$, when expressed in tetrad basis components, and the resulting simplifications are one of the benefits of using it.
Finally, a useful object associated with the tetrad is the Ricci spin connection pseudo-tensor, which is defined as,
\begin{equation}\label{eq:ricci_def}
  \omega^{A}_{BC} = e^{A}_{\mu}e^{\gamma}_{C} \nabla_\gamma e^{\mu}_{B}.
\end{equation}
When all indices are lowered the Ricci spin connection has the property of being anti-symmetric in its first two indices,
\begin{equation}\label{eq:ricci_antisymm}
  \omega_{ABC} = - \omega_{BAC}.
\end{equation}
Where $\omega_{ABC}=\eta_{AD} \omega^D_{BC}$.
For radiation, it is realistic to consider only massless packets\footnote{While photons are  massless, neutrinos are relativistic in astrophysical settings, so that their non-zero (but small) rest masses have negligible impact on their movement, and a massless approximation is entirely appropriate for them too.} which live on the future-directed light cone.
The on-shell condition for these packets is thus,
\begin{equation}\label{eq:on-shell}
  k^\mu k_\mu = k^A k_A = -(k^T)^2 + \delta_{IJ}k^Ik^J = 0.
\end{equation}
So, we can solve for $k^T$ given the three $k^I$ components of momentum.
Therefore, $f$ is a function of six phase-space variables: three position coordinates and three momentum coordinates.
We can choose a better set of momentum coordinates.
Using units where the Planck constant is $h=1$, the frequency, $\nu$, of each packet can be expressed as,
\begin{equation}\label{eq:nu_def}
  \nu = k^T = \sqrt{\delta_{IJ}k^Ik^J}.
\end{equation}
The packet frequency is the frequency measured by an stationary observer in the tetrad frame and serves as a radial coordinate in momentum space.
In the usual way we can construct angular coordinates $\theta$ and $\phi$.
First, for convenience we define a normalized direction vector $\mathbf{n}$,
\begin{equation}\label{eq:n_def}
    \mathbf{n}\equiv\mathbf{k}/\nu
\end{equation}
Then we can define $\theta$ and $\phi$ in terms of the tetrad components of $\mathbf{n}$ as,
\begin{subequations}\label{eq:theta_phi_def}
  \begin{align}
    n^X &= \cos(\phi)\sin(\theta)\\
    n^Y &= \sin(\phi)\sin(\theta)\\
    n^Z &= \cos(\theta).
  \end{align}
\end{subequations}

Finally, rather than solving for $f$, the packet distribution, we are better off expressing everything in terms of the specific intensity distribution, which is defined as,
\begin{equation}\label{eq:spec_I}
  I_\nu \equiv \frac{dE}{dA^\prime dt^\prime d\Omega d\nu},
\end{equation}
where $dE$ is the increment of energy measured by an observer in the tetrad frame, $dt^\prime$ is the increment of time in that frame, $dA^\prime$ an increment of spatial surface area, and $d\Omega \equiv \sin(\theta) d\phi d\theta$.
Physically, $dA^\prime$ corresponds to an increment of area on a spatial surface that is orthogonal to the spatial projection of $\mathbf{n}$ in the tetrad frame, which has components $(0, n^X, n^Y, n^Z)$.
Then, as shown in Appendix~\ref{appendix:rt_eq_derivation},
\begin{equation}\label{eq:f_via_I_def}
  f = \sqrt{-g} \frac{n^t I_\nu}{\nu^3},
\end{equation}
where $\sqrt{-g}$ is the root of the negative metric determinant.

Next, we require that the natural flow of packets in phase space is given by their movement along spacetime geodesics, yielding an explicit formula for the material derivative in (\ref{eq:boltzmann}).
Finally, in this work we are primarily interested in the frequency-integrated radiation transport equations, so rather than $I_\nu$ we want equations that solve for,
\begin{equation}\label{eq:freq_int_intensity}
  I \equiv \int_0^\infty d\nu I_\nu.
\end{equation}
Because we assume the packets move at the speed of light, the energy of each packet does not alter its trajectory, so the equation can be solved exactly in a vacuum for $I$.
When matter is present the matter interaction terms typically depend on frequency, so solving for only the frequency-integrated intensity requires approximations to be made, and this approach is known as the ``gray approximation''.

The full derivation is detailed in Appendix~\ref{appendix:rt_eq_derivation}, the resulting gray radiation transport equation is,
\begin{widetext}
  \begin{equation}\label{eq:rt_partial_grey}
    \begin{split}
      \partial_{\mu}\left( n^{\mu} n^{t} \sqrt{-g} I \right) + \frac{1}{\sin(\theta)}\frac{\partial}{\partial \theta} \left( -\sin(\theta) n^{A}n^{B}\omega^{I}_{AB} \nu e^{\theta}_{I} n^{t} \sqrt{-g} I \right) + \frac{\partial}{\partial \phi} \left( -n^{A}n^{B}\omega^{I}_{AB}\nu e^{\phi}_{I} n^{t} \sqrt{-g} I \right) \\
      = n^{t}\sqrt{-g}(j - \alpha I) - \Gamma^{t}_{\mu \rho} n^{\mu}n^{\rho}\sqrt{-g}I.
    \end{split}
  \end{equation}
\end{widetext}
Here, $j$ is a $\nu$-integrated emission coefficient, and $\alpha$ an intensity weighted absorption coefficient. Both coefficients may vary in space and angle. $\Gamma^t_{\mu \rho}$ is a Christoffel symbol, and,
\begin{subequations}\label{eq:e_omega_def}
  \begin{align}
    \nu e^\theta_{I} &\equiv \begin{cases}
                    \cos{\theta}\cos{\phi}, & (I=X) \\
                    \cos{\theta}\sin{\phi}, & (I=Y) \\
                    -\sin{\theta}, & (I=Z)
    \end{cases} \\
    \nu e^\phi_{I} &\equiv \begin{cases}
                    -\frac{\sin{\phi}}{\sin{\theta}}, & (I=X) \\
                    \frac{\cos{\phi}}{\sin{\theta}}, & (I=Y) \\
                    0, & (I=Z).
    \end{cases}
  \end{align}
\end{subequations}
An important feature of (\ref{eq:e_omega_def}) is that neither term on $\nu$, so Eq.~\eqref{eq:rt_partial_grey} does not either.
The derivation here and resulting equation are in agreement with those of~\cite{davis_covariant_2020}. A very similar equation is solved by the finite solid-angle scheme of~\cite{zhu_finite-solid-angle_2026}, however they exploit a specific choice of tetrad frame to reformulate the equation to evolve slightly different variable than we do here.

\subsection{$P_N$ equations\label{sec:PN_equations}}
The frequency-integrated intensity governed by (\ref{eq:rt_partial_grey}) varies in angle, and here we will use a spectral approach to discretize the angular variation in terms of spherical harmonics.
This $P_N$ approach has a long history~\cite{chandrasekhar_radiative_1944-1,brunner_two-dimensional_2005,radice_new_2013}.
Given a basis of spherical harmonics $\mathcal{Y}_\ell^m$, the variable we wish to evolve, $n^t n^t \sqrt{-g} I$ in (\ref{eq:rt_partial_grey}), can be decomposed in the basis by first extracting the coefficient for each harmonic,
\begin{equation}\label{eq:decomp_notation}
  \left[n^t n^t \sqrt{-g} I \right]_{\ell m} \equiv \int_{S^{2}} \overline{\mathcal{Y}}_\ell^m  n^t n^t \sqrt{-g} I d\Omega,
\end{equation}
where $\overline{\mathcal{Y}}_\ell^m$ is the complex conjugate of $\mathcal{Y}_\ell^m$, and $d\Omega=sin\theta d\theta d\phi$.
The decomposition is then,
\begin{equation}\label{eq:I_decomp}
n^t n^t \sqrt{-g} I = \sum^{\ell_\mathrm{max}}_{\ell=0} \sum^\ell_{m=-\ell} [n^t n^t \sqrt{-g} I]_{\ell m}\mathcal{Y}_\ell^m,
\end{equation}
where in the continuum limit $\ell_{\rm max} \rightarrow \infty$.
In order to derive a system of equations that governs the harmonic coefficients $[n^t n^t \sqrt{-g} I]_{\ell m}$, we plug the decomposition (\ref{eq:I_decomp}) into (\ref{eq:rt_partial_grey}) and then integrate the entire expression to extract the equation governing each spherical harmonic coefficient.
To evaluate these integrals analytically we need to replace all the other terms with their own spherical harmonic decompositions as well, then we may re-express the integrals in terms of the known product decompositions of the spherical harmonics.

However, the dynamical spacetime radiation transport equation (\ref{eq:rt_partial_grey}) possesses a set of $\theta$ and $\phi$ momentum-space derivatives that pose a challenge to this procedure.
These terms, which are not present in the traditional flat space Cartesian case, move intensity packets across momentum space to change their propagation directions, thereby accounting for ray bending effects.
They contain components of momentum-space vectors that point along a momentum-space 2-sphere, which are multiplied by several scalar functions before the divergence of the resulting vector field is taken.
Terms involving vector fields and derivatives on the sphere are poor candidates for spherical harmonic decomposition due to the singular behavior of the $\theta$ and $\phi$ basis vectors at the poles.

The correct mathematical tool whenever spectral decompositions of non-scalar fields on a 2-sphere are desired is the spin-weighted spherical harmonic formalism introduced by~\cite{newman_note_1966}, and further developed by~\cite{eastwood_edth-differential_1982}.
These natural extensions of spherical harmonics to higher rank fields avoid all pathologies, have been developed mathematically to a high level, and have a simple, known product decomposition formula.
Despite being developed in the study of gravitational radiation at asymptotic infinity, they can be applied in much more generic settings~\cite{castillo_spin-weighted_2007}.
To use them, we first define the \textit{spin-basis} on the sphere.
The complex spin-basis vectors are,
\begin{equation}\label{eq:spin_vector_basis}
  m = \sqrt{\frac{1}{2}}\left(\partial_{\theta} + \frac{i}{\sin{\theta}}\partial_{\phi}\right),
\end{equation}
and its complex conjugate, $\overline{m}$.
The spin-basis \textit{forms} are,
\begin{equation}\label{eq:spin_form_basis}
  \sigma = \sqrt{\frac{1}{2}}\left(d\theta - i \sin{\theta}d\phi \right),
\end{equation}
and its complex conjugate, $\overline{\sigma}$.

In this basis, (\ref{eq:e_omega_def}) become,
\begin{equation}\label{eq:e_omega_spin_basis}
  \nu e^{\sigma}_{I} = \begin{cases} \sqrt{\frac{1}{2}}(\cos{\theta}\cos{\phi} + i \sin{\phi}), &(I=X) \\
    \sqrt{\frac{1}{2}}(\cos{\theta}\sin{\phi} - i \cos{\phi}), &(I=Y) \\
    -\sqrt{\frac{1}{2}}\sin{\theta}, &(I=Z),
  \end{cases}
\end{equation}
for one set of components, with the other set, $\nu e^{\overline{\sigma}}_{I}$, given by the complex conjugates of the above (due to the vectors all being real).
The spin-weighted spherical harmonics are denoted $_{s}\mathcal{Y}_\ell^m$, with $s$ being the ``spin-weight'' (a property related to the transformation of these functions under rotations), and the standard (scalar) spherical harmonics correspond to $s=0$.
A pair of differential operators $\dh$ and $\overline{\dh}$,
\begin{subequations}\label{eq:eth}
  \begin{align}
    \dh \eta &\equiv -\sin{\theta}^{s} \left( \partial_{\theta} + \frac{i}{\sin{\theta}}\partial_{\phi} \right) (\eta \sin{\theta}^{-s}) \\
    \overline{\dh} \eta &\equiv -\sin{\theta}^{-s} \left( \partial_{\theta} - \frac{i}{\sin{\theta}}\partial_{\phi} \right) (\eta \sin{\theta}^{s}),
  \end{align}
\end{subequations}
generate the spin-weighted spherical harmonics through the following ``raising'' and ``lowering'' identities,
\begin{subequations}\label{eq:sYlm}
  \begin{align}
    \dh (_{s}\mathcal{Y}_\ell^m) &= \sqrt{(l-s)(l+s+1)}~_{s+1}\mathcal{Y}_\ell^m \\
    \overline{\dh} (_{s}\mathcal{Y}_\ell^m) &= -\sqrt{(l+s)(l-s+1)}~_{s-1}\mathcal{Y}_\ell^m.
  \end{align}
\end{subequations}
Note that, from the above, it can be seen that for any $s$ all spin-weighted spherical harmonics with $\ell < |s|$ are zero and can be ignored.

A useful fact is that a vector field on the sphere will have two spin-basis components, one of which will have spin $s=-1$, and the other $s=1$, which can be decomposed into spin-weight spherical harmonics matching these spins.
If these two components are denoted by $_{1}f$ and $_{-1}f$($= \overline{_{1}f}$, for real $\vec{f}$), the vector divergence is then,
\begin{equation}\label{eq:divergence_via_eth}
  \nabla\cdot\vec{f} = -\sqrt{\frac{1}{2}}(\dh(_{-1}f) + \overline{\dh}(_{1}f)).
\end{equation}

Thus, we can write (\ref{eq:rt_partial_grey}) in terms of spin-basis components and spin-weighted operators,
\begin{widetext}
  \begin{equation}\label{eq:rt_partial_grey_sw}
    \begin{split}
      \partial_{\mu}\left( n^{\mu} n^{t} \sqrt{-g} I \right) - \sqrt{\frac{1}{2}}\left( \dh ( -n^{A}n^{B}\omega^{I}_{AB} \nu e^{\sigma}_{I} n^{t} \sqrt{-g} I) + \overline{\dh} ( -n^{A}n^{B}\omega^{I}_{AB} \nu e^{\overline{\sigma}}_{I} n^{t} \sqrt{-g} I) \right) \\
      = n^{t}\sqrt{-g}(j - \alpha I) - \Gamma^{t}_{\mu \rho} n^{\mu}n^{\rho}\sqrt{-g}I.
    \end{split}
  \end{equation}
\end{widetext}

With the equation expressed as (\ref{eq:rt_partial_grey_sw}) we may now follow the procedure outlined above, first expressing every term as a spin-weighted spherical harmonic decomposition and then integrating to extract the equations governing the coefficient vector $\vec{U} \equiv [n^t n^t \sqrt{-g} I]_{\ell m}$.
The result can be written in standard flux-conservative form as an operator PDE system governing $\vec{U}$,
\begin{equation}\label{eq:rt_standard_flux_cons_form}
  \partial_t (\vec{U}) + \partial_i (\vec{F}^i(\vec{U})) = \vec{S_{ff}}(\vec{U}) + \vec{S_\Gamma}(\vec{U}) + \vec{S}_\mathrm{mat}(\vec{U}).
\end{equation}
$\vec{F}^i(\vec{U})$ are the flux operators, and we refer to $\vec{S}_\mathrm{mat}$, $\vec{S}_\Gamma$, and $\vec{S}_{ff}$ as the \textit{matter}, \textit{Christoffel}, and \textit{fictitious force} source terms, respectively, with the latter arising from the term containing $\dh$ and $\overline{\dh}$ in (\ref{eq:rt_partial_grey_sw}), which has been moved to the right side.
See Appendix~\ref{appendix:swsh_operators} for the full derivation of this equation and exact definitions of all the operators.

As explained in that appendix, we also transform the vector $\vec{U}$ and operators $\vec{F}^i(\vec{U})$, $\vec{S_{ff}}(\vec{U})$, $\vec{S_\Gamma}(\vec{U})$, $\vec{S}_\mathrm{mat}(\vec{U})$ into the \textit{real} spherical harmonic basis, where the \textit{real spherical harmonic} functions are denoted $Y_{\ell m}$ and defined in~\eqref{eq:real_sph_def}.
This has no effect on the form of the equation, but makes the operators and implementation considerably simpler, and trivially ensures the radiation intensity is always real-valued.

The system (\ref{eq:rt_standard_flux_cons_form}) generalizes the standard $P_N$ equations to the case of non-inertial coordinates in fully generic spacetimes.
The operator equation here is similar to one computed in a different physical context and via different methods by~\cite{schween_using_2024}, but rather than particle transport in plasma in non-inertial coordinates, here we are dealing with radiation in the general relativistic regime.

\section{Numerical method\label{sec:numerical_method}}
To solve the radiation transport equation, we use second-order flux-conservative finite-volume method to spatially discretize the operator PDE system (\ref{eq:rt_standard_flux_cons_form}) with explicit time evolution performed via the method of lines to facilitate straightforward coupling with other PDE systems in numerical relativity simulations.
This overall approach to solving flux-conservative PDE system is standard, so we focus on the details unique to our equations, which include the need to evaluate operators acting on spherical harmonic coefficient vectors efficiently, and the need for an appropriate Riemann solver in order accurately estimate fluxes between cells.
In addition, we develop unique filtering and limiting schemes for these equations, which stabilize the evolution, reduce artifacts, and prevent the most problematic errors.

\subsection{Efficient implementations of the operators\label{sec:efficient_ops}}
A beneficial feature of the operators in (\ref{eq:rt_standard_flux_cons_form}) is that they are highly sparse, with the vast majority of their matrix components being exactly zero.
In a generic dynamical spacetime all the operators will vary with time and position, however, they can be decomposed into a set of fixed operator sub-matrices, each multiplied by time and space-varying coefficients.
Following the method detailed in Appendix~\ref{appendix:swsh_operators}, these operator matrices can be exactly pre-computed, and their non-zero components can be stored and evaluated to machine precision at runtime.
This significantly reduces the computational complexity of the implementation.
The number of components in $\vec{U}$ for a given choice of $\ell_\mathrm{max}$ is $N \equiv (\ell_\mathrm{max} + 1)^2$, and multiplying a dense $N \times N$ matrix by $\vec{U}$ would normally require $\mathcal{O}(N^2) = \mathcal{O}(\ell_\mathrm{max}^4)$ floating-point multiplication operations.
However, the number of non-zero cells in the operator sub-matrices is very small, and in fact scales as $\mathcal{O}(N) = \mathcal{O}(\ell_\mathrm{max}^2)$ for all operators.
Since the non-zero cells are pre-computed, we can easily perform only the necessary multiplications, evaluating all the operators in a time that scales as $\mathcal{O}(N) = \mathcal{O}(\ell_\mathrm{max}^2)$, which is the most efficient scaling possible.

Rotating a spherical harmonic decomposition an angle $\beta$ about the $Z$ axis can be straightforwardly calculated in $\mathcal{O}(\ell_\mathrm{max}^2)$ operations by applying an operator $\mathbf{R}_{z,\ell}(\beta)$ to each orbital $\ell$,
\begin{equation}
\label{eq:r_zl_matrix}
\mathbf{R}_{z,\ell}(\beta)_{mm^\prime} = \delta_{m m^\prime} \cos(-m \beta) + \delta_{-m m^\prime} \sin(-m \beta).
\end{equation}
To rotate about other axes we employ the highly efficient rotation algorithm developed by~\cite{pinchon_rotation_2007}.
The core of this algorithm is a method of performing coordinate swap operations: parity-reversing transformations that effectively swap the value of the pattern at every point with coordinates $(X, Y, Z)$ on the unit ball with the value at corresponding point $(X, Z, Y)$.
Such operations are dense for complex spherical harmonics, but become highly sparse in the real spherical harmonic basis we use.
The variant of the algorithm of~\cite{pinchon_rotation_2007} implemented in this code, described in~\cite{lessig_efficient_2012} as the 'Pinchon Vector' method, can apply these swaps extremely efficiently, scaling as $\sim \ell_\mathrm{max}^2$ for resolutions up to about $\ell_\mathrm{max} \approx 10$, and $\mathcal{O}(\ell_\mathrm{max}^3)$ thereafter (Figure 3 of~\cite{lessig_efficient_2012}).
In this way, we can rotate a decomposition about the $Y$ axis by first applying a $Y-Z$ swap, then rotating about the new $Z$ axis, and then applying a second $Y-Z$ swap.
To apply a general rotation, we simply compute its Euler angles in the $Z-Y-Z$ convention, and then apply these rotations sequentially.

The efficiency of the coordinate swaps allow some of the sub-operators in the source terms to be more efficiently implemented as compositions of coordinate swaps with other operators, despite the less efficient asymptotic scaling, below about $\ell_\mathrm{max} \approx 15$.
But the most beneficial use of the efficient rotation algorithm is for the flux operators.
Using a pair of rotations, we can do all flux calculations in a rotational frame where the cell-normal direction for the given face is aligned with the $Z$-axis of the spherical harmonics.
In this way we simplify the geometry of the Riemann problem that needs to be solved for each flux, resulting in a straightforward 1D calculation, as described in Section~\ref{sec:riemann_problem}.
For a more detailed discussion of how the rotation algorithm of~\cite{pinchon_rotation_2007} is implemented in our code, and the ways it is used to make the operators more efficient, see Chapter 6 of~\cite{wessel_numerical_2026}.

\subsection{Riemann problem and solution\label{sec:riemann_problem}}
Although ideal radiation packets all travel at the same speed, when the RT equation is formulated as an operator PDE (\ref{eq:rt_standard_flux_cons_form}), the flux-conservative system that results has a wide range of eigenmodes that propagate at different speeds, corresponding to radiation patterns moving at different angles.
The system is therefore highly dispersive, and in practice it may also exhibit sharp discontinuities. 
To solve it, we use finite-volume techniques that ensure energy conservation, and employ a Roe-type Riemann solver to compute accurate cell-boundary fluxes.
This approach to solving the classical $P_N$ equations was developed by~\cite{brunner_riemann_2000}; here we will summarize the approach together with the modifications necessary to bring it into the dynamical spacetime setting.

Finite volume solvers evolve cell-averaged values of $\vec{U}$, updating them each timestep by summing the net fluxes for each cell boundary, averaged over the $\Delta t$ time interval.
For a cell boundary normal to the $z$-direction, which we may choose to be at $z=0$ without loss of generality, the average net flux from $t=0$ to $t=\Delta t$ is,
\begin{equation}
    \label{eq:flux_integral_noeval}
    \frac{1}{\Delta t} \int^{\Delta t}_{0} dt \vec{F}^z(\vec{U}(0,t)).
\end{equation}
To evaluate this, we need an accurate estimate of $\vec{U}(z,t)$ for this time period in the vicinity of the $z=0$ boundary.

Due to the aforementioned dispersion and discontinuities, the naive choice of $\vec{U}(0,t) \approx \vec{U}(0,0)$ results in a poorly behaved and slowly converging numerical scheme.
A better approximation is to solve the 1D Riemann problem near the boundary for the initial data at $t=0$, and use that to compute \eqref{eq:flux_integral_noeval}.
Since we only evolve cell averages, it is natural to consider piece-wise constant initial data around the cell boundary,
\begin{equation}\label{eq:riemann_init_val}
  \vec{U}(z,0) =
  \begin{cases}
    \vec{U}_L &\text{if } z < 0\\
    \vec{U}_R &\text{otherwise.}
  \end{cases}
\end{equation}
$\vec{U}_L$ and $\vec{U}_R$ are the values immediately to the left and right of the boundary.
These are computed from a set of average cell values to the left and right of the boundary, respectively, via a reconstruction algorithm.
In the tests in this paper we use monotonized-central reconstruction, which is second-order accurate in $\Delta x$, but other methods can be used.

Since $\vec{U}$ only varies along the $z$-direction, we can express equation~\eqref{eq:rt_standard_flux_cons_form} (with its source terms consolidated) as,
\begin{subequations}
    \label{eq:rt_z_only_form}
    \begin{align}
    \partial_t (\vec{U}(z,t)) + \partial_i(\vec{F}^i(\vec{U}(z,t))) &= \vec{S}(\vec{U}(z,t)) \\
    \partial_t (\vec{U}(z,t)) + \frac{\partial \vec{F}^z}{\partial \vec{U}}\partial_z \vec{U}(z,t)) &= \vec{S}(\vec{U}(z,t)) - {\partial_i \vec{F}^i}|_{\vec{U}(z,t)} \label{eq:rt_z_only_line2} \\
    &\equiv \vec{G}(\vec{U}(z,t)).
    \end{align}
\end{subequations}
In line \eqref{eq:rt_z_only_line2} $\partial_i \vec{F}^i |_{\vec{U}(z,t)}$ are the gradients at fixed $\vec{U}(z,t)$, so any contributions that arise indirectly through gradients of $\vec{U}(z,t)$ are not included.
To first order in $\Delta t$ we can approximate the update of $\vec{U}$ predicted by \eqref{eq:rt_z_only_form} as,
\begin{equation}
    \label{eq:first_order_rt}
    \Delta \vec{U} = \frac{\partial \vec{F}^z}{\partial \vec{U}} \frac{\Delta t}{\Delta z} (\vec{U}_L - \vec{U}_R ) + \Delta t \vec{G}(\vec{U}(0,0)).
\end{equation}
The ratio $\Delta t/\Delta z$ is the CFL factor, a fixed number no greater than $0.5$ that doesn't change with resolution.
${\partial \vec{F}^z}/{\partial \vec{U}}$ is related to the speed of the eigenmodes (as will be shown subsequently), and is therefore of order 1 or less.
$\vec{G}$ contains the matter interaction source $\vec{S}_\mathrm{mat}$, the geometric source terms $\vec{S}_{ff}$ and $\vec{S}_\Gamma$, and the gradients of $\vec{F}^i$ at fixed $\vec{U}$.
The latter terms are all proportional to the gradients of the metric (via the Christoffel symbols) and the gradients of the tetrad vectors.
In order for the metric and tetrad to be well-resolved, their gradients must be such that, $\partial \mathbf{g}, \partial \mathbf{e}_{A} \ll 1/\Delta x$, and so the same condition can be assumed of all terms in $\vec{G}$ except $\vec{S}_\mathrm{mat}$.

The timescale of matter interactions can be extremely short, so the magnitude of $\vec{S}_\mathrm{mat}$ can greatly exceed $1/\Delta x$, leading to these source terms being \textit{stiff}.
These stiff terms can be handled separately via operator splitting: each timestep, an implicit numerical method can compute the portion of the update due to the the matter interaction terms alone, and this can be combined with an update computed only from the other terms with an explicit method.
For this reason we ignore $\vec{S}_\mathrm{mat}$ in this work and focus on the vacuum case, where these stiff matter source terms are absent.

Since the remaining terms obey $\vec{G} \ll 1/\Delta x \approx 1/\Delta t$, the extra power of $\Delta t$ in \eqref{eq:first_order_rt} renders the $\vec{G}$ term negligible as $\Delta t \rightarrow 0$, so we can justifiably drop it.
The 1D Riemann problem that must be solved becomes,
\begin{equation}\label{eq:riemann_problem}
  \partial_t(\vec{U}(z,t)) + \partial_z(\vec{F}^z(\vec{U}(z,t))) \approx 0,
\end{equation}
with initial data given by \eqref{eq:riemann_init_val}.

The approach of Roe is then linearize the flux operator.
However, our flux operator is already linear in $\vec{U}$, so we can simply compute,
\begin{equation}\label{eq:jacob_operator_exact}
  \overleftrightarrow{\mathbf{A}} \equiv \frac{\partial \vec{F}^z(\vec{U})}{\partial \vec{U}} = \frac{\partial \overleftrightarrow{F}^z \cdot \vec{U}}{\partial \vec{U}} = \overleftrightarrow{F}^z = \frac{\overleftrightarrow{n^z}}{n^t}.
\end{equation}
$\overleftrightarrow{n^z}$ is an operator on spherical harmonic vectors that captures the effect of multiplying the angular pattern described by coefficients $\vec{U}$ by the angle-varying values of $n^z$ (see Appendix~\ref{appendix:swsh_operators}).
Then \eqref{eq:riemann_problem} is,
\begin{equation}\label{eq:roe_riemann_problem}
  \partial_t\vec{U}(z,t) = -\overleftrightarrow{\mathbf{A}} \cdot \partial_z \vec{U}(z,t).
\end{equation}
Given the eigenvalues $\lambda_{(p)}$ and eigenvectors $\vec{K}_{(p)}$, where $p$ is their index, the solution to the Riemann problem is,
\begin{equation}\label{eq:roe_riemann_problem_solution}
  \vec{U}(z,t) = \sum_p \vec{K}_{(p)}
  \begin{cases}
    \vec{U}_L \cdot \vec{K}_{(p)} & \text{if } z < \lambda_{(p)}t\\
    \vec{U}_R \cdot \vec{K}_{(p)} & \text{otherwise.}
  \end{cases}
\end{equation}
And the flux integral is\footnote{A Roe-type Riemann solver typically uses the linearized problem to compute corrections to the average flux, rather than computing the left and right-moving fluxes directly, as we do. However, since our flux operators really are linear, there is no accuracy lost by computing the full left and right-going fluxes and then combining them.},
\begin{equation}\label{eq:flux_time_integral_eval_final}
  \begin{split}
  \frac{1}{\Delta t}\int^{\Delta t}_0 dt \vec{F}^z(\vec{U}(0,t)) &=
                                                                                  \sum_{\lambda_p > 0} \lambda_{(p)} \vec{K}_{(p)} (\vec{U}_L \cdot \vec{K}_{(p)})\\
    &+ \sum_{\lambda_p < 0} \lambda_{(p)} \vec{K}_{(p)} (\vec{U}_R \cdot \vec{K}_{(p)}).
  \end{split}
\end{equation}

The primary challenge with determining the eigenvalues and eigenvectors is that $n^z$ does not have a perfectly fixed form; it varies depending on the tetrad components. 
It is defined as $n^z = n^{A} e^z_{A} = 1 e^z_{T} + n^I e^z_{I}$.
To simplify the angular variation of $n^z$, we apply an aligning rotation to it.

By definition $e^z_{I} = \partial_z \cdot \mathbf{e}_I$, so these are the components of the $z$ basis vector in the tetrad basis.
With these we can compute a rotation $\mathcal{R}$ that takes us into a new basis, $I^\prime$, in which $\partial_z$ is parallel to the positive $Z^\prime$-axis.
This rotation requires only two Euler angles (the third being 0), which are,
\begin{subequations}
    \begin{align}
        \beta &= \mathrm{atan2}(-e^z_Y, e^z_X) \\
        \gamma &= \mathrm{atan2}\left(-\sqrt{(e^z_X)^2 + (e^z_Y)^2}, e^z_Z\right),
    \end{align}
\end{subequations}
where $\mathrm{atan2}(y,x)$ computes an angle compatible with $\arctan(y/x)$ but resolved to the appropriate quadrant.
$\mathcal{R}$ is then performed by applying $\mathbf{R}_{z,\ell}(\beta)$ followed by $\mathbf{R}_{y,\ell}(\gamma)$ to each orbital $\ell$, as described in Section~\ref{sec:efficient_ops}.

Then $n^z/n^t$ can be expressed as,
\begin{equation}\label{eq:flux_operator_decomp}
  \frac{\overleftrightarrow{n^z}}{n^t} = \mathcal{R}^{-1}\frac{e^z_{T} \overleftrightarrow{\mathbf{1}} + e^z_{Z^\prime} \overleftrightarrow{n^Z}}{e^t_{T}} \mathcal{R}.
\end{equation}
If we assume $\vec{K}$ is an eigenvector of $\overleftrightarrow{n^Z}$, then $\overleftrightarrow{n^Z} \cdot \vec{K} = \lambda \vec{K}$.
If we apply $\vec{K}$ to (\ref{eq:flux_operator_decomp}), we get,
\begin{equation}\label{eq:flux_eigenvalue_decomp}
  \begin{split}
  \left( \frac{e^z_{T} \overleftrightarrow{\mathbf{1}} + e^z_{Z^\prime} \overleftrightarrow{n^Z}}{e^t_{T}} \right) \cdot \vec{K} &= \frac{e^z_{T} \overleftrightarrow{\mathbf{1}} \cdot \vec{K} + e^z_{Z^\prime} \overleftrightarrow{n^Z} \cdot \vec{K}}{e^t_{T}} \\
                                                                                                                                       &= \frac{e^z_{T} + e^z_{Z^\prime} \lambda }{e^t_{T}} \vec{K}
  \end{split}
\end{equation}
So $\vec{K}$ is also an eigenvector of $\mathcal{R} (\overleftrightarrow{n^z}/n^t) \mathcal{R}^{-1}$, but with its eigenvalue changed to be $\lambda^\prime \equiv (e^z_{T} + e^z_{Z^\prime} \lambda )/ e^t_{T}$.
We can see that the mode speeds get multiplied by factors determined by the tetrad, and that they are shifted by $e^z_{T}/e^t_{T}$, which is the speed at which the cell boundary is sweeping through space relative to the tetrad frame.
The eigenvectors of $\overleftrightarrow{n^z}/n^t$ are given by $\mathcal{R}^{-1}\vec{K}$.

We have now reduced the problem to determining the eigenstructure of $n^Z$.
This was worked out previously by~\cite{brunner_riemann_2000} when developing the $P_N$ method for flat space and non-relativistic settings.
For a detailed account of this derivation in the context of our solver, see Chapter 5 of~\cite{wessel_numerical_2026}.

In most $P_N$ schemes, a modification is made to (\ref{eq:flux_time_integral_eval_final}) in order to suppress modes with zero speed.
These stationary modes, which vanish in the $\ell_\mathrm{max} \rightarrow \infty$ limit, have been shown to be responsible for failures of the $P_N$ equations to have a unique solution in highly symmetric steady-state settings; more generally, for even $\ell_\mathrm{max}$ they cause pile-ups of ``stalled'' radiation packets near sources, and these artifacts only decay away at the slow rate of $\mathcal{O}(\ell_\mathrm{max}^{-1/2})$~\cite{garrett_eigenstructure_2016}.
A successful way of dealing with them has been to replace all $\lambda_{(p)}=0$ eigenvalues in (\ref{eq:flux_time_integral_eval_final}) with a small, non-zero value $\pm\lambda_0$, which produce a diffusion term that naturally dissipates such modes~\cite{brunner_two-dimensional_2005,radice_new_2013}.
As long as $\lambda_0 \rightarrow 0$ as $\ell_\mathrm{max} \rightarrow \infty$, the convergent limit of the equations is preserved under this modification, but the problematic ``stalling'' artifacts are now suppressed.

However, the eigenspectrum of our dynamical spacetime generalization of the $P_N$ system can differ radically from the traditional form, as we have just shown.
We need a way of modifying eigenvalues to prevent zero-speed modes that naturally generalizes to the case where eigenvalues may be smoothly shifted due to the motion of the coordinates. 
This spurs the invention of a concept we call \textit{eigenvalue filtering}: in (\ref{eq:flux_time_integral_eval_final}) we replace the all $\lambda_{(p)}$ in the right-moving flux sum (which depend on $\vec{U}_L$) with $f(\lambda_{(p)})$, and all $\lambda_{(p)}$ in the left-moving flux sum (which depend on $\vec{U}_R$) with $-f(-\lambda_{(p)})$, where $f$ is our eigenvalue filter function.
To preserve the convergent limit, a good eigenvalue filter must have the following properties,
\begin{enumerate}
  \item $f(\lambda \approx 0) \approx \lambda_0/2$, where $\lambda_0>0$ is the magnitude of the minimum non-zero eigenvalue of $n^Z$ at the given band limit\footnote{The eigenvalues of $n^Z$ are symmetric about zero, with each positive eigenvalue having a corresponding negative partner of opposite sign, so we could equivalently choose $\lambda_0$ to be the magnitude of the maximum non-zero non-positive eigenvalue.}.
  \item Once $\lambda \gtrapprox \lambda_0$, $f(\lambda) \approx \lambda$ very quickly.
  \item Likewise, Once $\lambda \lessapprox -\lambda_0$, $f(\lambda) \approx 0$ very quickly, while ensuring $f(\lambda) \geq 0$ everywhere.
  \item $f(\lambda) - f(-\lambda) = \lambda, \forall \lambda$.
\end{enumerate}
In this way, we replicate the old practice of enforcing a minimum eigenvalue magnitude $\lambda_0$, but more naturally handle the generic cases where eigenvalues are near zero but not exactly zero.
The second and third conditions ensure that the eigenvalues of the modes of greatest velocity will not be substantially altered, which allows the CFL stability conditions based on the mode propagation velocities to hold in the presence of eigenvalue filtering.
The final condition guarantees that the convergent limit is not altered.

Empirically, we have found that smoother choices of $f$ perform better and suppress artifacts, and at present we use,
\begin{equation}
  \label{eq:eigenvalue_filter_softplus_matchmin}
f(\lambda) = \frac{\lambda_0}{2 \ln(2)} \ln\left( 1 + 4^{\lambda / \lambda_0} \right).
\end{equation}
This filter is based on the softplus function, and smoothly diffuses away modes as their velocities approach zero, while remaining accurate elsewhere.

With eigenvalue filtering the flux integral \eqref{eq:flux_time_integral_eval_final} is computed as,
\begin{equation}\label{eq:flux_time_integral_eval_filtered}
  \begin{split}
  \frac{1}{\Delta t}\int^{\Delta t}_0 dt \vec{F}^z(\vec{U}(0,t)) &=
       \sum_{\forall\lambda_p} f(\lambda_{(p)}) \vec{K}_{(p)} (\vec{U}_L \cdot \vec{K}_{(p)})\\
    &- \sum_{\forall \lambda_p} f(-\lambda_{(p)}) \vec{K}_{(p)} (\vec{U}_R \cdot \vec{K}_{(p)}).
  \end{split}
\end{equation}

\subsection{Filtering prescription\label{sec:filtering}}
The standard $P_N$ scheme suffers from oscillatory aliasing artifacts and Gibbs phenomena that can produce unphysical negative intensity regions that  converge away slowly with $\ell_\mathrm{max}$.
A solution that has been found to work very well in practice is to apply a simple linear filter within each time step in order to dampen the oscillations, mitigating this issue.

The approach to filtering we use was first developed by~\cite{radice_new_2013}.
The idea is to apply rotationally invariant linear filtering that becomes increasingly strong for $\ell$ near $\ell_\mathrm{max}$, but to do so in such a way that the resulting scheme converges to a PDE system at finite $\ell_\mathrm{max}$ as $\Delta x \rightarrow 0$, while also recovering the RT equations as $\ell_\mathrm{max} \rightarrow \infty$.
This filtered modification of the $P_N$ approach is called an $FP_N$ scheme.

Our $FP_N$ system generalizes the method of~\cite{radice_new_2013}, the simplest way to describe it is to begin with the $\Delta x \rightarrow 0$ limit.
The desired effect of filtering is to cause coefficients in higher $\ell$ orbitals to decay with increasingly short characteristic timescales.
These timescales can be given by a function $\tau_{\ell_\mathrm{max}}(\ell)$.
Then we can introduce the following filter operator to the right-hand side of (\ref{eq:rt_standard_flux_cons_form}),
\begin{equation}
\label{eq:filter_op}
\vec{f}(\vec{U}) \equiv \mathrm{diag}(-1/\tau_{\ell_\mathrm{max}}(\ell)) \cdot \vec{U} = - \frac{[n^t n^t \sqrt{-g} I]_{\ell m}}{\tau_{\ell_\mathrm{max}}(\ell)}.
\end{equation}

Since $\vec{f}(\vec{U})$ is not naturally part of (\ref{eq:rt_standard_flux_cons_form}), its introduction contributes to the overall error, despite the fact that it makes aliasing artifacts and Gibbs phenomena less severe.
In order to maintain consistency, $\vec{f}(\vec{U})$ must go to 0 as $\ell_\mathrm{max} \rightarrow \infty$, and the rate at which it does will bound the convergence order of the resulting scheme~\cite{frank_convergence_2016}.
This is ensured by the requirement that $1/\tau_{\ell_\mathrm{max}}(\ell) \rightarrow 0$ for each given $\ell$ as $\ell_\mathrm{max} \rightarrow \infty$\footnote{Note that the while $1/\tau_{\ell_\mathrm{max}}(\ell)$ must go to 0 for every finite $\ell$, it is nonetheless possible for $1/\tau_{\ell_\mathrm{max}}(\ell^\prime)$ to remain non-zero when $\ell^\prime$ is a sequence that also goes to $\infty$ as $\ell_\mathrm{max}$ does, e.g. $\ell^\prime \approx 0.9 \ell_\mathrm{max}$.}.

The filter operator (\ref{eq:filter_op}) constructed this way satisfies both the properties desired.
However, for the filter to be effective, it must also be the case that $\tau_{\ell_\mathrm{max}}(\ell) \rightarrow 0$ as $\ell \rightarrow \ell_{\mathrm{max}} + 1$.
Therefore, we will only consider families of $\tau_{\ell_\mathrm{max}}(\ell)$ such that for $\chi \in [0, 1]$, then $\tau_{\ell_\mathrm{max}}(\chi (\ell_{\mathrm{max}}+1)) \rightarrow \tilde{\tau}(\chi) \rightarrow 0 $ as $\chi \rightarrow 1$.
In other words, for higher $\ell$ the $\tau$ should behave like a function of $\chi$ that goes to zero as the band limit is reached.

This causes difficulty implementing (\ref{eq:filter_op}), since the operator will be extremely stiff for orbitals near $\ell_\mathrm{max}$, and explicit integration methods will require extremely small timesteps for numerical stability.
To remedy this, consider a case in which all operators in (\ref{eq:rt_standard_flux_cons_form}) can be neglected compared to (\ref{eq:filter_op}),
\begin{subequations}\label{eq:filter_dominated_eq}
  \begin{align}
    \partial_t (\vec{U}) &= \vec{f}(\vec{U}) \\
    \partial_t ([n^t n^t \sqrt{-g} I]_{\ell m}) &= - \frac{[n^t n^t \sqrt{-g} I]_{\ell m}}{\tau_{\ell_\mathrm{max}}(\ell)}.
  \end{align}
\end{subequations}
The solution will be,
\begin{equation}
\label{eq:filter_dominated_soln}
[n^t n^t \sqrt{-g} I]_{\ell m}(t) = e^{-t / \tau_{\ell_\mathrm{max}}(\ell)} [n^t n^t \sqrt{-g} I]_{\ell m}(0).
\end{equation}
From (\ref{eq:filter_dominated_soln}) we can deduce the following filter operation to be applied after each timestep in the discrete case,
\begin{equation}
\label{eq:discrete_filter_op}
\vec{U} \mapsto e^{-\Delta t / \tau_{\ell_\mathrm{max}}(\ell)} \vec{U}.
\end{equation}
This is equivalent to the filtering operation introduced in~\cite{radice_new_2013}, and in the continuum limit (\ref{eq:discrete_filter_op}) does indeed produce (\ref{eq:filter_op}).
By computing the effect of the filtering separately in this way all numerical issues caused by small values of $\tau_{\ell_\mathrm{max}}(\ell)$ are avoided.
In our scheme, we apply (\ref{eq:discrete_filter_op}) to every time integration sub-step, with appropriate reductions in the effective $\Delta t$, allowing us to effectively handle (\ref{eq:filter_op}) via a type of operator splitting.

There are many potential choices for $\tau_{\ell_\mathrm{max}}(\ell)$.
For example, the filters used by~\cite{radice_new_2013} would be,
\begin{equation}
\label{eq:radice_filter_family}
\tau_{\ell_\mathrm{max}}(\ell) = \frac{1}{\beta_f \left| \ln{\left(\sigma{\left(\frac{\ell}{\ell_\mathrm{max} + 1}\right)}\right)}\right|},
\end{equation}
where $\sigma$ are some family of smooth, monotonically decreasing functions such that $\sigma(0) = 1$, $\sigma(1) = 0$, and $\beta_f$ is a filtering strength parameter.

In the present implementation, we use a type of filtering that we have empirically found to more effectively reduce aliasing and Gibbs artifacts, particularly the type of unphysical artifacts discussed in Section~\ref{sec:phys_cond},
\begin{equation}
  \label{eq:beam_forming_filter_family}
  \begin{split}
    \tau_{\ell_\mathrm{max}}(\ell) = &\left(\frac{(\ell_\mathrm{max} + 1)}{\ell_1}\right)^m \frac{T_f}{\left((\ell/\ell_1)^{m/k} + (\ell/\ell_1)^{n/k} \right)^k} \\
    &\times \left(1 - \left( \frac{\ell}{\ell_\mathrm{max} + 1}\right)^p \right).
                                   \end{split}
\end{equation}
This function is a broken power law in which $\tau$ falls off as $\ell^{-n}$ for $\ell$ below $\ell_1$ and $\ell^{-m}$ above (with the sharpness of the transition determined by $k$), multiplied by a factor that ensures $\tau$ goes to zero at $\ell = \ell_\mathrm{max} + 1$ (with the steepness of this cutoff determined by $p$).
The parameter $T_f$ controls the overall strength of the filtering (greater values are weaker), $m$ controls the order at which the error due to filtering converges to zero as $\ell_\mathrm{max} \rightarrow \infty$, and the $\ell_1$ and $n$ parameters are set so that $n < m$ and $\ell_1 \approx 1-2$, causing filtering of the lowest $\ell$ to be stronger than it would be for a simple power law of order $m$.
By comparing beam propagation tests, we have found the following settings to be particularly effective at suppressing artifacts: $m=2$, $n=0.5$, $p=4$, $k=0.7071$, and $\ell_1=1.5$, so these values are used for all tests in this paper.
The optimal values for $T_f$ will be discussed in Section~\ref{sec:pos_lim_tests}.
Note that by construction $\tau_{\ell_\mathrm{max}}(0) = \infty$, so the filtering does not impact the $\ell=0$ coefficient at all.

As pointed out in~\cite{radice_new_2013}, the optimal choice of filter and filter parameters is fundamentally problem-dependent.
In~\ref{sec:pos_lim_tests} comparisons of performance under different parameter settings are discussed.

\subsection{Physicality condition \& enforcement\label{sec:phys_cond}}
In general\footnote{The exception is in the limit of strong filtering. Negative intensity artifacts are prevented in this limit, but the filter term now dominates the others in (\ref{eq:rt_standard_flux_cons_form}) and so the $FP_N$ scheme fails to accurately solve the radiation transport problem.}, passive filtering alone can not guarantee that negative intensity artifacts will never arise in an $FP_N$ evolution.
However, not all negative intensity artifacts are a problem.
Consider a pattern on the sphere, $U(\theta, \phi)$.
The operator $P_L$ is defined as the projection to the set of patterns with all $U_{\ell m} = 0$ for $\ell > L$,
\begin{equation}
  \label{eq:P_L_def}
  \begin{split}
    P_L U(\theta, \phi) &= P_L \big(\sum_{\ell=0}^{\infty} \sum_{m=-\ell}^\ell U_{\ell m} Y_{\ell m}(\theta, \phi) \big) \\
    &\equiv \sum_{\ell=0}^{L} \sum_{m=-\ell}^\ell U_{\ell m} Y_{\ell m}(\theta, \phi).
  \end{split}
\end{equation}
Note that here we must overtly use real spherical harmonics, $Y_{\ell m}$, described in Appendix~\ref{appendix:swsh_operators}.
Decompositions must be purely real for non-negativity to be a meaningful property, and using $Y_{\ell m}$ makes this manifest.
In general, even if $U \geq 0$ everywhere, there will still be some points where $P_L U < 0$, for finite $L$.
Artifacts of this sort are not problematic because the coefficients $U_{\ell m}$ for $\ell \leq L$ are still consistent with a non-negative pattern $U$.

However, as the coefficients $U_{\ell m}$ governed by the $FP_N$ system evolve the solution can diverge from the true RT equation due to the finite band limit $\ell_\mathrm{max}$.
Eventually $U_{\ell m}$ configurations can arise that are not consistent with \textit{any} non-negative pattern $U(\theta, \phi)$.
Such configurations of $U_{\ell m}$ are \textit{unphysical}.

For robustness, our scheme is therefore equipped with a mechanism to detect and prevent the most problematic type of unphysical configurations.
The condition we impose was developed by~\cite{shirdhonkar_non-negative_2005}.
Consider the operator $P_L U P_L$ for any arbitrary pattern $U$.
The product decomposition of spherical harmonics connects to the quantum mechanical rules for angular momentum addition, and this makes it intuitive that the result of multiplying $P_{L_1} f$ by $P_{L_2} g$ will lie in the range of $P_{L_1 + L_2}$.
From this, we can see that $P_L U P_L$ will depend only on $U_{\ell m}$ such that $\ell \leq 2L$, and so it can be written as a matrix in the spherical harmonic basis for $\ell \leq L$ that depends only on the $\ell \leq 2L$ coefficients of $U_{\ell m}$.
It was proven by~\cite{shirdhonkar_non-negative_2005} that,
\begin{equation}
\label{eq:proven_implication}
P_L U P_L \prec 0 \implies \min{U} < 0,
\end{equation}
where $\min U$ is the minimum value of pattern $U$, and $\prec 0$ indicates that the matrix is negative-definite.
In addition, they conjecture that,
\begin{equation}
\label{eq:conjecture_implication}
P_L U P_L \succeq 0 \implies \min{U} \geq 0.
\end{equation}
$\succeq 0$ indicates that matrix is positive semi-definite.

These conditions are trivial when $L=0$: this is just the requirement that the $\ell=0$ coefficient be non-negative.
When it is negative, the average value of $U$ is negative, and therefore cannot be consistent with any non-negative pattern.
However, $U_{00}$ corresponds to the average intensity measured in the tetrad frame, and so enforcing $U_{00} \geq 0$ would not be a robust condition for a relativistic setting in which highly boosted frames can be physically relevant.

Therefore, we consider the $L=1$ case,
\begin{equation}
\label{eq:physicality_condition}
P_1 U P_1 \succeq 0
\end{equation}
In Appendix~\ref{appendix:wec_proof}, we prove that regardless of the status of Eq.~(\ref{eq:conjecture_implication}), Eq.~(\ref{eq:physicality_condition}) implies the satisfaction of the \textit{weak energy condition} (WEC) by the radiation stress-energy tensor.
The WEC ensures that the average radiation intensity measured by \textit{every} timelike observer is non-negative--a critical requirement for realistic matter interactions, and an important property obeyed by realistic classical radiation in general relativity~\cite{martin-moruno_classical_2017}.

To check (\ref{eq:physicality_condition}) we simply construct the matrix $P_1 U P_1$ from the 9 $U_{\ell m}$ coefficients with $\ell \leq 2$, as shown in formula (\ref{eq:Pl_U_Pl_L1_mat}), and determine weather it is positive semi-definite via Sylvester's criterion.
Cells that fail to pass this check after a time sub-step can be corrected by adding intensity or zeroing out the cell entirely.

To prevent our numerical evolutions from producing configurations that violate (\ref{eq:physicality_condition}) and are therefore unphysical, we turn to a \textit{pre}-limiting approach.
Pre-limiters to ensure physicality were first introduced to the kinetic transport equations~\cite{laiu_positive_2019}, and were applied to the closely related $FP_N$ equations for gray radiation transport shortly thereafter~\cite{xu_positive_2021}.
These pre-limiters work by pre-computing the result of each timestep for $U_{00}$ given both the unaltered initial pattern, $U$ and a heavily filtered pattern, $\tilde{U}$.
To avoid interference between the cells, this calculation is performed with the in-going fluxes neglected, so each cell is evaluated as though it is the only cell with non-zero intensity.
$\tilde{U}$ is isotropic, and is guaranteed to result in $U_{00} \geq 0$ for the equations in these prior works.
If the timestep with $U$ has $U_{00} < 0$, the linearity of the first-order timestep makes it easy to solve for the linear combination $(1-\sigma)U + \sigma \tilde{U}$ ($\sigma \in (0, 1)$) that brings $U_{00}$ up to 0.
This combination is applied, and then the full timestep is computed, with the result now guaranteed to obey $U_{00} \geq 0$.

The method of~\cite{xu_positive_2021} only enforces $U_{00} \geq 0$ for non-general relativistic $FP_N$ equations, and only works for schemes that use first-order reconstruction for the values of $\vec{U}$ at the cell boundaries.
In our code, we instead settle for an \textit{approximate} pre-limiter that includes only the outgoing fluxes evaluated with first-order reconstruction.
Under these simplifications, filtered patterns $\tilde{U}$ can be constructed that guarantee (\ref{eq:physicality_condition}): perfect isotropy is one, but so are a family of axisymmetric beams with a wide range of average momenta and any orientation.
Considering $(1-\sigma)U + \sigma \tilde{U}$, as $\sigma$ goes from 1 to 0, Sylvester's criteria can be used to show that the first sign that (\ref{eq:physicality_condition}) has failed is the determinant of $P_1 ((1-\sigma)U + \sigma \tilde{U}) P_1$ becomming zero.
Evaluating the determinant reveals it to be a degree 4 polynomial in $\sigma$, so by simply computing it at five sample values of $\sigma$ we can fit it with a Lagrange interpolating polynomial and rapidly numerically solve for the maximum root.
In this way, we determine the linear combination of $U$ with $\tilde{U}$ that is sufficient to ensure (\ref{eq:physicality_condition}), under the simplifying assumptions.
These modifications are applied, and the time substep is then computed.
After the time substep, another check for unphysical cells is performed, and any that are found are corrected: in our implementation cells with positive $U_{00}$ at this stage are filtered towards isotropy, while those with negative $U_{00}$ are zeroed out.

Many choices of $\tilde{U}$ given $U$ are available in our scheme.
In general, $\tilde{U}$ should have its average momentum in the same direction as $U$, but it is often best to reduce the magnitude of this momentum.
In Section~\ref{sec:pos_lim_tests} we study the effect of various choices for the fraction of the original average momentum to retain in $\tilde{U}$.

\section{Implementation in the Einstein Toolkit~\label{sec:implementation}}
We implement our radiation transport code as an extension of the open-source computational infrastructure of the Einstein Toolkit~\cite{loffler_einstein_2012}, a collection of open-source, collaboratively developed software, consisting primarily of modular, inter-operable simulation codes built within the Cactus computational framework.
The full set of software currently included within it can be found at the project website: \url{https://einsteintoolkit.org}.
The Cactus computational framework which allows modules called \textit{thorns} to be defined that provide functionality and make it available to other modules.
Our radiation transport code is implemented as a thorn called \verb|MPn|, a name chosen for its brevity and to highlight the close relationship between our $P_N$-based formalism and the truncated moment-based $M1$ schemes.
The coordinates and grid are defined and parallelized by Einstein Toolkit thorns \verb|CoordBase|, \verb|CartGrid3D| along with the \verb|Carpet| mesh refinement driver (\cite{schnetter_evolutions_2004}).
Our code uses the Toolkit's \verb|MoL| thorn to implements the method of lines algorithm in order to evolve the system over time, and our \verb|MPn| thorn simply registers and schedules its routines to compute the equation right-hand sides within the iteration loop provided by \verb|MoL|.

The spacetime metric needed by the code is provided in terms of the 3+1 ADM variables by the \verb|ADMBase| thorn.
The ADM variables parameterize the metric of any spacetime that admits a spacelike foliation as~\cite{baumgarte_numerical_2010},
\begin{equation}\label{eq:ADM_metric_again}
  ds^2 = -\tilde{\alpha}^2 dt^2 + \gamma_{ij}(dx^i + \beta^i dt)(dx^j + \beta^j dt).
\end{equation}
The $x^i$ are spatial coordinates on each  $t=\mathrm{const.}$ slice, where $t$ is the time coordinate. $\tilde{\alpha}$ is called the lapse function\footnote{Conventionally the lapse is denoted as $\alpha$, but here we use $\tilde{\alpha}$ to avoid confusion with the matter absorbance term in the RT equations.}, $\beta^i$ the shift, $\gamma_{ij}$ the metric of the spatial slices, and $\beta_i = \beta^j \gamma_{ij}$ since the shift is purely spatial.
In addition to the intrinsic curvature captured by the spatial slice metric $\gamma_{ij}$, slices possess extrinsic curvature, represented in the ADM formalism by the tensor,
\begin{equation}
\label{eq:extrinsic_curvature_tensor}
K_{ij} \equiv - \gamma^k_i \gamma^l_j \nabla_k N_l.
\end{equation}
Here $\mathbf{N}$ is the unit normal vector to each slice.

The Christoffel symbols with raised $t$ index can be computed using ADM variables as,
\begin{subequations}\label{eq:Christoffel_symbols}
  \begin{align}
    \Gamma^t_{tt} &= (\partial_t \tilde{\alpha} + \beta^i \partial_i \tilde{\alpha} - \beta^i \beta^j K_{ij})/\tilde{\alpha}\\
    \Gamma^t_{ti} &= \Gamma^t_{it} = (\partial_i \tilde{\alpha} - \beta^j K_{ij})/\tilde{\alpha}\\
    \Gamma^t_{ij} &= -K_{ij}/\tilde{\alpha}.
  \end{align}
\end{subequations}
Note that \verb|ADMBase| provides $\partial_t \tilde{\alpha}$, which is computed from the current spacetime state variables by the spacetime evolution thorn.

We also developed \verb|ID_MPn|, to set the intensity initial data, and \verb|AnalyticMetric| to provide analytically-defined spacetime metrics for testing.

\subsection{Evolution of the tetrad\label{sec:tetrad_evolution}}
To provide the tetrad vectors $\mathbf{e}_{A}$ and Ricci connection coefficients $\omega^I_{AB}$ needed by the radiation transport equations, we have developed a set of new Cactus thorns.
Analogous to \verb|ADMBase| in the Einstein Toolkit, we have created \verb|TetradBase|, which acts as a unified interface for tetrad properties.
Our \verb|MPn| thorn then accesses \verb|TetradBase| to get information about the orthonormal tetrad and its Ricci connection components, without needing any further knowledge about how these are computed.
The initial configuration of the orthonormal tetrad is set by a thorn called \verb|ID_SimpleNormalTetrad|, which computes a suitable initial tetrad everywhere that matches the slice-normal observer frame.
The tetrad is evolved by a thorn called \verb|MetricDrivenTetrad|, which also calculates the Ricci connection coefficients.
These thorns employ the tetrad gauge evolution formalism of~\cite{alcubierre_dirac_2025}, which depends only on the ADM variables provided by Einstein Toolkit's \verb|ADMBase| thorn.

The time tetrad vector is chosen to coincide with the slice normal observers,
\begin{equation}\label{eq:time_tetrad_choice}
  e^\mu_{T} = N^\mu = (1/\tilde{\alpha}, -\beta^i / \tilde{\alpha}).
\end{equation}
This choice of frame guarantees the condition (\ref{eq:tetrad_frame_condition}) which is important for rendering the equations tractable.
Then it follows that,
\begin{equation}\label{eq:space_triad}
  e^i_{I} = E^i_I, e^0_{I} = 0.
\end{equation}
The 3-vectors $\mathbf{E}_I$ are some choice of orthonormal triad in the spatial slice basis.
Such triads are straightforward to construct given the spatial metric, but there are many choices that differ in their orientation at each point.
In our code these are initialized to coincide with the coordinate basis, and then a Grahm-Schmidt orthonormalization procedure is applied using the metric to produce an orthonormal triad.
In terms of the spatial covariant derivatives,
\begin{subequations}\label{eq:spatial_cov_dir}
  \begin{align}
  D_i V^j &= \partial_i V^j + ^{(3)}\Gamma^j_{il}V^l\\
  D_i V_k &= \partial_i V_k - ^{(3)}\Gamma^l_{ik}V_l,
  \end{align}
\end{subequations}
and the 3D Christoffel symbols,
\begin{equation}\label{eq:3d_christoffel}
  ^{(3)}\Gamma^i_{jk} = \frac{1}{2}\gamma^{il}(\partial_k \gamma_{lj} + \partial_j \gamma_{lk} - \partial_l \gamma_{jk}),
\end{equation}
the components of the Ricci spin connection in (\ref{eq:rt_partial_grey}) are,
\begin{subequations}\label{eq:Ricci_connection_with_tetrad}
  \begin{align}
    \omega^I_{TT} &= \delta^{IJ} E^j_J (\partial_{j}\tilde{\alpha})/\tilde{\alpha}\\
    \omega^I_{TJ} &= -\delta^{IK} E^i_K E^j_J K_{ij} \equiv -K^I_J\\
    \omega^I_{JT} &= -\frac{1}{\tilde{\alpha}}\left( E^j_J (\partial_t E_{jI} - \mathcal{L}_{\vec{\beta}}E_{jI}) + \tilde{\alpha} K_{IJ} \right)\label{eq:complicated_connection_term} \\
    \omega^I_{JK} &= \delta^{IL} E^k_K (E_{iL} D_k E^i_J).
  \end{align}
\end{subequations}
Then~\cite{alcubierre_dirac_2025} describes a family of rotational gauge conditions that evolve $\mathbf{E}_I$, parameterized by their difference from Fermi-Walker parallel transport,
\begin{subequations}\label{eq:triad_evolution_gauge}
  \begin{align}
  \partial_t E^m_I &= \mathcal{L}_{\vec{\beta}}E^m_I + \tilde{\alpha} K^m_I + \tilde{\alpha} Q^m_I\\
  &= \beta^j\partial_j E^m_I - E^j_I \partial_j \beta^m + \tilde{\alpha} K^m_I + \tilde{\alpha} Q^m_I.
  \end{align}
\end{subequations}
Different choices of the antisymmetric tensor $Q_{IJ}$ correspond to different rotational gauge conditions.
Applying (\ref{eq:triad_evolution_gauge}) to (\ref{eq:complicated_connection_term}) we get,
\begin{equation}\label{eq:simplified_connection_term}
  \omega^I_{JT} = Q_{IJ},
\end{equation}
eliminating the $\partial_t$ from the components.

For other approaches to radiation transport the choice of the rotational gauge can have significant impact, especially at low resolutions (see e.g.~\cite{white_extension_2023}).
However, spherical harmonics represent rotations exactly at every resolution, so the rotational gauge makes very little difference to our scheme.
We merely need to choose a gauge that behaves sensibly in a wide variety of situations, so we use the metric-driven gauge~\cite{alcubierre_dirac_2025},
\begin{equation}\label{eq:metric-driven_gauge}
  \begin{split}
    Q_{IJ} &= -\frac{1}{2\tilde{\alpha}}\Bigl( E^i_I E^j_J (\partial_i \beta_j - \partial_j \beta_i) \\
    &+ \beta^k (E^i_I D_k E_{iJ} - E^i_J D_k E_{iI}) \Bigr)\\
           &= -\frac{1}{2\tilde{\alpha}}\Bigl( (E^i_I E_{jJ} D_i \beta^j - E_{iI} E^j_J D_j \beta^i) \\
    &+ 2 \beta^k E^K_k \omega^L_{JK} \delta_{IL}\Bigr).
  \end{split}
\end{equation}
This gauge choice is so named because the triad evolution equation simplifies to,
\begin{equation}\label{eq:metric-driven_gauge_evolution}
  \begin{split}
    \partial_t E^i_I &= - \frac{1}{2}E^k_I \gamma^{ij} \partial_t \gamma_{kj} \\
                     &= - \frac{1}{2}E^k_I \gamma^{ij} (-2\tilde{\alpha} K_{kj} + D_k \beta_j + D_j \beta_k).
  \end{split}
\end{equation}

\verb|ADMBase| does not make the inverse spatial metric $\gamma^{ij}$ available, since it is not always calculated.
We therefore compute it from the orthonormal triad via the following identity,
\begin{equation}\label{eq:inverse_metric_from_triad}
  \gamma^{ij} = E^{Ii}E^j_I = E^i_I \delta^{IJ} E^j_J.
\end{equation}

The \verb|MetricDrivenTetrad| thorn numerically evolves the spatial triad evolution equations for the metric-driven gauge with a simple second-order centered finite difference scheme.
To enforce orthonormality of the triad the Gram-Schmidt procedure is applied to it after each time integration substep.
The inner products and norms used in the Gram-Schmidt procedure are computed with the updated spatial metric after each time integration substep is taken, guaranteeing  machine-precision orthonormality.

\section{Convergence tests\label{sec:convergence_tests}}
We perform a number of convergence tests for problems that admit analytic solutions.
Comparing the measured rates of convergence to the expected rates is a robust validation of the numerical methods and their implementation, but for these measurements to be accurate the pre-limiter and post limiters of Section~\ref{sec:phys_cond} must be deactivated.
The performance of the code with the limiters active will be tested in Section~\ref{sec:pos_lim_tests}.
All tests are evolutions on a 3D grid; however, in cases where the solution exhibits exact spatial symmetry the grid widths in the symmetric direction will be just a few cells, which is sufficient to verify that the code correctly captures the symmetry.
In all tests, the tetrad is in the frame of slice normal observers~\eqref{eq:time_tetrad_choice} and evolved with the metric-driven gauge~\eqref{eq:metric-driven_gauge_evolution}.
The initial spatial triad vectors~\eqref{eq:space_triad} are produced by orthonormalizing the coordinate basis vectors, as described in Section~\ref{sec:tetrad_evolution}; the order in which these vectors are orthonormalized will generally determine the rotation of the triad, so we will note what this is in each test.
Aside from tests~\ref{sec:dim_brighten_test} and~\ref{sec:spin_test}, for which the filtering is deactivated, all other tests in this section use the filter~\eqref{eq:beam_forming_filter_family}, with $T_f=1.0$ and $m=2$, $k=0.7071$, $\ell_1=1.5$, $n=0.5$, $p=4$.
Since the focus of this work is on the vacuum free-streaming regime, the emission and absorption coefficients are $j=\alpha=0$, and we defer tests of the radiation matter interaction to future work.

\subsection{Radiation flash in Minkowski coordinates with planar symmetry\label{sec:poly_1d_sol}}
In this basic test, the domain is initialized with a compact ``flash'' of radiation that is evolved in time.
The initial pattern is uniform in angle, and varies only along the $z$ direction,
\begin{equation}
\label{eq:isotropic_1D_flash_ID}
I(t=0, z, \theta, \phi) = I_0 (z).
\end{equation}
The solution at any subsequent time $t > 0$ can be found via reverse ray-tracing,
\begin{equation}
\label{eq:isotropic_1D_flash}
I(t,z,\theta,\phi) = I_0(z - t \cos(\theta)).
\end{equation}
From this we can see that the solution will be uniform in the $x$ and $y$ directions so the problem is effectively 1D.
However, we will still use it to test the full 3D version of the code.

The exact spherical harmonic coefficients of the solution can be derived,
\begin{subequations}\label{eq:flash_solution_sph_amplitudes}
\begin{align}
&I_{\ell 0}(t, z) = \int^\pi_0 d \theta \int^{2\pi}_0 \sin(\theta) d \phi Y_{\ell 0} I_0 (z - t \cos(\theta))\\
&= 2 \pi \int^\pi_0 \sin(\theta) d \theta \sqrt{\frac{2 \ell + 1}{4 \pi}} P_\ell (\cos(\theta)) I_0 (z - t \cos(\theta))\\
&= \sqrt{\pi (2 \ell + 1)} \int^1_{-1} d \mu P_\ell (\mu) I_0 (z - t \mu),
\end{align}
\end{subequations}
with all $m \neq 0$ coefficients zero due to symmetry.
In the last line we have changed the integration variable from $\theta$ to $\mu \equiv \cos(\theta)$.
$P_\ell$ is the Legendre polynomial of degree $\ell$, so the spherical harmonic amplitudes of the solution at finite time are directly related to the decomposition of a region of $I_0(z)$ into Legendre polynomials.
If, in some region of the domain, $I_0(z)$ exactly coincides with a polynomial of degree $d$, then for some range of time there will be a region of the solution with $I_{\ell 0} =0$ for all $\ell > d$.
This makes this problem well suited to testing the convergence of the code with grid resolution $\Delta x$, since the solution contains a region where the error due to the finite $\ell_\mathrm{max}$ is zero if $\ell_\mathrm{max} \geq d$, leaving only the error due to finite $\Delta x$.
We choose the following initial flash pattern,
\begin{equation}\label{eq:poly_flash_ID}
I_0(z) = \begin{cases}
\frac{1}{2\sqrt{\pi}} (1 - (z/R)^2)(1 - P_n(z/R)), |z| \leq R\\
0, \text{ outside.}
\end{cases}
\end{equation}
At time $t$ the solution will be a polynomial of degree $n+2$ in $\mu$ for the region such that $-R \leq z - t \mu \leq R$.
The integrand in (\ref{eq:flash_solution_sph_amplitudes}) is now non-zero only in the range,
\begin{equation}\label{eq:integrand_nonzero_range}
\max{\left(\frac{z-R}{t}, -1\right)} \leq \mu \leq \min{\left(\frac{z+R}{t}, 1\right)}.
\end{equation}
So we can compute the spherical harmonic amplitudes as,
\begin{subequations}\label{eq:poly_flash_sph_amplitudes}
\begin{align}
I_{\ell 0}(z, t) &= \sqrt{\pi(2 \ell + 1)} \int^{\mu_R}_{\mu_L} d\mu P_\ell(\mu)I_0(z - t \mu)\\
\mu_L &= \max{\left(\frac{z-R}{t}, -1\right)}\\
\mu_R &= \min{\left(\frac{z+R}{t}, 1\right)}.
\end{align}
\end{subequations}
At time $t$ the solution will exactly obey the band limit $\ell \leq n+2$ in the region $-R + t \leq z \leq R -t$.

\begin{figure}
\begin{center}
\includegraphics[scale=0.58]{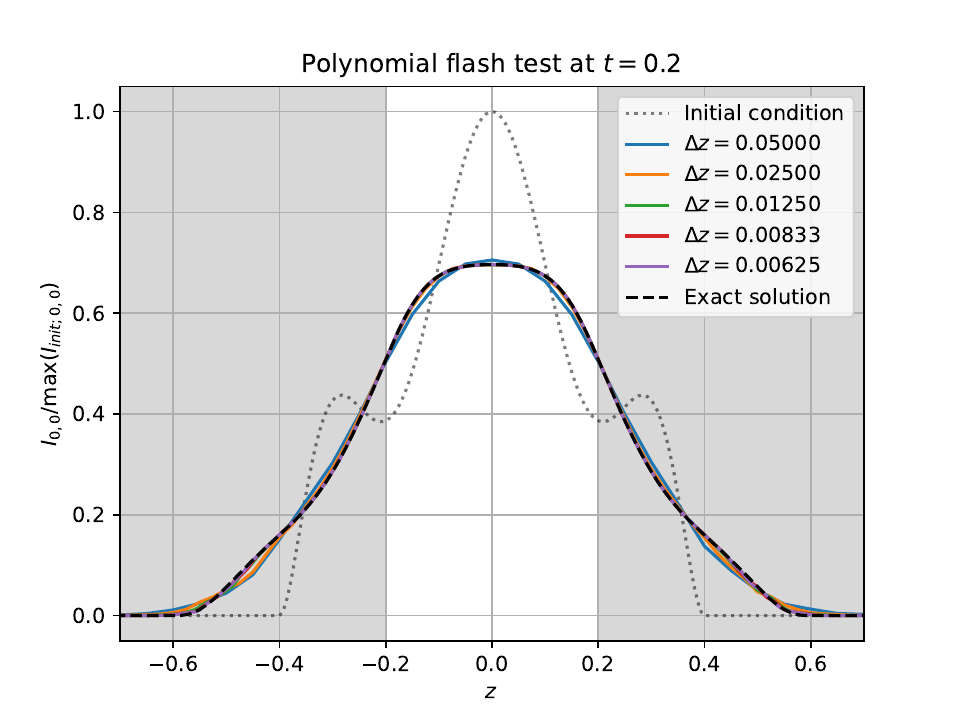}
\caption[Planar flash solution comparison]{The $\ell=0$ profiles of the planar flash test: initial configuration (dotted line), exact solution at $t=0.2$ (dashed line), numerical solutions at $t=0.2$ for range of grid resolutions (colored lines). All numerical simulations computed with $\ell_\mathrm{max} = 17$. The solution in the white region is zero for $\ell > 8$, so there is nearly no angular error there, and this region is where we measure the error in order to track convergence with spatial resolution.\label{fig:polyflash_compare}}
\end{center}
\end{figure}

For this test we choose $n=6$ and $R=0.4$, and evolve from $t=0$ to $t=0.2$, with an angular band limit of $\ell_\mathrm{max} = 17$ and a range of grid resolutions.
The initial $U_{00}$ pattern and numerical solutions at $t=0.2$ are shown in Figure~\ref{fig:polyflash_compare}.
Since $\ell_\mathrm{max} > n+2 = 8$, there will be no angular error at all in $-0.2 < z < 0.2$ at the end of the evolution.
The white region in Figure~\ref{fig:polyflash_compare} indicates this part of the domain, and by computing the error only in this region and excluding the gray regions, we can measure the convergence with spatial resolution.

\begin{figure}
\begin{center}
\includegraphics[scale=0.58]{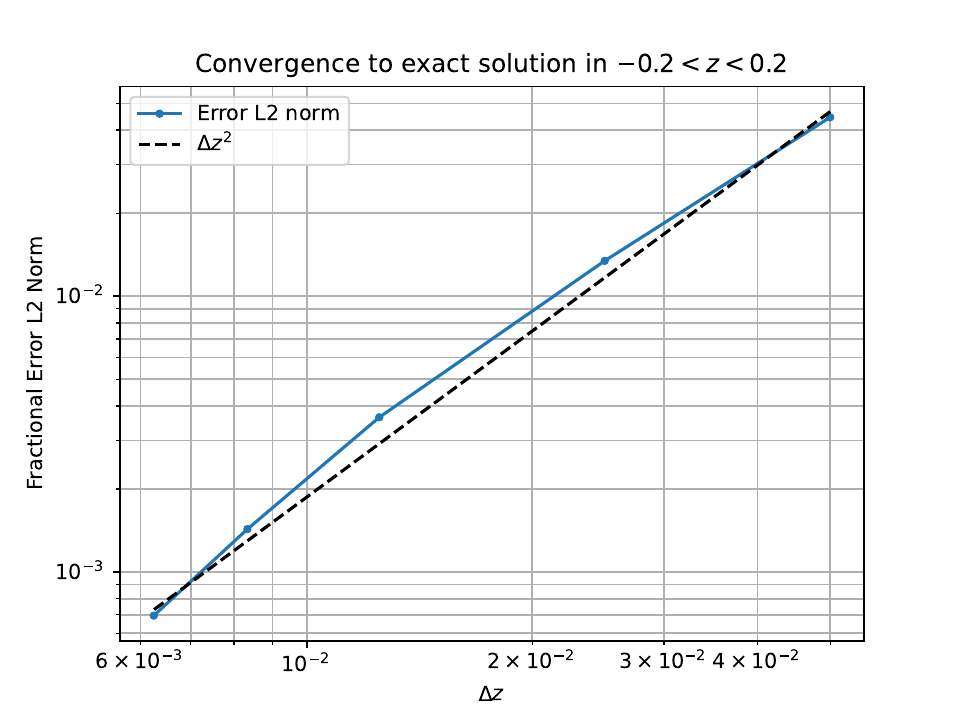}
\caption[Planar flash convergence]{Convergence with spatial resolution. The error is the $L^2$ norm of the difference between the exact and numerical solutions at every position, divided by the overall $L^2$ norm of the exact solution, computed directly with the spherical harmonic coefficients. It is only computed at shared grid points in the white region of Figure~\ref{fig:polyflash_compare}, which is where the error is dominated by grid truncation error since angular error there is nearly zero. The dashed reference line shows expected second-order convergence.\label{fig:polyflash_convergence_test}}
\end{center}
\end{figure}

Figure~\ref{fig:polyflash_convergence_test} plots the error as a function of grid resolution for the central region.
The code converges to second order (the error L2 norm goes as $\mathcal{O}(\Delta x^2)$), as expected for the second-order spatial reconstruction used.

\subsection{Hohlraum test in Minkowski coordinates\label{sec:hohlraum_test}}
\textit{Hohlraum} is a German word for \textit{cavity} or \textit{hollow space}, and the name is given to metal radiation cavities used in experimental physics.
A classic test for radiation transport codes is to simulate a ``hohlraum'' consisting of an infinite planar wall that instantly heats up and begins radiating isotropically into the vacuum~\cite{ryan_mocmc_2020,white_extension_2023},
\begin{subequations}\label{eq:hohlraum_BC}
\begin{align}
I_{0,0}(x_L, t) &= I_0 2 \sqrt{\pi} \\
I_{0,0}(x_R, t) &= 0
\end{align}
\end{subequations}
The exact solution is,
\begin{equation}
\label{eq:hohlraum_solution}
I(x,t,\theta,\phi) = I_0 \Theta(\hat{n} \cdot \hat{x} - x/t),
\end{equation}
where $\hat{n}$ is the unit vector that points in the direction that a ray at $\theta, \phi$ propagates.

\begin{figure}
\begin{center}
\includegraphics[scale=0.95]{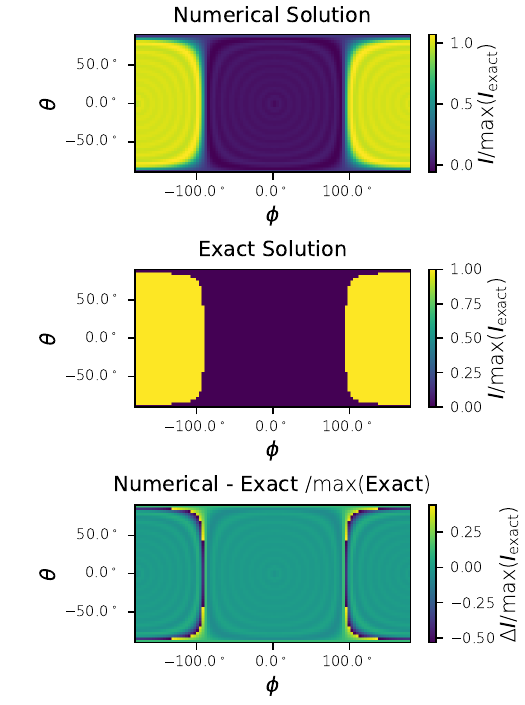}
\caption[Hohlraum solution comparison]{Angular intensity patterns of the numerical solution (top), exact solution (middle), and their difference (bottom) for a representative point in the spatial domain at the final simulation frame for the hohlraum test. The error is dominated by the region near the discontinuities at the edge of the bright region.\label{fig:sharp_hohlraum_compare}}
\end{center}
\end{figure}

Figure~\ref{fig:sharp_hohlraum_compare} is a comparison between the angular patterns of the exact and numerical solution at a point in the spatial domain.
The sharp angular discontinuities in the solution are a challenge for our spectral method, and most of the error is near them.

\begin{figure}
\begin{center}
\includegraphics[scale=0.9]{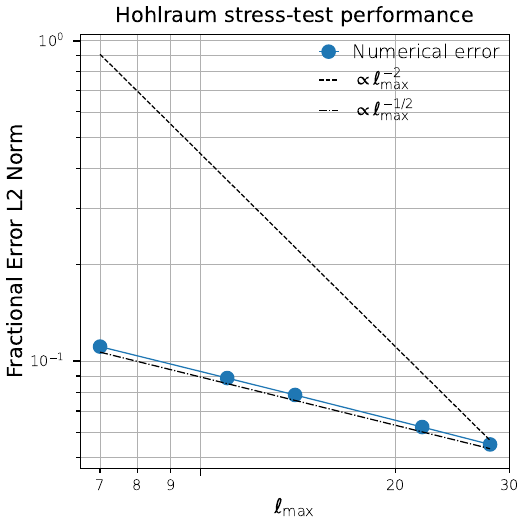}
\caption[Hohlraum convergence]{Plot of the convergence of L2 norm of the error at each angular and spatial point, divided by the L2 norm of the exact solution, as a function of band limit for the hohlraum. The error due to the finite angular resolution dominates. This test does not have an expected asymptotic error bound, the dot-dashed line shows a $-1/2$ power law which approximates the code's performance.\label{fig:sharp_hohlraum_test}}
\end{center}
\end{figure}

Nevertheless, the method remains stable; Figure~\ref{fig:sharp_hohlraum_test} charts the L2 norm of the error, computed from the differences in intensity between the numerical and exact solutions at each angular point, for every spatial point.
The error falls off with increasing angular resolution, albeit at a low rate.
We define the order of angular convergence as the power $p$ such that the part of the error due to finite $\ell_\mathrm{max}$ falls off as $\mathcal{O}(\ell_\mathrm{max}^{-p})$ as $\ell_\mathrm{max} \rightarrow \infty$.
Although the convergence rate bounds in Appendix~\ref{appendix:ang_convergence_bounds} do not apply to the hohlraum solution, as it is not sufficiently regular, empirically the rate of convergence appears to be $p \approx 1/2$.

\subsection{Smoothed hohlraum test in Minkowski coordinates\label{sec:smoothed_hohlraum_test}}
The sharp discontinuities in the hohlraum solution (\ref{eq:hohlraum_solution}) make it a good stress-test of our method, but a poor test of convergence.
To make the solution more regular, we can modify the hohlraum boundary condition (\ref{eq:hohlraum_BC}) for the radiating wall in two ways.
First, we can have the wall emission brightness gradually increase from zero over a finite ``warm-up'' period, $t_w$,
\begin{equation}
\label{eq:smooth_hohlraum_wall}
I_0(t) = \begin{cases} 0, &t<0\\
I_0  {\left(\frac{t}{t_w}\right)}^3 \left(\frac{t}{t_w} \left(\frac{6 t}{t_w} - 15\right) + 10\right), &0 \leq t \leq t_w\\
I_0, &t > t_w.
\end{cases}
\end{equation}
This ensures that the spatial and angular profiles at finite times are not discontinuous.
Second, we can replace the isotropic emission from the wall with an angle-dependent pattern that is brightest in the direction normal to the wall, and smoothly reaches zero intensity for angles parallel to it,
\begin{subequations}\label{eq:smooth_hohlraum_BC}
\begin{align}
I(t, z_L, \hat{n}) &= I_0(t) (3 \mu^2 / (2 \sqrt{\pi})) \\
I(t, z_R, \hat{n}) &= 0.
\end{align}
\end{subequations}
where $\mu = \hat{n} \cdot \hat{z}$.
This ``limb-darkening'' modification ensures that the solution remains smooth at late times as well, when it would otherwise converge to the original hohlraum solution.

The resulting ``smoothed hohlraum'' solution is,
\begin{equation}
\label{eq:smooth_hohlraum_solution}
I(z,t,\mu) = I_0\left(t - \frac{z}{\mu}\right) \left(\frac{3 \mu^2}{2 \sqrt{\pi}}\right) \Theta\left(\mu - \frac{z}{t}\right).
\end{equation}

\begin{figure}
\begin{center}
\includegraphics[scale=0.95]{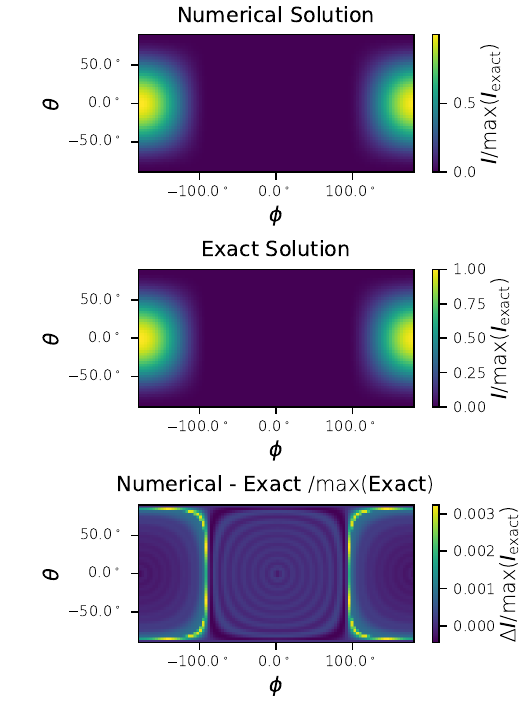}
\caption[Smoothed hohlraum solution]{Angular intensity patterns of the $\ell_\mathrm{max} = 28$ numerical solution (top), exact solution (middle), and their difference (bottom) for a representative point in the spatial domain at the final simulation frame for the smoothed hohlraum test.\label{fig:smoothed_hohlraum_compare}}
\end{center}
\end{figure}

A comparison of the angular intensity patterns of the exact and numerical solutions at a representative spatial point for the highest resolution test is shown in Figure~\ref{fig:smoothed_hohlraum_compare}.
The error is much smaller for this smoother solution.

\begin{figure}
\begin{center}
\includegraphics[scale=0.9]{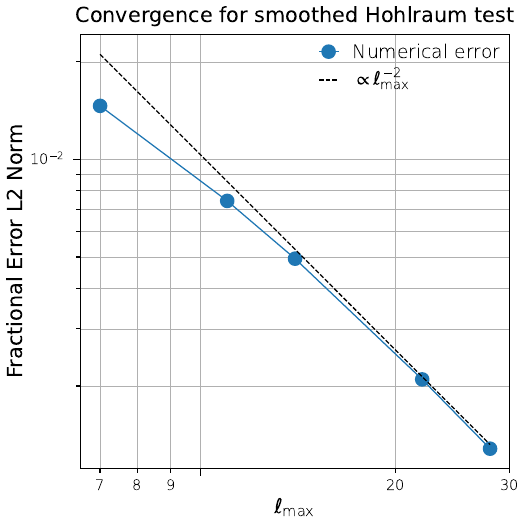}
\caption[Smoothed hohlraum convergence]{Convergence with band limit for smoothed hohlraum test. The dashed line shows the expected second-order convergence rate.\label{fig:smooth_hohlraum_test}}
\end{center}
\end{figure}

In Appendix~\ref{appendix:ang_convergence_bounds} we analyze solution (\ref{eq:smooth_hohlraum_solution}) and estimate a bound on the convergence rate that rises with $\ell_\mathrm{max}$, reaching second order at $\ell_\mathrm{max} \approx 30$, the highest resolution we test.
This is in good agreement with the empirically measured convergence rate shown in Figure~\ref{fig:smooth_hohlraum_test}, which runs from $\ell_\mathrm{max}=7$ to $\ell_\mathrm{max}=28$, and reaches second order for the highest $\ell_\mathrm{max}$.

\subsection{Dilating and contracting time coordinate test\label{sec:dim_brighten_test}}
The previous tests were in Minkowski coordinates: in this setting our method behaves nearly identically to a classic non-relativistic $FP_N$ scheme.
Subsequent tests will involve more general non-inertial coordinate systems, which will test the geometric source and flux terms in (\ref{eq:rt_partial_grey}) that account for local non-inertial coordinate effects.
The ability to remain stable, accurate, and convergent in generic non-inertial coordinate systems is what allows our method to work in dynamical-spacetime.

There is only a small and finite number of independent ways a coordinate system can be locally non-inertial.
The simplest way is when $t$ fails to coincide with the proper times for any family of inertial observers.
Consider Minkowski coordinates, but replace the Minkowski time coordinate $t$ with one of the following two alternatives,
\begin{subequations}\label{eq:new_time_coord}
\begin{align}
t_+ &= \ln(t)\\
t_- &= -\ln(-t).
\end{align}
\end{subequations}
Note that $t_+$ only covers the domain $t > 0$, while $t_-$ only covers $t<0$. This is not a problem as long as we only consider solutions in the valid region for the time coordinate we pick.
Within each domain of validity all ADM variables except for the lapse retain their values from Minkowski coordinates.
The lapse becomes,
\begin{equation}\label{eq:dim_brighten_lapse}
\tilde{\alpha} = \begin{cases} e^{t_+}\\
  e^{-t_-}.
  \end{cases}
\end{equation}
For $t_+$ the lapse grows exponentially: each increment of $dt_+$ corresponds to a greater duration of $t$, so the time coordinate $t_+$ is dilating.
For $t_-$ the reverse is true: the lapse decays exponentially, and each subsequent increment of $dt_-$ corresponds to shorter intervals of $t$, so $t_-$ is contracting.
The non-constant lapses lead to a Christoffel symbol taking on non-zero values in these coordinates,
\begin{equation}\label{eq:resulting_christoffel}
  \begin{split}
    \Gamma^{t_\pm}_{t_\pm t_\pm} &= \frac{\partial_{t_\pm} \tilde{\alpha} + \beta^i \partial_i \tilde{\alpha} - \beta^i \beta^j K_{ij}}{\tilde{\alpha}} \\
    &= \partial_{t_\pm} \ln \tilde{\alpha} = \begin{cases}
+1, (t_+)\\
  -1, (t_-).\end{cases}
    \end{split}
\end{equation}

To test our code's ability to capture this effect, we consider a solution that is trivial in Minkowski coordinates.
Consider (\ref{eq:rt_partial_grey}) in Minkowski coordinates, where we choose $\mathbf{e}_{A}$ to coincide with the Minkowski coordinate basis.
Since the tetrad is inertial, the geometric source terms all vanish.
If the initial intensity pattern is perfectly uniform over all space,
\begin{equation}
\label{eq:CMB_IC}
I(t=0, x, y, z, \theta, \phi) = I_0(\theta, \phi).
\end{equation}
Then plugging this into (\ref{eq:rt_partial_grey}) causes the flux divergence terms to vanish as well.
In the absence of matter interactions the equation simplifies to,
\begin{equation}
  \label{eq:RT_with_spatial_uniformity}
  \partial_t(n^t n^t \sqrt{-g} I) = 0 \implies \partial_t(I) = 0.
\end{equation}
This implies that the static pattern (\ref{eq:CMB_IC}) is a solution to (\ref{eq:rt_partial_grey}) in Minkowski coordinates.

When we transform the time coordinate to the dilating or contracting coordinates (\ref{eq:new_time_coord}), the geometric source terms will no longer be zero due to the non-zero Christoffel symbol (\ref{eq:resulting_christoffel}), so the solution will exponentially dim or brighten in these coordinates, respectively.
Indeed, from (\ref{eq:spec_I}) we can see that when $\mathbf{e}_{A}$ are fixed, $I$ transforms as a scalar under coordinate transformations, so $n^t n^t \sqrt{-g} I$ becomes,
\begin{equation}
\label{eq:dim_brighten_soln}
n^{t_\pm} n^{t_\pm} \sqrt{-g} I = \frac{1}{\tilde{\alpha}} I = \begin{cases} e^{-t_+} I \\
  e^{+t_-} I.
\end{cases}
\end{equation}
So the static solution (\ref{eq:CMB_IC}) transforms into an exponentially decaying or growing one, as expected.

\begin{figure}
\begin{center}
\includegraphics[scale=0.9]{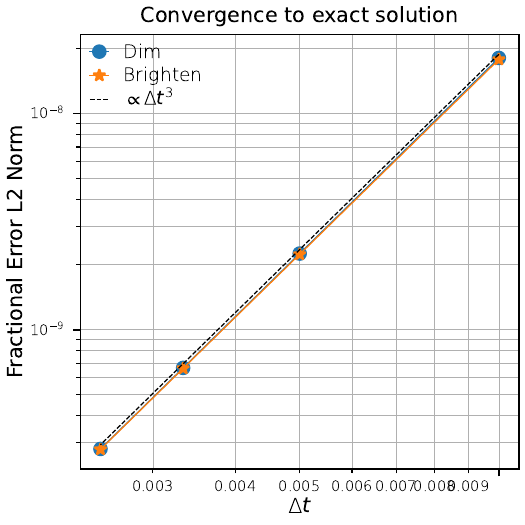}
\caption[Dilating \& contracting time convergence]{Convergence of the time-dilating and time-contracting tests. Dashed reference line shows the expected third-order convergence due to the RK3 time-stepping scheme.\label{fig:dim_brighten_test}}
\end{center}
\end{figure}

For each choice of time coordinate we evolve a $3 \times 3 \times 3$ grid with flat boundary condition, initializing the intensity in each cell to the same random pattern $I_0$ with $\ell_\mathrm{max}=30$, the angular resolution of the test.
Since the pattern $I_0$ is represented exactly with $\ell_\mathrm{max}=30$ we expect to achieve error due to finite angular resolution when the filtering is deactivated, which it is for this test.
Since the domain is perfectly uniform there should be no truncation error due to the grid either.
The only error we expect to see is due to the time integration, which is done with an RK3 scheme, so we expect convergence at third-order in $\Delta t$.
In Figure~\ref{fig:dim_brighten_test}, the error, evaluated after an evolution time of $1.0$, is plotted for both the dilating and contracting time cases as a function of the timestep, showing that the expected convergence order is achieved.

\subsection{Spinning coordinate tests\label{sec:spin_test}}
All the remaining local non-inertial coordinate effects can be tested by devising coordinate systems in which the normal observer frames are non-inertial.
If a non-inertial frame coincides with an inertial frame at a point, then moving away from that point in space or time must cause the non-inertial frame to pick up a transformation relative to the inertial one.
The group of frame transformations is the Lorentz group, which has six generators, and there are four spacetime directions, so there are 24 independent ways for a frame to be locally non-inertial.

Consider first a frame that rotates over time.
It is straightforward to construct a Cartesian coordinate system where the spatial coordinates spin counter-clockwise at angular velocity $\omega$ about a coordinate axis.
In the metric-driven gauge $\mathbf{e}_{I}$ will then rotate with the coordinate basis.
Then the ADM variables are the same as for Minkowski coordinates, except for the shift vectors which become,
\begin{subequations}\label{eq:spin_coord_shift}
\begin{align}
  \text{CCW about }x &\rightarrow \beta^i = (\hphantom{-\omega}0, +\omega z, -\omega y)\\
  \text{CCW about }y &\rightarrow \beta^i = (-\omega z, \hphantom{-\omega}0, +\omega x)\\
  \text{CCW about }z &\rightarrow \beta^i = (+\omega y, -\omega x, \hphantom{-\omega}0).
\end{align}
\end{subequations}
We can transform the static solution of (\ref{eq:RT_with_spatial_uniformity}) into these coordinates simply by rotating the pattern \textit{clockwise} $I_0$ at rate $\omega$ about the chosen axis.

\begin{figure}
\begin{center}
\includegraphics[scale=0.75]{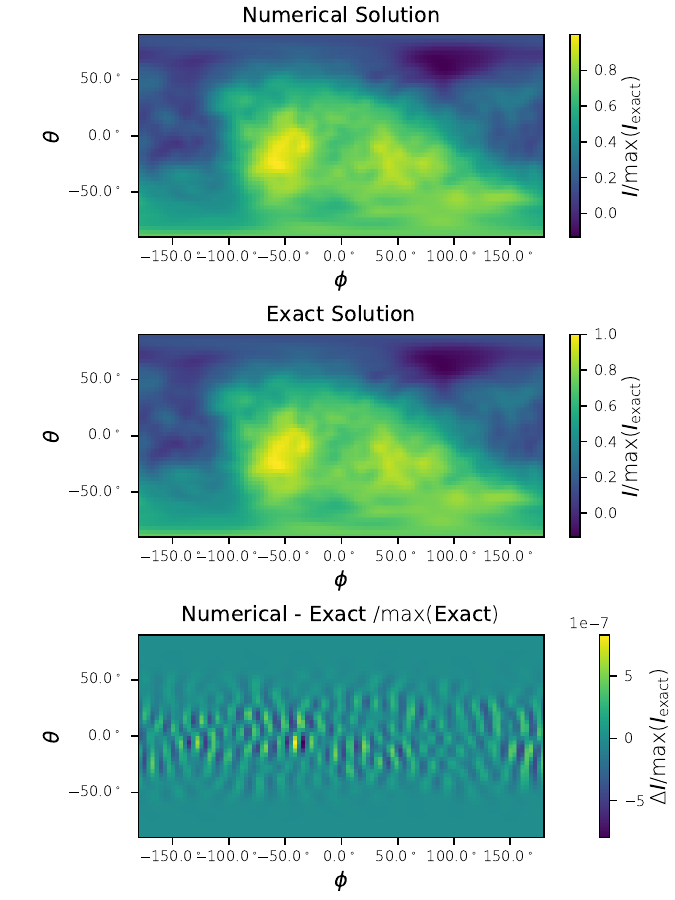}
\caption[Spinning coordinate solution]{Numerical solution (top), exact solution (middle), and difference (bottom) at final simulation frame for coordinates spinning about the $z$ axis at $t=1$ with $\Delta t = 0.0025$ and $\ell_\mathrm{max} = 30$.\label{fig:spin_compare}}
\end{center}
\end{figure}

For each rotation axis, a $3 \times 3 \times 3$ grid is initialized with the same uniform band-limited random pattern $I_0$ and evolved with flat boundary conditions to $t=1$ with $\omega=0.2 \pi$ and $\ell_\mathrm{max}=30$.
Figure~\ref{fig:spin_compare} shows a comparison between the numerical and exact solution at the final time for the highest resolution test.

\begin{figure}
\begin{center}
\includegraphics[scale=0.9]{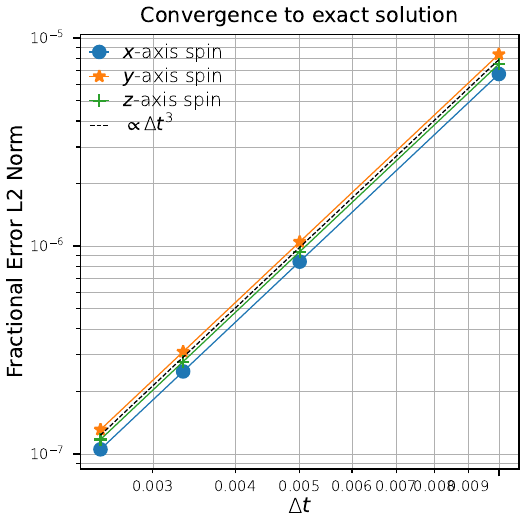}
\caption[Spinning coordinate convergence]{Convergence of spinning coordinate tests. The dashed reference line shows the expected third-order convergence due to the RK3 time-stepping scheme.\label{fig:spin_test}}
\end{center}
\end{figure}

Perfect spatial uniformity once again eliminates any spatial resolution error, and, since spherical harmonic decompositions represent rotations exactly, the error due to finite angular resolution can be zero when filtering is turned off.
Therefore, we deactivate the filtering for this test and expect third-order error due to the RK3 time integration, as in Section~\ref{sec:dim_brighten_test}.
Figure~\ref{fig:spin_test} shows this expected convergence order is attained for all three tests.

\subsection{Rindler coordinate tests\label{sec:rindler_coord_tests}}
To test frames that boost as a function of time, we transform from Minkowski to Rindler coordinates, in which coordinate normal-observers undergo constant acceleration.
Rindler coordinate observers trace out a family of hyperbolic worldlines in Minkwoski coordinates, for acceleration in the $x$ direction these are,
\begin{subequations}\label{eq:rindler_worldlines}
  \begin{align}
    x(w) &= u \cosh(w) \\
    t(w) &= u \sinh(w), \forall u \in (0, +\infty).
  \end{align}
\end{subequations}
The parameter $u$ becomes the Rindler $x$-direction coordinate, the proper time $w$ becomes the Rindler time coordinate, and the $y$ and $z$ coordinates are shared with Minkowski.
Rindler coordinates are only defined on the Rindler wedge of $x > 0$ and $|t| < x$.
The metric becomes,
\begin{equation}
\label{eq:rindler_metric}
g_{\mu \nu} = \mathrm{diag}(-u^{2}, 1, 1, 1).
\end{equation}
So the lapse will be $\tilde{\alpha} = u$.
Relative to the Minkowski normal-observers, the Rindler normal-observers are boosted at a velocity,
\begin{equation}
\label{eq:rindler_time_coord}
\beta = \frac{u^x}{u^t} = \frac{\partial_w x(w)}{\partial_w t(w)} = \frac{\sinh(w)}{\cosh(w)} = \tanh(w).
\end{equation}
Analogous Rindler coordinates can be constructed that accelerate in the $y$ and $z$ directions.

For this code test, we use the fact that time-slice $w=0$ coincides with $t=0$, and $\beta=0$ at this time.
We may therefore impose an equivalent initial condition to (\ref{eq:CMB_IC}) by multiplying $I_0$ by $n^w n^w \sqrt{-g} = 1/u$ to compute the initial $n^w n^w \sqrt{-g} I$ at each grid point on a $3 \times 3$ grid.
To evolve, we choose the boundary conditions such that the spatial derivatives of $n^w \sqrt{-g}I = I$ are zero, imposing spatial uniformity.

Unlike rotations, Lorentz boosts do not respect the band limit, so the error will be dominated by the angular contribution.
We therefore run simulations for a set of angular resolutions ranging from $\ell_\mathrm{max} = 7$ to $\ell_\mathrm{max}=28$.
For these to be comparable the solutions must be the same, so we choose a random initial pattern for $I_0$ that is zero for $\ell > 7$ so that all simulations can resolve it.

\begin{figure}
\begin{center}
\includegraphics[scale=0.95]{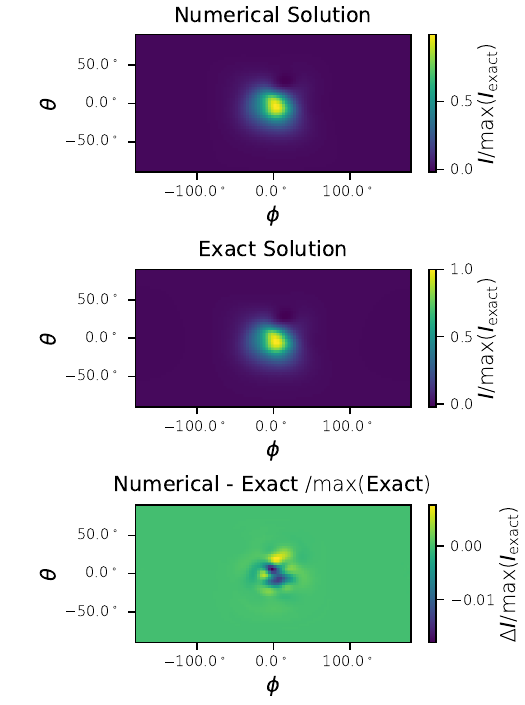}
\caption[Rindler solution]{Numerical solution (top), exact solution (middle), and difference (bottom) at final simulation frame for Rindler coordinates accelerating along the $x$ axis at $w=1$ with $\ell_\mathrm{max} = 28$.\label{fig:rindler_compare}}
\end{center}
\end{figure}

The numerical and exact solutions at $u=1$ are compared at a large number of angular sample points.
For each point the numerical result is sampled from the spherical harmonic decomposition in the usual way.
The corresponding sample of the exact solution is found by sampling $I_0$ at the corresponding ray boosted to the Minkowski frame.
If $\psi^\prime$ is the angle between the boost direction and the ray in the Rindler frame, this angle in the Minkowski frame becomes,
\begin{equation}
\label{eq:boost_angle_relationship}
\psi(\psi^\prime) = 2 \arctan(e^w \tan(\psi^\prime/2)),
\end{equation}
and the ray angle is otherwise unaffected.
Then the brightening factor from the Lorentz boost, $(-n^\mu u_\mu(w))^4$ is applied (where $u^\mu(w)$ is the Rindler frame 4-velocity relative to the Minkowski frame), and finally the $1/u$ factor is multiplied to account for the $n^w n^w \sqrt{-g}$ part.
Such a comparison is shown in Figure~\ref{fig:rindler_compare}.

\begin{figure}
\begin{center}
\includegraphics[scale=0.9]{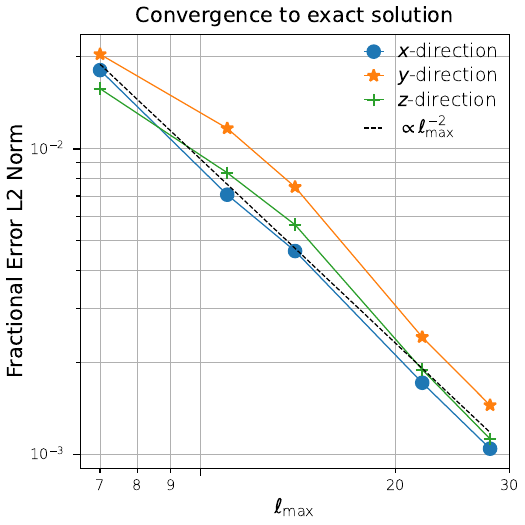}
\caption[Rindler convergence]{Convergence with band limit in Rindler coordineates, for which the frame accelerates at a constant rate. The dashed reference line shows second-order convergence, the regularity of this solution means the choice of filtering bounds the convergence rate. Differences in error between the different boost orientations are due to non-uniform distribution of the sample points.\label{fig:rindler_test}}
\end{center}
\end{figure}

Figure~\ref{fig:rindler_test} shows the error computed at $w=1$ for every angular resolution and all three boost directions.
Due to the regularity of $I_0$, the convergence order is expected to increase in a spectral manner until it reaches the order of the filter, and this is achieved by all tests.

\subsection{Twisting coordinate tests\label{sec:twist_coordinates}}
Coordinate frames can rotate over space in two ways.
The first is to rotate about an axis as a function of the position along that axis: in other words, the frame can twist.
To test the terms that handle this, we construct twisting coordinates, and transform the smooth hohlraum solution into them.

For a modified Cartesian coordinate system where the $yz$ coordinate planes rotate counter-clockwise about the $x$-axis $\omega$ radians per unit distance along $x$, the spatial metric becomes,
\begin{equation}
  \label{eq:twist_x_metric}
  \text{Twist about } x: \gamma_{ij} = \left( \begin{matrix}
    1 + \omega^2 (y'^2+z'^2)& \omega z^\prime & -\omega y^\prime\\
    \omega z^\prime & 1 & 0\\
    -\omega y^\prime & 0 & 1
  \end{matrix}\right),
\end{equation}
Similarly, for twists about $y$ and $z$ we the spatial metrics are,
\begin{equation}
  \label{eq:twist_y_metric}
  \text{Twist about } y: \gamma_{ij} = \left( \begin{matrix}
    1 & -\omega z^\prime & 0\\
    -\omega z^\prime & 1 + \omega^2 (x'^2+z'^2) & \omega x^\prime\\
    0 & \omega x^\prime & 1
  \end{matrix}\right),
\end{equation}
and,
\begin{equation}
  \label{eq:twist_z_metric}
  \text{Twist about } z: \gamma_{ij} = \left( \begin{matrix}
    1 & 0 & \omega y^\prime\\
    0 & 1 & -\omega x^\prime\\
    \omega y^\prime & -\omega x^\prime & 1 + \omega^2 (x'^2+y'^2)
  \end{matrix}\right).
\end{equation}
All other ADM variables retain their Minkowski coordinate values.
We initialize the tetrad so that two of the spatial vectors exactly coincide with the coordinate basis vectors perpendicular to the twist axis.

\begin{figure}
\begin{center}
\includegraphics[scale=0.95]{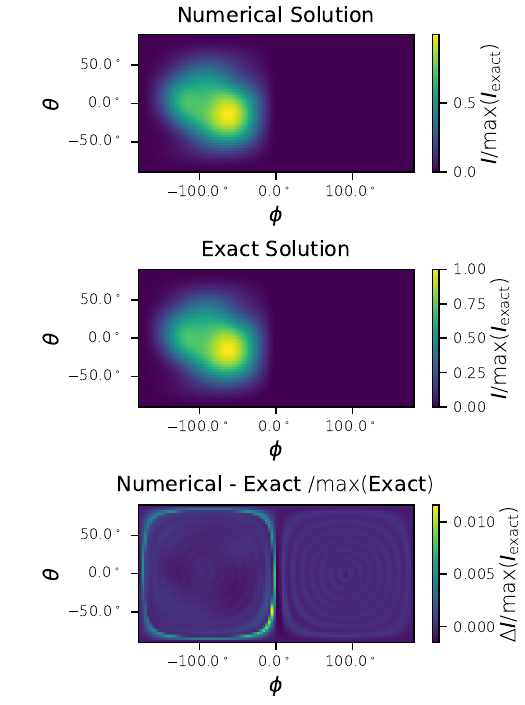}
\caption[Twisting coordinate solution]{Numerical solution (top), exact solution (middle), and their difference (bottom) for a point in the spatial domain at the final frame for the $y$-axis twisting coordinate test.\label{fig:twist_compare}}
\end{center}
\end{figure}

\begin{figure}
\begin{center}
\includegraphics[scale=0.9]{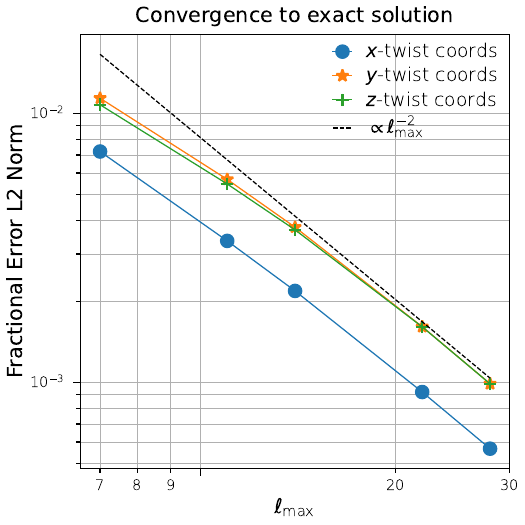}
\caption[Twisting coordinate convergence]{Convergence with band limit in twisting coordinates. Dashed reference line shows second-order rate for comparison. Differences in overall error for the different orientations are due to non-uniform sample point distribution.\label{fig:twist_test}}
\end{center}
\end{figure}

For each spin axis, we impose a smoothed hohlraum boundary condition (\ref{eq:smooth_hohlraum_BC}) on the negative coordinate direction boundary for the coordinate of the twist axis.
This way, the planar symmetry ensures that the boundary condition is physically equivalent to the Minkowski case, ensuring the same solution.
We make one change to Eq.~(\ref{eq:smooth_hohlraum_BC}): we multiply by a random pattern to break the axial symmetry about the twisting axis.
The solution in the twisting coordinates will be the solution that would have been obtained in Minkowski coordinates, with a rotation applied to account for the twisting frame.
We use $\omega= 0.2 \pi$ and evolve to time $1.0$.
One solution is shown in Figure~\ref{fig:twist_compare}.
Figure~\ref{fig:twist_test} charts the convergence of the error from $\ell_\mathrm{max}=7$ to $\ell_\mathrm{max}=28$.
In Appendix~\ref{appendix:ang_convergence_bounds} it is argued that the same asymptotic convergence bounds should hold for our method regardless of whether or not the terms accounting for non-inertial coordinate effects are active.
Indeed, this test achieves second-order convergence, just as the smoothed hohlraum test in Minkowski space did in Section~\ref{sec:smoothed_hohlraum_test}.

\subsection{Snake coordinate tests\label{sec:snake_coordinates}}
The second way a coordinate frame can rotate over space is to rotate about one axis by an amount that depends on the position along an orthogonal axis.
This behavior is exhibited by cylindrical coordinates, where the frame rotates about $z$ as a function of $\phi$, but for our purposes a different coordinate system makes for a better test.
These were called ``snake coordinates'' by~\cite{white_extension_2023}, who used them to test their finite-angle radiation transport scheme.
Rather than writing out all six ways this can happen, we adopt a generalized notation: take $a$ to be the direction that coordinate $b$'s axis ``slithers'' as we move along $b$.
Then the standard Cartesian coordinate of the $b$ axis is,
\begin{equation}
\label{eq:axis_slither}
a = a^\prime + A \sin(k \pi b),
\end{equation}
where the $\prime$ denotes the snake coordinate replacement for coordinate $a$, and $A$ and $k$ are amplitude and wave-number parameters, respectively, controlling the slithering.
This leads to the following coordinate definition,
\begin{equation}
\label{eq:snake_coord_transform}
a^\prime = a - A \sin(k \pi b).
\end{equation}
All other coordinates including $b$ are unchanged.

The lapse and shift ADM variables are unchanged from the Cartesian Minkowski case.
The spatial metric matches $\eta_{\mu \nu}$ if either $\mu \neq a, b$, or $\nu \neq a, b$ (or both).
For the subset of components $g_{ij}$ where both $i, j \in \{a, b\}$, we have,
\begin{equation}
\label{eq:snake_submetric}
g_{ij} = \left( \begin{matrix}
  1 & \delta\\
  \delta & 1 + \delta^2
  \end{matrix} \right),
\end{equation}
where the top left is $a, a$, and the bottom right is $b, b$, and $\delta$ is,
\begin{equation}
\label{eq:snake_delta_def}
\delta \equiv A k \pi \cos(k \pi b).
\end{equation}

We choose the tetrad to be aligned such that one of its spatial vectors points exactly along the basis vector $\partial_b$.
For this choice, the tetrad is rotated relative to the inertial Minkowski frame about the appropriate axis by the angle,
\begin{equation}
\label{eq:snake_rot_angle}
\Delta \phi \equiv \mathrm{atan2}(-\delta, 1).
\end{equation}

We apply Eq.~(\ref{eq:smooth_hohlraum_BC}) to the negative boundary of coordinate $b$, and by choosing the boundary location and $k$ appropriately we can ensure that (\ref{eq:snake_rot_angle}) is zero there, so that the boundary condition is physically equivalent to (\ref{eq:smooth_hohlraum_BC}) in Minkowski coordinates.

\begin{figure}
\begin{center}
\includegraphics[scale=0.95]{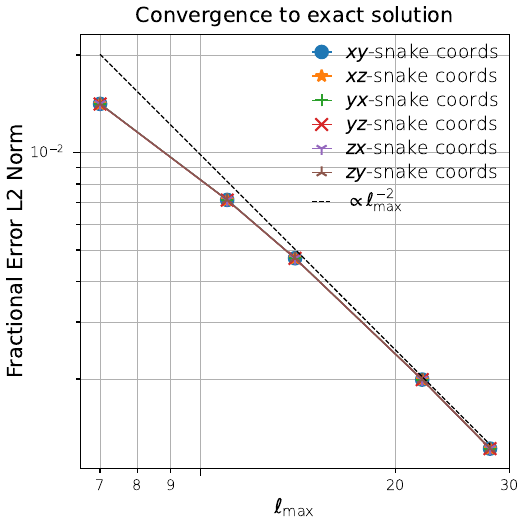}
\caption[Snake coordinate convergence]{Convergence with band limit in snake coordinates. Dashed reference line shows second-order rate for comparison.\label{fig:snake_test}}
\end{center}
\end{figure}

For these tests we set $A = 0.1$ and $k = 1.0$ for each orientation, and evolve each of the six possible orientations: $ab \in \{xz, yz, xy, zy, yx, zx\}$ to a time of $1.0$, for a range of $\ell_\mathrm{max}$ from $7$ to $28$.
Figure~\ref{fig:snake_test} shows the error for each test, which converge at similar rates to the Minkowski coordinate smoothed hohlraum test.

\subsection{``Time-snake'' coordinate tests\label{sec:timesnake_coordinates}}
Finally, frames can change velocity as a function of position.
In order to alter the coordinate normal-observer velocity, we need coordinate transformations that replace the uniform $t=\mathrm{const.}$ time slices of Minkowski coordinates with ones that undulate so that the slice normal vectors change over space.
In a close analogy to snake coordinates, we define,
\begin{equation}
\label{eq:timesnake_time}
t^\prime \equiv t - A \sin(k \pi b),
\end{equation}
where $b$ is any of $x$, $y$, or $z$.
We call these ``time-snake'' coordinates, since the $b$-coordinate axis now ``slithers'' sinusoidally, just as in (\ref{eq:axis_slither}), but in the time direction rather than in one of the spatial directions.
The ADM metric variables match their Minkowski values except for the following,
\begin{subequations}\label{eq:timesnake_lapse_shift}
\begin{align}
\delta &\equiv Ak\pi \cos(k \pi b) \label{eq:timesnake_delta}\\
\tilde{\alpha} &= \sqrt{\frac{1}{1 - \delta^2}}\\
\beta^b &= \frac{-\delta}{1 - \delta^2}\\
  \gamma_{bb} &= 1 - \delta^2,
\end{align}
\end{subequations}
and the extrinsic curvature tensor (\ref{eq:extrinsic_curvature_tensor}) now has a non-zero component,
\begin{equation}
\label{eq:timesnake_K}
K_{bb} = \frac{1}{\sqrt{1 - \delta^2}} A k^2 \pi^2 \sin(k \pi b).
\end{equation}

The condition (\ref{eq:time_tetrad_choice}) results in the tetrad frame in time-snake coordinates being boosted relative to the Minkowski coordinate frame, with the velocity of the boost given by the function $\delta$ in (\ref{eq:timesnake_delta}).
Just as for the snake coordinate test (Section~\ref{sec:snake_coordinates}), it is possible to place the hohlraum boundary conditions so that radiating wall is located at a point where $\delta=0$, so the boundary condition is physically equivalent to the smooth hohlraum boundary in Minkowski space.
The solution can be derived by transforming the Minkowski coordinate smoothed hohlraum solution into these coordinates via Eq.~(\ref{eq:timesnake_time}), applying the boost of $\delta$ in the $b$ direction to $I$ using Eq.~(\ref{eq:boost_angle_relationship}) and the brightening factor $(-n^\mu u_\mu)^4$ at each angular sample point as in Section~\ref{sec:rindler_coord_tests}, and accounting for the factor $n^t n^t \sqrt{-g}$ via Eqs.~(\ref{eq:time_tetrad_choice}) and (\ref{eq:timesnake_lapse_shift}).
We run tests of each orientation $b \in (x, y, z)$, with $A = 0.1$ and $k = 1.0$\footnote{These parameters must be chosen with care, so that the resulting slicing remains spacelike everywhere.}, each evolved for one unit of time\footnote{Note that the final timeslice is no longer the same as the $t=1$ final timeslice in Minkowski coordinates---some points in the domain correspond to events at even later Minkowski times.}.

\begin{figure}
\begin{center}
\includegraphics[scale=0.95]{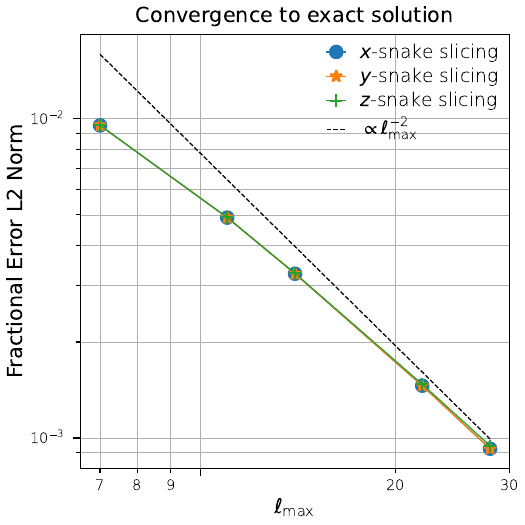}
\caption[Time-snake coordinate convergence]{Convergence with band limit in time-snake coordinates. Dashed reference line shows second-order rate for comparison.\label{fig:timesnake_test}}
\end{center}
\end{figure}

In Figure~\ref{fig:timesnake_test} convergence for each orientation is plotted for angular resolutions from $\ell_\mathrm{max}=7$ to $\ell_\mathrm{max}=28$.
The maximum convergence rate reached in these tests is $\approx 1.80$, although the steepening of the slope indicates the potential for higher asymptotic convergence rates as resolution increases.

\subsection{``Time-wave'' coordinate tests\label{sec:timewave_coordinates}}
Rather than picking up a boost in a given coordinate direction as a function of position along that direction, the frame boost can be orthogonal to the coordinate upon which it depends.
In order to induce this type of non-inertial frame, it is necessary for the time-slices to tilt in a direction perpendicular to the axis upon which the tilting depends.
Therefore, the time slices must depend on two spatial coordinates instead of just one, so instead of (\ref{eq:timesnake_time}), for spatial coordinates $a$ and $b$ we construct,
\begin{equation}
\label{eq:timewave_time}
t^\prime = t - A (\sin(k_a \pi a)+1) \sin(k_b \pi b),
\end{equation}
where $A$ is the amplitude and $k_a$ and $k_b$ are the two wavenumbers for the oscillations.
The timeslices now undulate like the surface of an ocean, so we call these ``time-wave'' coordinates.

With this coordinate transformation, the metric in ADM variables is,
\begin{subequations}\label{eq:timewave_ADM_vars}
\begin{align}
\delta &\equiv Ak_a\pi \sin(k_b \pi b) \cos(k_a \pi a)\\
\lambda &\equiv Ak_b\pi \cos(k_b \pi b) (\sin(k_a \pi a)+1)\\
\tilde{\alpha} &= \sqrt{\frac{1}{1 - (\delta^2 + \lambda^2)}}\\
\beta^a &= \frac{-\delta}{1 - (\delta^2 + \lambda^2)}\\
\beta^b &= \frac{-\lambda}{1 - (\delta^2 + \lambda^2)}\\
\gamma_{aa} &= 1 - \delta^2\\
\gamma_{bb} &= 1 - \lambda^2\\
  \gamma_{ab} &= \gamma_{ba} = -\lambda \delta.
\end{align}
\end{subequations}
Where all other components retain their Cartesian Minkowski values.
The boost from the inertial Minkowski frame to the tetrad frame resulting from these coordinates is $\delta$ in the $a$-direction and $\lambda$ in the $b$-direction, with a Lorentz factor of $\sqrt{1/(1 - (\delta^2 + \lambda^2))}$.

The extrinsic curvature tensor now has four non-zero components, which are,
\begin{subequations}\label{eq:timewave_curv}
\begin{align}
  \begin{split}
    K_{aa} &= \tilde{\alpha}(\delta \lambda \partial_b \delta + \delta^2 \partial_a \delta)\\
    &- \tilde{\alpha}^3 (-\lambda \delta ((1-\delta^2+\lambda^2) \partial_a \lambda + 2 \delta \lambda \partial_a \delta)\\
    &\hphantom{-\tilde{\alpha}^3 (}+ (1-\delta^2) ((1+\delta^2-\lambda^2) \partial_a \delta+\delta \lambda \partial_a \lambda))
  \end{split}\\
  \begin{split}
    K_{bb} &= \tilde{\alpha} (\lambda^2 \partial_b \lambda + \delta \lambda \partial_a \lambda)\\
    &- \tilde{\alpha}^3 ((1-\lambda^2) ((1-\delta^2 + \lambda^2) \partial_b \lambda + 2 \delta \lambda \partial_b \delta)\\
    &\hphantom{-\tilde{\alpha}^3 (}- \lambda \delta ((1+\delta^2 -\lambda^2) \partial_b \delta + 2 \delta \lambda \partial_b \lambda))
  \end{split}\\
  \begin{split}
    K_{ab} &= K_{ba}\\
    &= \frac{1}{2} (\tilde{\alpha} (\delta \lambda \partial_b \lambda + \lambda^2 \partial_b \delta + \delta^2 \partial_a \lambda + \delta \lambda \partial_a \delta)\\
                      &\hphantom{=\frac{1}{2}}- \tilde{\alpha}^3 ((1-\lambda^2)((1-\delta^2 +\lambda^2) \partial_a \lambda + 2 \delta \lambda \partial_a \delta)\\
                                              &\hphantom{=\frac{1}{2}-\tilde{\alpha}^3(}- \lambda \delta ((1+\delta^2-\lambda^2) \partial_a \delta + 2 \delta \lambda \partial_a \lambda)\\
                                              &\hphantom{=\frac{1}{2}-\tilde{\alpha}^3(}- \lambda \delta ((1-\delta^2+\lambda^2) \partial_b \lambda + 2 \delta \lambda \partial_b \delta)\\
       &\hphantom{=\frac{1}{2}-\tilde{\alpha}^3(}+ (1-\delta^2)((1+\delta^2-\lambda^2) \partial_b \delta + 2 \delta \lambda \partial_b \lambda)) ).
  \end{split}
\end{align}
\end{subequations}

To test the non-inertial effects these coordinates produce, careful choices of the tetrad and boundary conditions must be made.
The coordinate $a$ must be normal to the hohlraum wall to ensure that there exist $a=\mathrm{const.}$ planes on which the coordinates coincide with Minkowski, allowing a physically equivalent boundary condition to be imposed.
Although the solution in Minkowski coordinates is perfectly uniform in directions parallel to the wall, the undulations of $t$ with coordinate $b$ break this symmetry in the $b$-direction, and instead we get a periodic solution.
We carefully choose boundaries in the $b$ coordinate at points where the time slices have no $b$-gradient: at these locations a flat boundary condition is appropriate.
Finally, due to the boosting of the orthonormal frames, the choice of tetrad is not trivial.
It is essential that the tetrad is aligned with the $a$ axis first, so that there is no rotation at the $b$-boundaries that would invalidate flat boundary conditions there.

With these choices, the solution will correspond physically with the smooth hohlraum.
Following a similar approach to Section~\ref{sec:timesnake_coordinates}, we apply the necessary boosts and coordinate transformations to bring the smooth hohlraum solution from Minkowski into time-wave coordinates.
We run tests for all six orientations: $ab \in \{xz, yz, xy, zy, yx, zx\}$, with $A = 0.1$, $k_a = 1.0$, and $k_b = 1.0$.
\begin{figure}
\begin{center}
\includegraphics[scale=0.95]{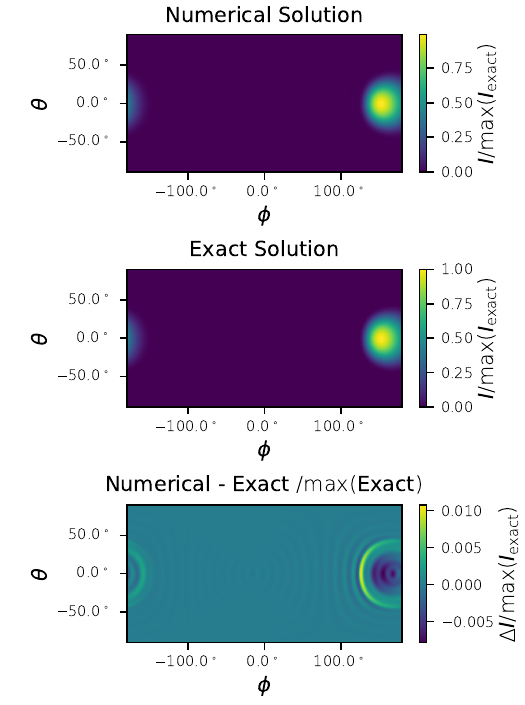}
\caption[Time-wave coordinate solution]{Numerical solution (top), exact solution (middle), and their difference (bottom) for a point in the spatial domain at the final frame for the time-wave coordinate smoothed hohlraum test in which the tetrad frame accumulates a boost in the $y$ direction with distance from the wall along $x$.\label{fig:timewave_compare}}
\end{center}
\end{figure}

\begin{figure}
\begin{center}
\includegraphics[scale=0.9]{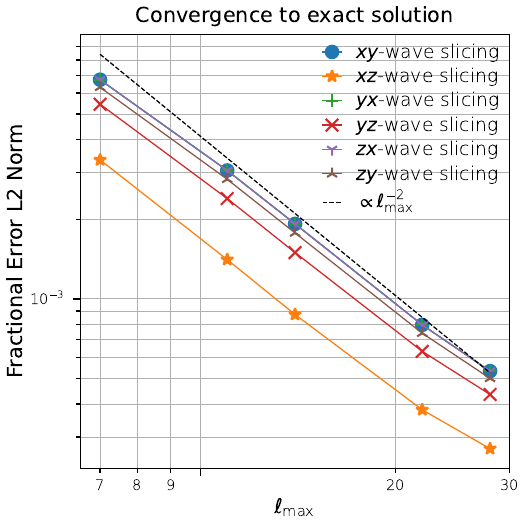}
\caption[Time-wave coordinate convergence]{Convergence with band limit in time-wave coordinates. Dashed reference line shows second-order convergence for comparison. The differing overall magnitudes of fractional error for the different orientations are due to the non-uniformity of sample points used to compute the error. In the case of the $xz$ orientation a slightly earlier frame was used for comparison, leading to lower overall error. All cases achieve second-order convergence except at the highest resolutions.\label{fig:timewave_test}}
\end{center}
\end{figure}

The comparison in Figure~\ref{fig:timewave_compare} reveals the relativistic effects that arise from the gradual development of a boost along one of the wall directions.
Figure~\ref{fig:timewave_test} shows the convergence from $\ell_\mathrm{max}=7$ to $\ell_\mathrm{max}=28$ for all six orientations of this test, denoted in the legend by the $a$ and $b$ coordinates for each, which all attain second-order convergence in $\ell_\mathrm{max}$ for the majority of the resolutions.
However, all tests experience a slight reduction in convergence rate at the very highest resolutions.
Despite the solution being periodic in the $b$ direction, we use flat boundary conditions rather than periodic ones. This choice is equivalent in the continuous limit, however at finite resolution it alters the effective $b$ boundary conditions by an amount that scales with $\Delta b$, and at high angular resolutions this error becomes non-negligible, which explains the reduced convergence rates in this test.

\section{Beam propagation self-convergence tests\label{sec:beam_prop_tests}}
Propagating beams provide a more demanding and visually intuitive test of our code.
In this section, we inject highly collimated intensity patterns in a small emission region of a 3D domain, and study the resulting dynamics of the radiation beam when evolved in various coordinate systems.
Due to the limited angular resolution of the code these beams are more akin to flashlights shining through a thick fog than lasers, but they can still be meaningfully compared with the paths of geodesics to show that the expected behavior is captured.

\begin{figure*}
\begin{center}
\includegraphics{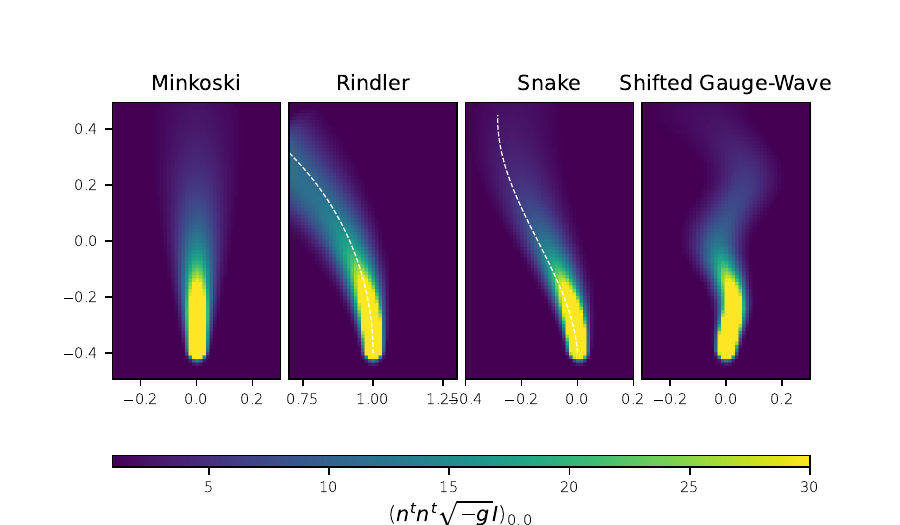}
\caption[Beam propagation comparison]{Beam propagation in Minkowski, snake, Rindler, and shifted guage-wave coordinates, with $\ell_\mathrm{max}=28$. In Minkowski coordinates, the beam propagates in a straight line. In Rindler coordinates, which accelerate to the right, the stationary beam emission region accelerates, so the beam it emits is swept back to the left. In snake coordinates, the beam follows a straight line which appears to bend in the distorted coordinates. In shifted gauge-wave coordinates, the dynamic undulations of the coordinates are reflected in the wavy beam that is produced. The white dotted lines in the middle two panels indicate the approximate central beam paths expected in Rindler and snake coordinates, respectively.\label{fig:beam_comparison}}
\end{center}
\end{figure*}

In addition to Minkowski coordinates, three non-inertial coordinate systems are used: Rindler coordinates (Section~\ref{sec:rindler_coord_tests}), snake coordinates (Section~\ref{sec:snake_coordinates}), and a dynamical coordinate system known as ``shifted gauge-wave'' coordinates, provided by the \verb|EinsteinExact| thorn\footnote{\url{https://github.com/barrywardell/EinsteinExact}} of the Einstein Toolkit.
The metric for shifted gauge-wave coordinates is,
\begin{equation}
\label{eq:gauge_wave}
g_{\mu \nu} = \begin{pmatrix}
  A \sin(\frac{2 \pi (x - t)}{P}) - 1 & - A \sin(\frac{2 \pi (x - t)}{P}) & 0 & 0\\
  - A \sin(\frac{2 \pi (x - t)}{P}) & A \sin(\frac{2 \pi (x - t)}{P}) +1 & 0 & 0\\
  0 & 0 & 1 & 0\\
  0 & 0 & 0 & 1
\end{pmatrix},
\end{equation}
where for our test $A=0.2$ and $P=0.5$.

Figure~\ref{fig:beam_comparison} compares beams propagating in Minkowski coordinates, snake coordinates, Rindler coordinates, and shifted gauge-wave coordinates.
It can be seen that the beams approximately\footnote{There are three reasons why the evolved beams do not \textit{exactly} follow these paths: they have emission regions of finite extent, so radiation packets start out at a range of positions; they cannot be perfectly collimated, so packets have a range of angles; and both filtering and finite resolution effects induce effective scattering of packets, causing them to diffuse and drift away from their geodesic trajectories.} follow the expected paths in the left three coordinate systems: a straight line in Minkowski coordinates, a swept back arc in accelerating Rindler coordinates, and a bending curve in snake coordinates.
The right-most frame features a dynamical coordinate system, so it is not easily to compute an exact expected path, however the behavior still matches our qualitative expectations for the shifted gauge-wave coordinates.

We can also compare successive differences between simulations of different resolutions to measure the rate at which the code converges towards a result at infinite resolution.
Specifically, if we expect the convergence to roughly follow a power law asymptotically for some power $p$, then this power can be extracted by considering the ratio of the differences between two pairs of numerical simulations.
Choose $N_2 = \lambda N_1$, and $N_3 = \lambda N_2 = \lambda^2 N_1$, where $\lambda$ is some fixed positive factor.
Then, taking $N_1 \rightarrow \infty$ (which implies $N_2$ and $N_3 \rightarrow \infty$ as well), the following expression approaches $p$ asymptotically~\cite{senning_verifying_2012},
\begin{equation}
\label{eq:self_conv_order}
-\ln\left(\frac{|\vec{f}_{N_1} - \vec{f}_{N_2}|}{|\vec{f}_{N_2} - \vec{f}_{N_3}|}\right)/\ln(\lambda) \rightarrow p.
\end{equation}
In practice, it is not practical to compute $p$ by evaluating Eq.~(\ref{eq:self_conv_order}) at high enough resolutions be confident the asymptotic rate has been reached.
However, by plotting successive differences $|\vec{f}_{N_A} - \vec{f}_{N_B}|$ for multiple pairs $N_B = \lambda N_A$ (with fixed $\lambda$) of increasing resolution on a log-log scale, we produce a curve that should slope downward with a slope $-p$ asymptotically.
Studying such plots therefore allows us to see how close a sequence of evolutions seems to be to the convergent regime, and what range of $p$ appear plausible.
This \textit{self-convergence} analysis provides a sense of the probable convergence rates for more complicated sets of problems than those of Section~\ref{sec:convergence_tests}, despite the lack of exact analytical solutions.

In order to make the comparison between evolutions of different angular resolutions meaningful, we must limit the angular pattern of the radiation injected in the beam emission regions so that it only includes spherical harmonic coefficients with $\ell=7$.
This ensures that the same physical situation is being simulated in each case, at the cost of making the beams slightly less collimated.
Otherwise, the same settings are used for the self-convergence tests as those shown in Figure~\ref{fig:beam_comparison}.

\begin{figure}
\begin{center}
\includegraphics[scale=0.9]{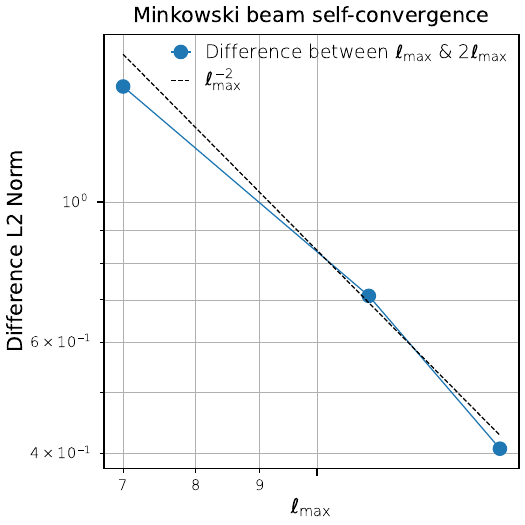}
\caption[Flat space beam self-convergence]{Angular self-convergence of Minkowski coordinate beam propagation test. The differences are computed as $L^2$ norms of the differences between each spherical harmonic coefficient at each point in a 2D grid of the $xz$ plane, for $\ell \leq 7$. These coefficients are used because they are the largest set of spherical harmonic coefficients that are common to all evolutions.\label{fig:flat_selfconvergence}}
\end{center}
\end{figure}

Figure~\ref{fig:flat_selfconvergence} shows the self-convergence plot produced based on plotting the successive differences for the beam propagating in Minkowski coordinates.
Unlike convergence plots, the slope of this plot at finite resolution has no direct relation to the actual rate of error convergence.
However the chart should asymptotically achieve the same error slope as a true convergence plot.
The slope of the plot thereby allows an asymptotic convergence rate to be judged, roughly.
The chart is clearly consistent with second order convergence.

\begin{figure}
\begin{center}
\includegraphics[scale=0.9]{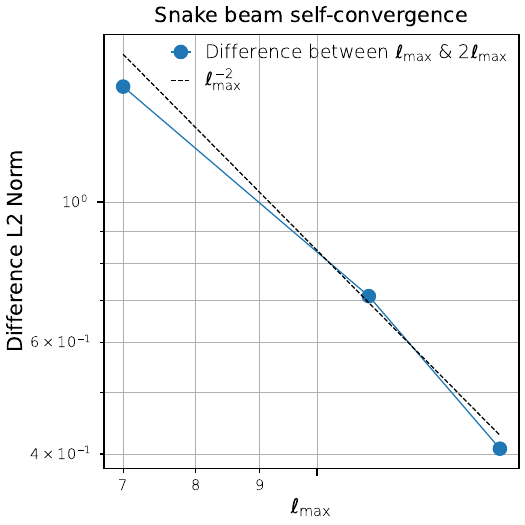}
\caption[Snake beam self-convergence]{Angular self-convergence, as in Figure~\ref{fig:flat_selfconvergence}, for snake coordinate beam propagation.\label{fig:snake_selfconvergence}}
\end{center}
\end{figure}

\begin{figure}
\begin{center}
\includegraphics[scale=0.9]{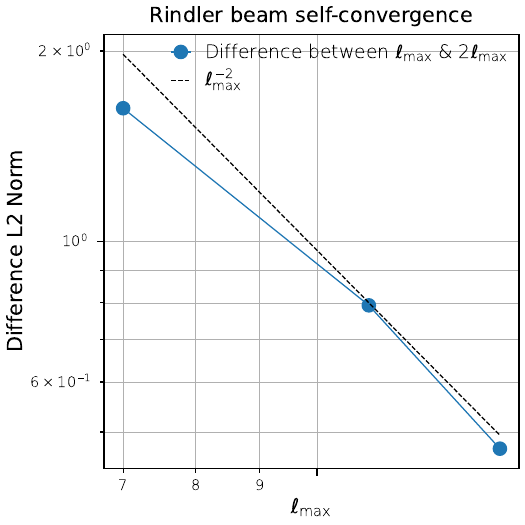}
\caption[Rindler beam self-convergence]{Angular self-convergence, as in Figure~\ref{fig:flat_selfconvergence}, for Rindler coordinate beam propagation.\label{fig:rindler_selfconvergence}}
\end{center}
\end{figure}

\begin{figure}
\begin{center}
\includegraphics[scale=0.9]{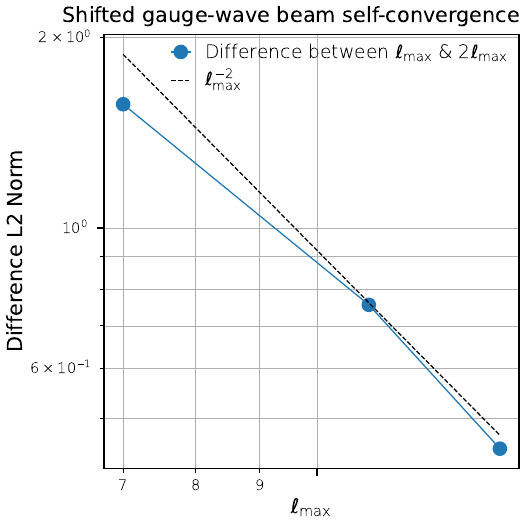}
\caption[Shifted gauge-wave beam self-convergence]{Angular self-convergence, as in Figure~\ref{fig:flat_selfconvergence}, for shifted gauge-wave coordinate beam propagation.\label{fig:shiftedgaugewave_selfconvergence}}
\end{center}
\end{figure}

Similarly, Figure~\ref{fig:snake_selfconvergence} is the self-convergence for the beams in snake coordinates, Figure~\ref{fig:rindler_selfconvergence} is for Rindler coordinates, and Figure~\ref{fig:shiftedgaugewave_selfconvergence} is for the dynamical shifted gauge-wave coordinates.
In all these cases we also achieve falloff consistent with second-order convergence.

\section{Performance of the positivity limiter~\label{sec:pos_lim_tests}}
\begin{figure}
\begin{center}
\includegraphics[scale=0.7]{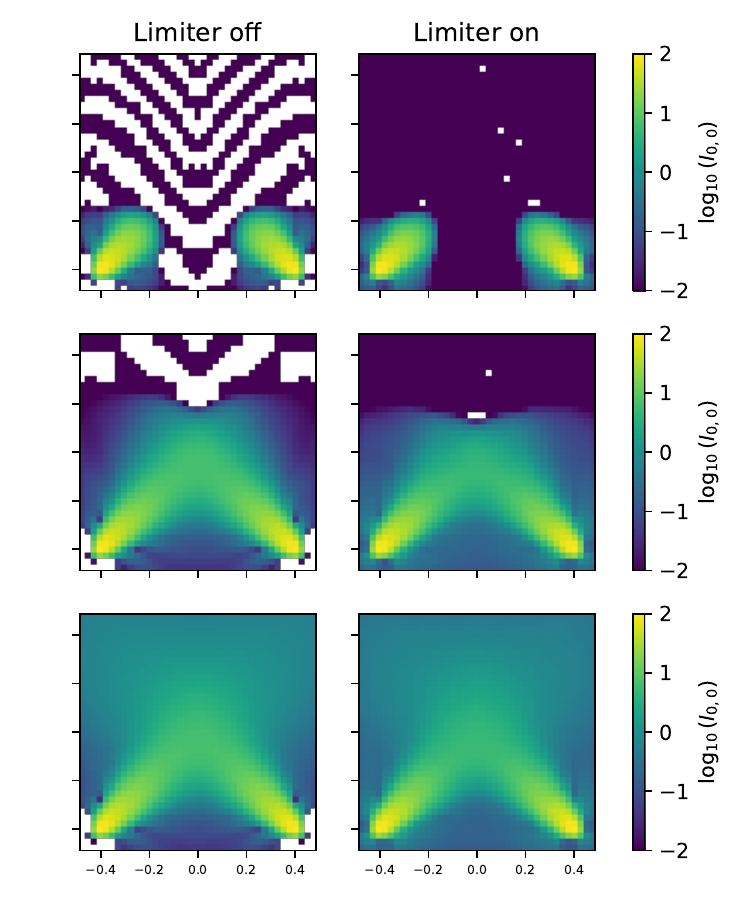}
\caption[Limiter comparison]{Comparison of crossing beams in Minkowski coordinates with the limiter off (left) and active (right). Both have identical filtering and resolution settings: $\ell_\mathrm{max} = 28$, $T_f=0.1$, and the other filter parameters the same as those used throughout this paper, described in Section~\ref{sec:convergence_tests}. The blank cells have average intensities that are either zero or negative, which are undefined on a log-scale plot--when the limiter is inactive there are many such cells, particularly in the radiation-free regions, and their values can be significantly negative.\label{fig:limiter_comparison}}
\end{center}
\end{figure}

\begin{figure}
\begin{center}
\includegraphics[scale=0.7]{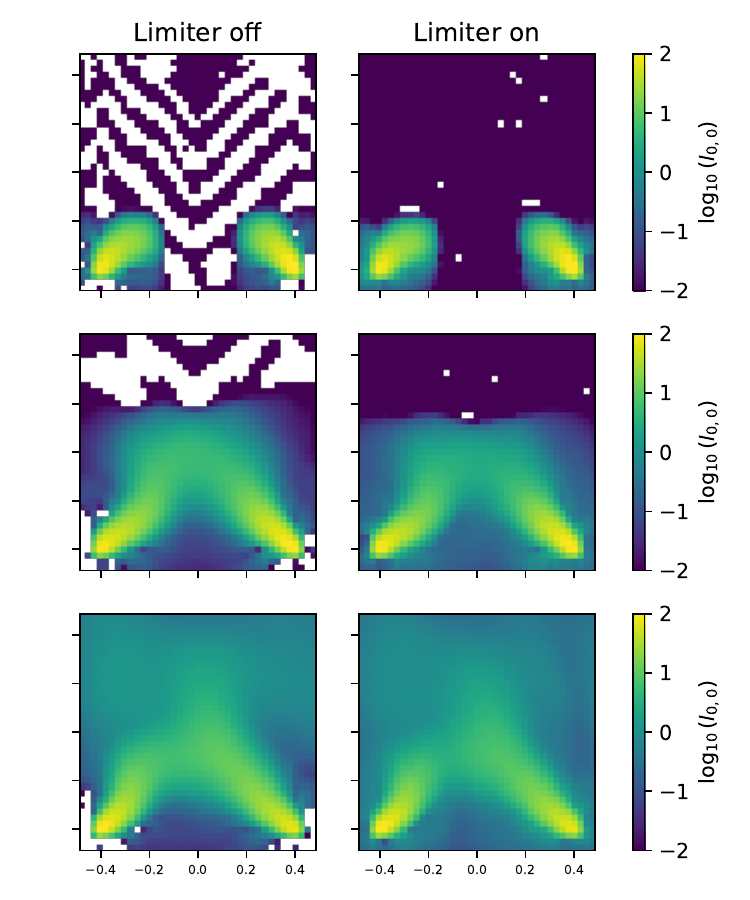}
\caption[Limiter comparison shifted gauge-wave]{Same comparison as Figure~\ref{fig:limiter_comparison}, but in shifted gauge-wave coordinates.\label{fig:limiter_comparison_gaugewave}}
\end{center}
\end{figure}

To prevent unphysical configurations from arising we employ the limiter mechanism described in Section~\ref{sec:phys_cond} that adaptively applies additional filtering as needed to guarantee physicality.
The effect of the limiter is shown in Figure~\ref{fig:limiter_comparison}, which compares evolutions of crossing beams with and without the limiter at several times.
Figure~\ref{fig:limiter_comparison_gaugewave} shows an analogous comparison in shifted gauge-wave coordinates, where the metric is non-uniform and dynamical.

While necessary for good performance, neither the limiter nor the passive filtering correspond to any real physical process, and therefore both types of filtering contribute to the error of the numerical scheme.
The impact on realism can be quantified by tracking the effect of both types of filtering on the $\ell=1$ coefficients.
From this we may define a ``mean free path'' distance, $l$, that radiation packets traverse before they are effectively ``scattered'' due to these non-physical terms.
Specifically, $l = \tau(1)_{\mathrm{eff}}$, where $\tau(1)_\mathrm{eff}$ is the observed characteristic decay time for the $\ell=1$ coefficients due to both passive filtering and the limiter.
As long as the packets of radiation do not travel beyond  $\approx l$ the error due to filtering will be small. However, in regions where the packets must travel farther, the error will dominate and our scheme will not perform as well.

In practice, the greatest challenge is in regions where radiation packets have freely streamed a long distance, and occupy a narrow distribution of angles.
Because sharp beam-like distributions cannot be resolved, artifacts are significant, and they rapidly produce unphysical configurations, requiring frequent corrections by the limiter.
Studying this supremely challenging regime thereby allows us to bound the performance of our radiation transport scheme in general.

\begin{figure}
\begin{center}
\includegraphics[scale=1.0]{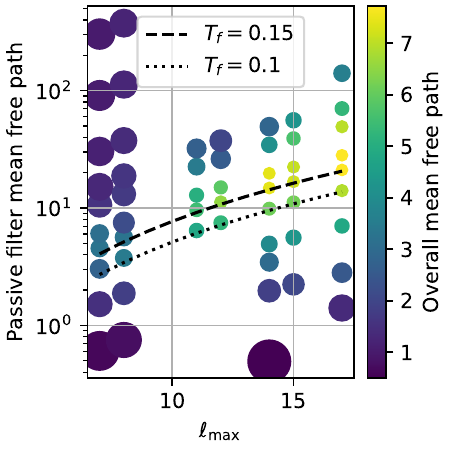}
\caption[Optimal filter strengths]{Effective mean free paths due to passive filtering and adaptive filtering by the limiter, measured for a suite of beam propagation simulations. Each point is a simulation, the average effective mean free path lengths in the under-resolved free-streaming regions are indicated by the colors and sizes of the dots (smaller dots indicate longer paths). Vertical positions are the mean free path lengths due to passive filtering alone, horizontal positions indicate the angular resolution. The lines trace the mean free path for filter (\ref{eq:beam_forming_filter_family}) with $m=2$, $k=0.7071$, $\ell_1=1.5$, $n=0.5$, $p=4$, and the values of $T_f$ indicated in the legend, which appear to be near-optimal for these simulations.\label{fig:optimal_mfp_chart}}
\end{center}
\end{figure}

We perform a set of beam propagation simulations with the limiter and filtering active.
In each, we track the effective mean free path in the streaming regions in which the radiation pattern cannot be well-resolved, and average them at late times when they are nearly steady-state.
The scatter plot in Figure~\ref{fig:optimal_mfp_chart} shows each simulation: the horizontal axis is $\ell_\mathrm{max}$, and the vertical axis is the mean free path due to the passive filtering \textit{only}. The size and color of each point indicates the effective mean free path due to \textit{both} the passive filtering and the adaptive filtering of the limiter.
In this setting, we achieve maximum mean free paths of $\approx 3.3$ for $\ell_\mathrm{max}=7$ to $\approx 7.7$ at $\ell_\mathrm{max}=17$.
For the type of passive filter used here (\ref{eq:beam_forming_filter_family}) with parameter settings in Section~\ref{sec:filtering}, we find the optimal filter strengths correspond to $T_f\approx0.15$ for all $\ell_\mathrm{max}$.
When the grid resolution is increased, some of the lower $\ell_\mathrm{max}$ perform better at $T_f=0.1$, therefore in what follows we will take $T_f=0.1$ to be a robust near-optimal choice for $T_f$.

We can extrapolate these results to more general settings.
First, note that the scattering serves an obvious geometric purpose: spots smaller than $\Delta \theta = \pi / (\ell_\mathrm{max} + 1)$ cannot be resolved, so the effective filtering must be strong enough to prevent them from forming if aliasing artifacts are to be avoided.
If an emission region has radius $R$, then it will subtend an angle of $\Delta \theta$ at distance $r= 2 R (\ell_\mathrm{max} + 1) / \pi$, so packets traveling much beyond this distance will have to be ``scattered'' at least once by the filter or limiter.
Therefore, the effective mean free path should be bounded by a distance proportional to $R (\ell_\mathrm{max} + 1)$.
The effective sizes of the emission regions in our tests are $R \approx 0.02$, so our results then indicate the mean free paths are,
\begin{equation}
    \label{eq:streaming_mfp_est}
    l \lessapprox 15.8 R (\ell_\mathrm{max} + 1)
\end{equation}
Additionally, since $T_f$ has units of time, a simple scaling argument shows that it must be proportional to $R$.
So, for general $R$ the optimal $T_f$ will be,
\begin{equation}
    \label{eq:optimal_filter_Tf}
    T_f \approx 5.0 R
\end{equation}
With $T_f$ thus chosen to maximize the mean free path in the streaming region, we can now estimate the mean free path in the well-resolved region, where the limiter does not engage.
For the filter (\ref{eq:beam_forming_filter_family}) used here we get,
\begin{subequations}
\label{eq:filter_mfp_est}
\begin{align}
    l &= \tau_{\ell_\mathrm{max}}(1) \approx 5.0R \left(\frac{(\ell_\mathrm{max} + 1)}{\ell_1}\right)^m \frac{1 - \left( \ell_\mathrm{max} + 1\right)^{-p}}{\left(\ell_1^{-m/k} + \ell_1^{-n/k} \right)^k} \\
    &\sim \mathcal{O}(R (\ell_\mathrm{max} + 1)^m).
\end{align}
\end{subequations}

From these results we can establish a general method to determine the minimum $\ell_\mathrm{max}$ necessary for satisfactory performance for any situation in which it is possible to estimate some effective value of $R$.

For example, in a binary neutron star post-merger simulation $R$ might be the radius of the central remnant.
We would want the radiation to be well-resolved in a region of interest containing the remnant and surrounding disk, and therefore the radius of this region, $r_i$, might be a few to tens of times $R$.
To ensure good performance in $r_i$, we must choose $\ell_\mathrm{max}$ to be large enough that $r_i < 2R(\ell_\mathrm{max}+1)$, so that the limiter will not be too active in this region. Additionally, we require that $l \gg r_i$, where $l$ is the mean free path due to the passive filtering alone, so that this region will not be dominated by filter-induced error.
If we choose the filter strength optimally via (\ref{eq:optimal_filter_Tf}), then $l$ is given by (\ref{eq:filter_mfp_est}), and we can find $\ell_\mathrm{max}$ that satisfy these criteria.
Outside of $r_i$, at distances $r \geq 2R(\ell_\mathrm{max}+1)$, radiation will freely stream into the vacuum and the limiter will be highly active to suppress artifacts.
We can use (\ref{eq:streaming_mfp_est}) to estimate the maximum distance radiation can reliably be propagated by our scheme in this streaming region.
To ensure maximal realism, an absorbing boundary condition should be imposed on radiation at some radius less than (\ref{eq:streaming_mfp_est}), or else a different method that can handle free-streaming (such as an M1 moment method) should take over at larger distances.
The imposition of such conditions will be discussed in future work.

Finally, the adaptive limiter represents a violation of the strict linearity of the numerical scheme.
To study its effect, we consider crossing beams of radiation, and compare the sum of two beams simulated separately to the same two beams simulated together.
In a perfectly linear scheme, these will be identical, so this comparison allows us to map the effect of unphysical radiation self-interactions introduced by the limiter.
\begin{figure}
\begin{center}
\includegraphics[scale=0.68]{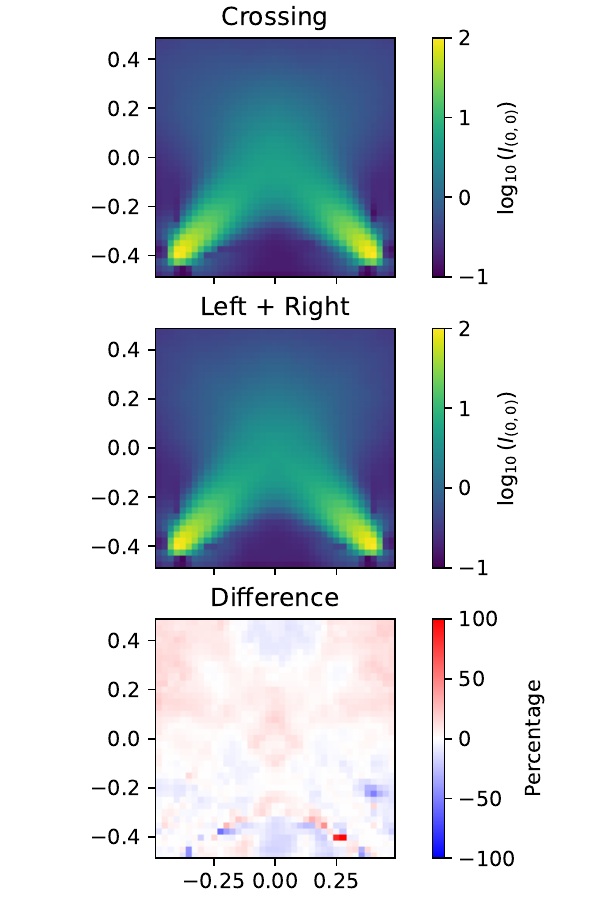}
\caption[Crossing together vs. separate]{Comparison of the crossing beam simulation (top) with the same two beams simulated separately and added together (middle). The bottom panel shows the fractional error (top minus middle divided by middle). The angular resolution is $\ell_\mathrm{max}=17$.\label{fig:crossing_compare_diff}}
\end{center}
\end{figure}
This is shown in Figure~\ref{fig:crossing_compare_diff}. The differences for this test are of order $10\%$, however, the beams do not seem to exchange significant momentum.
The nonlinearities are best explained by the reduction in limiter activity where the beams cross, which alters how the radiation front propagates, which can be seen in Figure~\ref{fig:crossing_single_lim_compare}, which compares the average strength of the limiter between the crossing beam and one single beam evolution.
\begin{figure}
\begin{center}
\includegraphics[scale=0.68]{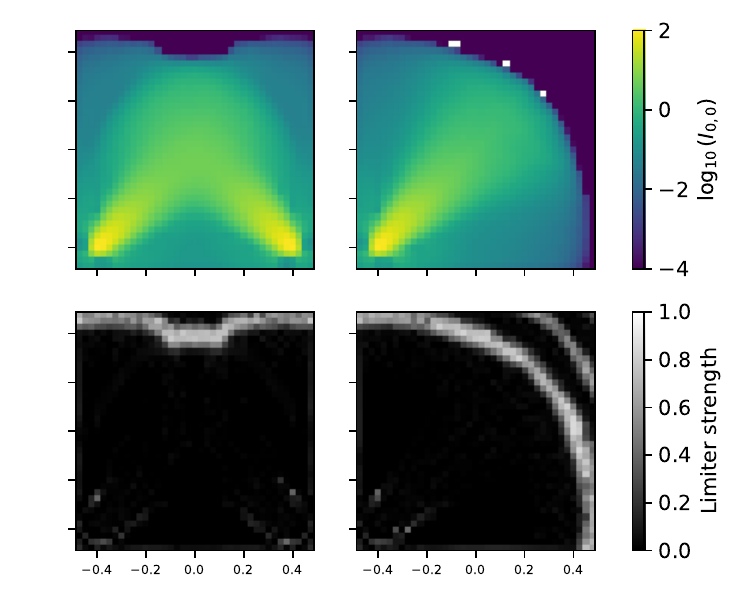}
\caption[Limiter activation crossing beam comparison]{Comparison of limiter activation strengths (averaged over 4 iterations) between crossing beams and a single beam. A strength of 1 (white) means that all coefficients $\ell>0$ in a cell are set to zero every integration sub-step, while 0 (black) means the limiter does not engage. The highest activation strengths are in the vacuum and at the radiation fronts. The angular resolution is $\ell_\mathrm{max}=17$.\label{fig:crossing_single_lim_compare}}
\end{center}
\end{figure}
This is fortunate as it supports the expectation that in the interior of the domain, where radiation propagates in multiple directions, the limiter ceases to be active, reducing the effective filter strength.
\begin{figure}
\begin{center}
\includegraphics[scale=0.68]{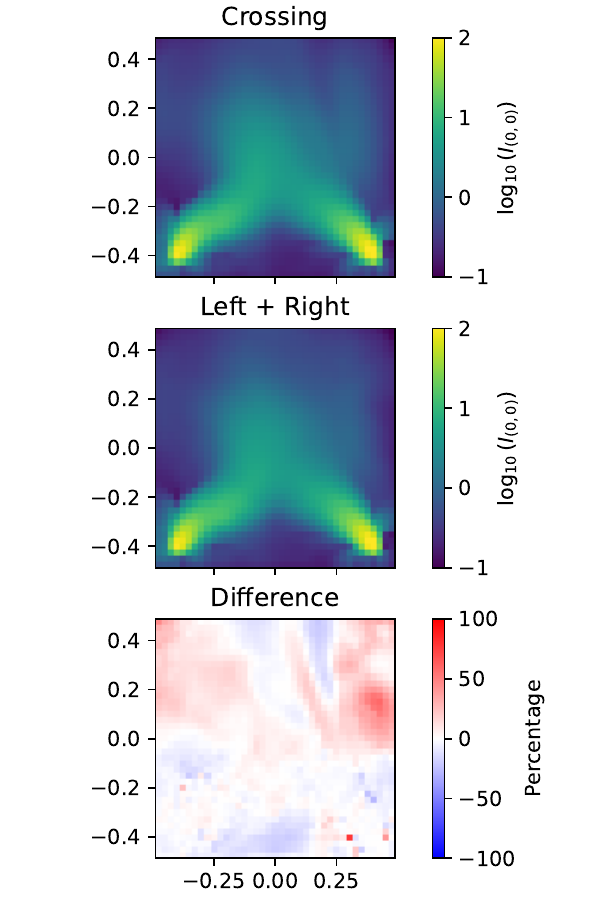}
\caption[Crossing gauge-wave together vs. separate]{Comparison of beams simulated separately and together as in Figure~\ref{fig:crossing_compare_diff}, but this time evolved in shifted gauge-wave coordinates. The angular resolution is $\ell_\mathrm{max}=17$.\label{fig:crossing_compare_gw_diff}}
\end{center}
\end{figure}
In Figure~\ref{fig:crossing_compare_gw_diff} we repeat this test in dynamical shifted gauge wave coordinates, to demonstrate this finding robustly generalizes to non-flat spacetimes.

\section{Beam propagation in a black hole spacetime\label{sec:BH_plunge_test}}
\begin{figure}
\begin{center}
\includegraphics[scale=0.7]{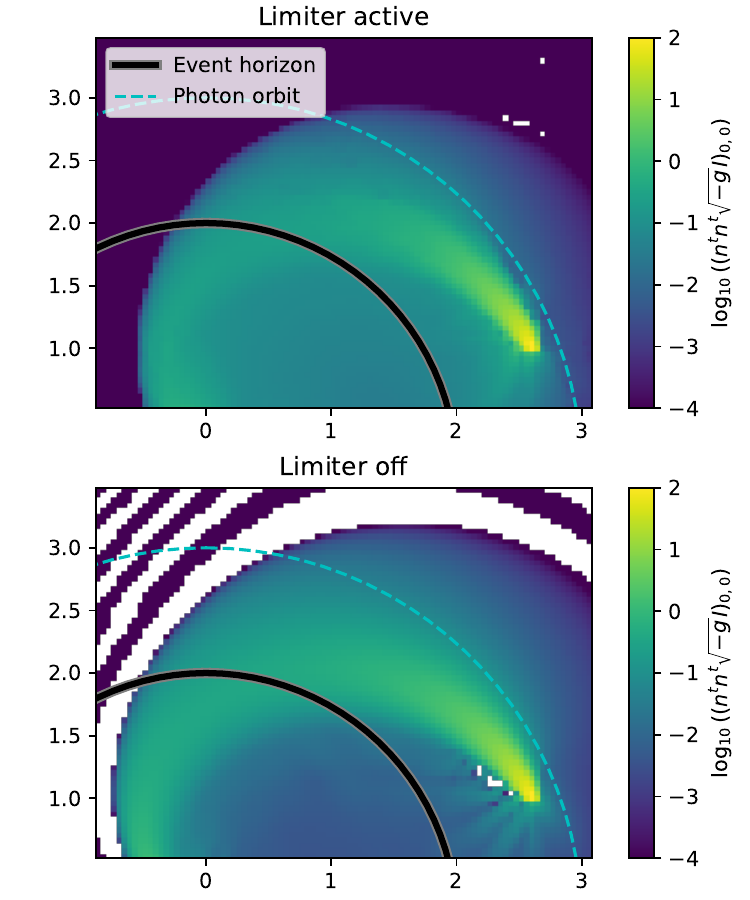}
\caption[Black hole beam plunge]{A beam, emitted just inside the photon orbit (dashed cyan line), spirals down into the event horizon of a Schwarzschild black hole. This test uses horizon-penetrating Eddington-Finklestein coordinates, allowing the evolution to be tracked through the horizon (black line with white border). In the top panel the physicality limiter is active, preventing energy condition violations, while in the bottom it is inactive; the blank cells are undefined in log-scale due to having exactly zero intensity, or negative intensity. The angular resolution in both cases is $\ell_\mathrm{max}=26$.\label{fig:BH_beam_plunge}}
\end{center}
\end{figure}

Finally, we test the ability of the radiation transport scheme to function in a truly curved spacetime.
A beam emitted in the vicinity of a Schwarzschild black hole, described in Cartesian horizon-penetrating Eddington-Finklestein coordinates, is evolved in full 3D until it plunges through the event horizon and into the interior.
The boundaries of the grid are chosen so that the singularity is just outside of it, avoiding the region near the singularity, which would otherwise cause numerical instabilities at finite grid resolution.
The beam is emitted just inside the photon orbit, with a trajectory parallel to the surface of the black hole, and nearly all of it has fallen into the black hole after slightly over a quarter orbit, as expected based on geodesics in this spacetime.
Figure~\ref{fig:BH_beam_plunge} shows snapshots from the end of two test evolutions, which both have an angular resolution of $\ell_\mathrm{max}=26$.
The positivity limiter is active in one test, ensuring no unphysical violations of the weak energy condition can arise.
This is compared to a second test where the limiter is inactive.
In both cases the beam is similar, but the adaptive filtering of positivity limiter prevents the unphysical regions from forming, which are visible as the blank cells in Figure~\ref{fig:BH_beam_plunge}, many of which are negative in the lower panel.
The cost of this extra filtering is that the beam is slightly less crisp, due to the extra scattering, which is a necessary part of smoothing out the artifacts.

\section{Conclusion\label{sec:conclusion}}
In this paper the first spherical harmonic gray radiation transport method for dynamical spacetimes has been introduced.
We generalized the $P_N$ equations to arbitrary spacetimes with non-inertial coordinates, using the formalism of spin-weighted spherical harmonics to handle angular vector field terms that arise in the operators that account for ray-bending effects.
To solve the resulting flux-conservative operator PDE we implemented a second-order finite volume solver together with a custom Riemann solver in the Einstein Toolkit, along with supporting infrastructure to provide and evolve the orthonormal tetrad required by our formalism.
By exploiting the natural sparseness of the operators and using a highly efficient algorithm for rotating real spherical harmonics, our solver minimizes the amount of floating point operations required, with computational expense scaling $\lesssim \mathcal{O}(\ell_\mathrm{max}^3)$.

The most challenging regime for the $P_N$ method is the vacuum, where this semi-spectral approach is known to exhibit oscillatory artifacts that can result in unphysical configurations that are inconsistent with non-negative radiation intensity.
To avoid the difficulties that may ensue when matter interactions are introduced, we develop an approach to prevent such artifacts.
A novel adaptive pre-limiting scheme is introduced that enforces the satisfaction of a condition on the $\ell \leq 2$ harmonic coefficients that guarantees the satisfaction of the weak energy condition after each timestep, doing so at low computational cost.
Passive filtering is also used to suppress oscillatory artifacts, following the established $FP_N$ approach.
We identify low opacity filters that minimize the magnitude of corrections the pre-limiter must make, providing a simple and robust solution to this problem.

To test the performance and stability of our dynamical spacetime $FP_N$ radiation transport scheme in the challenging vacuum regime, we develop a large set of original convergence tests that cover all non-inertial coordinate effects.
We are able to show that our code achieves second-order convergence with grid resolution, and that the convergence rate with angular resolution $\ell_\mathrm{max}$ is limited by the regularity of the solutions and order of the passive filtering, as expected.
In most tests we demonstrate convergence approaching second-order in $\ell_\mathrm{max}$ asymptotically.
We then perform evolutions of propagating beams in 3D non-inertial coordinate systems, including a dynamical one, showing that the expected geodesic paths are approached, and we perform self-convergence studies which suggest that second-order convergence in angular resolution is attained for these evolutions as well.
The performance of the adaptive pre-limiter and filters are tested for a range of settings and beam configurations, and shown to prevent unphysical artifacts with minimum interference, and to preserve convergence in regions that are well-resolved.
Finally, we propagate a beam through a black hole spacetime as an example of the ability of the code to handle curved spacetimes.

This work has developed a spherical harmonic-based scheme to handle dynamical spacetimes, and demonstrated that it has the versatility and efficiency to be incorporated into numerical relativity simulations.
In the immediate future we will incorporate matter interactions via implicit-explicit time-stepping techniques, as these terms are generally stiff.
This will add a $FP_N$ solver to pantheon of direct transport methods that can be used for gray astrophysical radiation transport simulations.
Spherical harmonic methods are also well-suited to studies of fast flavor transformations in binary neutron star mergers, where they can keep track of the low-$\ell$ angular information that determines whether fast flavor instabilities are present, while potentially avoiding the computational overhead of a large number of rays or finite angle cells.
Finally, efficient treatment of the angular variation reduces the computational resources required for each energy range of a frequency-bin method, and so this spherical harmonic gray transport scheme is an ideal building-block for more elaborate energy-dependent solvers.
Work along these lines is currently in progress.

\begin{acknowledgments}
This project made use of the open-source Cactus computational framework and the Einstein Toolkit, and we wish to thank the developers, maintainers, and supporters of those projects for their years of work.
In particular, the open-source \verb|kuibit| python package for analysis and visualization of Cactus simulation data was a vital tool.
This work was supported by NASA FINESST Grant 80NSSC22K1605, NASA grants 80NSSC24K0771, 80NSSC26K0343, and NSF Grants PHY-1912619 \& PHY-2145421 to the University of Arizona.
The University of Arizona's Research Technologies department provided high performance computing services, of which the Ocelote cluster was the primary system used to run tests and analyze data.
These services are supported by University of Arizona's TRIF, UITS, and Research, Innovation, and Impact (RII).
Additional high performance computing resources were provided by XSEDE Grant TG-PHY190020, and XSEDE itself is supported by NSF Grant ACI-1548562.
Test simulations were run on the Stampede3 cluster, and data stored in the Ranch archival system, both maintained and operated by the Texas Advanced Computing Center (TACC) at the University of Texas at Austin, supported by NSF Grant ACI-1540931.
\end{acknowledgments}

\appendix
\section{RT equation derivation\label{appendix:rt_eq_derivation}}
The full derivation of (\ref{eq:rt_partial_grey}) from (\ref{eq:boltzmann}) follows closely that of~\cite{davis_covariant_2020}, but for clarity we include our own version that produces the exact equation we solve.

Since $f$ is a conserved density over phase space coordinates $x^i$ and $k^I$, the material derivative $D/d\tau$ can be replaced by the standard formula,
\begin{equation}\label{eq:continuity3}
  \frac{Df}{d\tau} \equiv \frac{\partial f}{\partial t} + \frac{\partial}{\partial x^{i}}(\dot{x}^{i}f) + \frac{\partial}{\partial k^{I}}(\dot{k}^{I}f).
\end{equation}
where $\dot{x}^{i}$ and $\dot{k}^{I}$ are vector fields in the coordinate basis and tetrad basis spatial slices, respectively, that define the flow of the conserved quantity through phase space.
We will specify their exact forms later.

Next, we derive (\ref{eq:f_via_I_def}).
The conserved density $f$ can be written as,
\begin{equation}\label{eq:f_def}
  f = \frac{dN}{d^{3}x d^{3}k}.
\end{equation}
To connect this to $I_\nu$, we first use the chain rule to show,
\begin{equation}\label{eq:rad_eng_dens_in_coord_basis}
  \begin{split}
    k^{T}d^{3}x^{\prime} &= k^\mu e^T_\mu d^{3}x^{\prime} = k^\mu \frac{dt^\prime}{dx^\mu} d^{3}x^{\prime} = k^\mu \frac{dt}{dx^\mu} \frac{dt^{\prime}}{dt} d^{3}x^{\prime}  \\
    &= k^t \frac{d^{4}x^{\prime}}{dt} = k^{t} \frac{\sqrt{-g} d^{4}x}{dt} = k^{t} \sqrt{-g} d^{3}x,
  \end{split}
\end{equation}
where the primed coordinates indicate the locally Minkowski coordinates of an observer in the tetrad frame.
This also follows from the fact that $k^{T}d^{3}x^{\prime} = E d^{3}x^{\prime}$ is a known invariant.

With this identity we can express the spacetime volume increment in the denominator, $d^3x$, in terms of quantities measured by a tetrad-frame observer.
It then becomes a simple matter to relate the increments in the expression to those in (\ref{eq:spec_I}) and thereby write the phase space density as a function of $I_\nu$,
\begin{subequations}\label{eq:f_in_terms_of_I_nu}
\begin{align}
    f &= \frac{dN}{d^{3}x d^{3}k} \nonumber\\
    &= \sqrt{-g}k^t\frac{dN}{\sqrt{-g}k^t d^{3}x d^3k} =\sqrt{-g}k^t\frac{dN}{k^T d^3x^\prime d^3k} \\
    &=\sqrt{-g}n^t\frac{\nu dN}{\nu d^3x^\prime d^3k}=\sqrt{-g}n^t\frac{dE}{ d^3x^\prime d^3k}\frac{1}{\nu} \\
    &  =\sqrt{-g}n^t\frac{ dE}{dt^\prime dA^\prime d^3k}\frac{1}{\nu} 
    =\sqrt{-g}n^t\frac{ dE}{dt^\prime dA^\prime d\Omega d\nu}\frac{1}{\nu^3} \\
    & = \sqrt{-g}n^t\frac{I_\nu}{\nu^3}.
\end{align}
\end{subequations}
In the first line we multiplied and divided by $k^t \sqrt{-g}$ and used the identity \eqref{eq:rad_eng_dens_in_coord_basis}.
In the second line we used the definitions of $\nu$ \eqref{eq:nu_def}, $\mathbf{n}$ \eqref{eq:n_def}, and the fact that for a packet of $dN$ photons the energy measured by tetrad-frame observers is $dE=\nu dN$.
In the third line the equivalence of volume increments under rotation implies $\nu^{2} d\Omega d\nu = d^{3}k$ and $d^3x^\prime = dt^\prime dA^\prime$, where the latter is the volume swept out by the photon packet in tetrad time $dt^\prime$ through tetrad-frame area $dA^\prime$ ($c=1$ and can be omitted). 
The final line follows from (\ref{eq:spec_I}).

We now plug Eq.~(\ref{eq:f_via_I_def}) into Eq.~(\ref{eq:continuity3}),
\begin{equation}\label{eq:continuity4}
  \begin{split}
  \frac{D}{d\tau} \left( \sqrt{-g}\frac{n^{t} I_{\nu}}{\nu^{3}} \right) &=\\
    \frac{\partial}{\partial t}\left(\sqrt{-g} \frac{n^{t} I_{\nu}}{\nu^{3}} \right) &+ \frac{\partial}{\partial x^{i}}\left( \sqrt{-g} \dot{x}^{i} \frac{n^{t} I_{\nu}}{\nu^{3}} \right) \\
    &+ \frac{\partial}{\partial k^{I}} \left( \sqrt{-g} \dot{k}^{I} \frac{n^{t} I_{\nu}}{\nu^{3}} \right).
  \end{split}
\end{equation}
$\dot{x}^{i}$ \& $\dot{k}^{I}$ can now be specified by considering the movement of packets along geodesics.
Every null geodesic can be parameterized as $x^\mu(\lambda)$, where $\lambda$ is any of a family of affine parameters related by offsets and rescaling.
For each geodesic we can thus choose $x^\mu(\lambda)$ to ensure,
\begin{equation}\label{eq:affine_choice}
  k^{\mu} = \frac{d x^{\mu}}{d\lambda}.
\end{equation}
Then we can express $\dot{x}^{i}$ as,
\begin{equation}\label{eq:x_dot}
  \dot{x}^{i} = \frac{d x^{i}}{dt} = \frac{dx^{i}/d\lambda}{dt/d\lambda} = \frac{1}{k^{t}}k^{i}.
\end{equation}
For a packet at coordinate $k^{A}$ in momentum space the above result tells us the correct value of $\dot{x}^{i}$ is $k^{i}/k^{t}$ in order to make the packets move along their momentum vectors, where $k^{\mu} = k^{A}e^{\mu}_{A}$ is a function of the coordinates.

Similarly, we can find the appropriate $\dot{k}^{I}$ to ensure geodesic motion.
For a packet with momentum is back$k^{\mu}$ the geodesic equation is,
\begin{equation}\label{eq:basic_geodesic}
  k^{\mu} \nabla_{\mu} k^{\gamma} = 0.
\end{equation}
Substituting $k^{\mu} = k^{A}e^{\mu}_{A}$,
\begin{subequations}\label{eq:deriv_1}
  \begin{align}
    (k^C e^{\mu}_{C})\nabla_{\mu} (k^{D}e^{\gamma}_{D}) &= 0 \\
    (k^{C}e^{\mu}_{C})(\partial_{\mu}(k^{D}e^{\gamma}_{D}) + \Gamma^{\gamma}_{\mu\nu}k^{D}e^{\nu}_{D}) &= 0 \\
    (k^{C}e^{\mu}_{C})(\partial_{\mu}({k}^{D}) e^{\gamma}_{D} + k^{D}\partial_{\mu}(e^{\gamma}_{D})+ k^{D}\Gamma^{\gamma}_{\mu\nu}e^{\nu}_{D}) &= 0 \\
    ({k}^{C}e^{\mu}_{C})(\partial_{\mu}({k}^{D}) e^{\gamma}_{D} + {k}^{D}(\partial_{\mu}e^{\gamma}_{D} + \Gamma^{\gamma}_{\mu\nu}e^{\nu}_{D})) &= 0 \\
    {k}^{C}e^{\mu}_{C}(\partial_{\mu}{k}^{D}) e^{\gamma}_{D} + {k}^{C}{k}^{D} e^{\mu}_{C}(\partial_{\mu}e^{\gamma}_{D} + \Gamma^{\gamma}_{\mu\nu}e^{\nu}_{D}) &= 0 \\
    {k}^{C}(\partial_{C}{k}^{D}) e^{\gamma}_{D} + {k}^{C}{k}^{D} e^{\mu}_{C}\nabla_{\mu}e^{\gamma}_{D} &= 0.
  \end{align}
\end{subequations}
where $\partial_{C} \equiv e^\mu_{C}\partial_\mu$.
Next, this is contracted with $e^{A}_{\gamma}$ to eliminate the free coordinate-basis index,
\begin{subequations}\label{eq:deriv_2}
  \begin{align}
    {k}^{C}(\partial_{C}{k}^{D}) e^{\gamma}_{D}e^{A}_{\gamma} + {k}^{C}{k}^{D} e^{\mu}_{C}(\nabla_{\mu}e^{\gamma}_{D})e^{A}_{\gamma} &= 0 \\
    \frac{d {k}^{D}}{d\lambda}\delta^{A}_{D} + {k}^{C}{k}^{D}e^{A}_{\gamma}e^{\mu}_{C}(\nabla_{\mu}e^{\gamma}_{D}) &= 0 \\
    \frac{d{k}^{A}}{d\lambda} + {k}^{C}{k}^{D}\omega^{A}_{CD} &= 0. \label{eq:geodesic_tetrad_basis}
  \end{align}
\end{subequations}
Then flow along geodesics implies,
\begin{equation}\label{eq:k_dot}
  \dot{{k}}^{I} = \frac{d {k}^{I}}{dt} = \frac{d\lambda}{dt}\frac{d {k}^{I}}{d\lambda} = \frac{1}{{k}^{t}}(-{k}^{A}{k}^{B}\omega^{I}_{AB}).
\end{equation}
So we choose $\dot{k}^{I} = \frac{1}{k^{t}}(-k^{A}k^{B}\omega^{I}_{AB})$.

Plugging into (\ref{eq:continuity4}),
\begin{equation}\label{eq:continuity5}
  \begin{split}
  \frac{D}{d\tau} \left( \sqrt{-g}\frac{n^{t} I_{\nu}}{\nu^{3}} \right) &=\\
    \frac{\partial}{\partial t}\left(\sqrt{-g} \frac{n^{t} I_{\nu}}{\nu^{3}} \right) &+ \frac{\partial}{\partial x^{i}}\left( \sqrt{-g} \frac{k^{i}}{k^{t}} \frac{n^{t} I_{\nu}}{\nu^{3}} \right) \\
                                                                        + \frac{\partial}{\partial k^{I}} &\left( \sqrt{-g} \frac{1}{k^{t}}(-k^{A}k^{B}\omega^{I}_{AB}) \frac{n^{t} I_{\nu}}{\nu^{3}} \right).
  \end{split}
\end{equation}
Substituting $n^{t} \frac{k^{i}}{k^{t}} = \frac{k^{t}}{\nu}\frac{k^{i}}{k^{t}} = n^{i}$, and $n^{t} \frac{1}{k^{t}} = \frac{1}{\nu}$, we get,
\begin{equation}\label{eq:rt_1}
  \begin{split}
    \frac{D}{d\tau} \left( \sqrt{-g}\frac{n^{t} I_{\nu}}{\nu^{3}} \right) &= \frac{\partial}{\partial x^{\mu}}\left( \sqrt{-g} \frac{n^{\mu} I_{\nu}}{\nu^{3}} \right) \\
                                                                          &+ \frac{\partial}{\partial k^{I}} \left( \sqrt{-g} \frac{1}{\nu}(-k^{A}k^{B}\omega^{I}_{AB}) \frac{I_{\nu}}{\nu^{3}} \right).
  \end{split}
\end{equation}
It will turn out to be very helpful to get this into a covariant form, which can be done by dividing by $\sqrt{-g}$ and using the well known formula for the covariant divergence,
\begin{subequations}\label{eq:rt_cov_1}
  \begin{align}
    \frac{\tilde{D}}{d\tau} \left( \frac{n^{t} I_{\nu}}{\nu^{3}} \right) \equiv &\frac{1}{\sqrt{-g}}\frac{\partial}{\partial x^{\mu}}\left( \sqrt{-g} \frac{n^{\mu} I_{\nu}}{\nu^{3}} \right) \nonumber \\
                                                                                  + \frac{1}{\sqrt{-g}}\frac{\partial}{\partial k^{I}} &\left( \sqrt{-g} \frac{1}{\nu}(-k^{A}k^{B}\omega^{I}_{AB}) \frac{I_{\nu}}{\nu^{3}} \right) \\
    = &\nabla_\mu \left( \frac{n^{\mu} I_{\nu}}{\nu^{3}} \right) \nonumber \\
                                                                                  + &\frac{\partial}{\partial k^{I}} \left( \frac{1}{\nu}(-k^{A}k^{B}\omega^{I}_{AB}) \frac{I_{\nu}}{\nu^{3}} \right).
  \end{align}
\end{subequations}
The covariant material derivative we have defined this way is denoted $\tilde{D}/d\tau$, and acts on a quantity $n^{t} I_{\nu}/\nu^{3}$.
We can replace the material derivative in (\ref{eq:boltzmann}) with this and then simply divide the collision term on the right hand side by $\sqrt{-g}$ to obtain an equivalent, covariant form of the Boltzmann equation.

It turns out that the quantity the material derivative acts on in (\ref{eq:rt_cov_1}) has an extra power of $\nu^{-1}$, which needs to be eliminated in order to derive (\ref{eq:rt_partial_grey}).
A curious property of (\ref{eq:rt_cov_1}) is that multiplication by any of the spacetime momentum components $k^\gamma$ commutes with the covariant material derivative operator.
Using the product rule for each derivative, one can show,
\begin{equation}\label{eq:rt_mul_k}
  \begin{split}
    k^\gamma \frac{\tilde{D}}{d\tau} \left( \frac{n^{t} I_{\nu}}{\nu^{3}} \right) &= \nabla_\mu \left( k^\gamma \frac{n^{\mu} I_{\nu}}{\nu^{3}} \right) \\
                                                                                  &+ \frac{\partial}{\partial k^{I}} \left( k^\gamma \frac{1}{\nu}(-k^{A}k^{B}\omega^{I}_{AB}) \frac{I_{\nu}}{\nu^{3}} \right) \\
     - \frac{I_{\nu}}{\nu^{4}} &\left[ k^\mu \nabla_\mu \left( k^\gamma \right) -k^{A}k^{B}\omega^{I}_{AB} \frac{\partial}{\partial k^{I}}\left( k^\gamma \right) \right].
  \end{split}
\end{equation}
If the bracketed term in (\ref{eq:rt_mul_k}) is zero, then $k^\gamma \tilde{D}(n^{t} I_{\nu}/\nu^{3})/d\tau = \tilde{D}(k^\gamma n^{t} I_{\nu}/\nu^{3})/d\tau$, and thus the claim follows.
This can be shown by direct calculation.
Using the fact that $k^I$ and $x^\mu$ are independent coordinates, and $k^\gamma = k^A e^\gamma_{A}$, the first term in the bracket becomes,
\begin{subequations}\label{eq:left_term_eval}
  \begin{align}
    k^{\mu}\nabla_{\mu}k^{\gamma} &= k^{\mu}\nabla_{\mu}(k^{B}e^{\gamma}_{B}) \\
                        &= k^{\mu}k^{B}\nabla_{\mu}e^{\gamma}_{B} \\
                        &= k^{A}k^{B}e^{\mu}_{A}\nabla_{\mu}e^{\gamma}_{B} \\
                        &= k^{A}k^{B}e^{\mu}_{A}\nabla_{\mu}e^{\delta}_{B}e^{C}_{\delta}e^{\gamma}_{C} \\
                        &= k^{A}k^{B}\omega^{C}_{AB}e^{\gamma}_{C}.
  \end{align}
\end{subequations}
Evaluating the derivative in the second term,
\begin{subequations}\label{eq:right_term_eval_1}
  \begin{align}
    \frac{\partial}{\partial k^{I}}(k^{(\gamma)}) &= \frac{\partial}{\partial k^{I}}(k^{C})e^{\gamma}_{C} \\
                                 &= \left(\frac{\partial}{\partial k^{I}}k^{T}, \frac{\partial}{\partial k^{I}}k^{J} \right)e^{\gamma}_{C} \\
                                 &= \left(\frac{\partial}{\partial k^{I}}\sqrt{\sum_{J=1}^{3}{(k^{J})}^{2}}, \delta^{J}_{I} \right)e^{\gamma}_{C} \\
                                 &= \left(\frac{k^{J}\delta^{J}_{I}}{\sqrt{\sum_{J=1}^{3}{(k^{J})}^{2}}}, \delta^{J}_{I} \right)e^{\gamma}_{C} \\
                                 = \biggl( \frac{k_{I}}{k^{T}}, \delta^{J}_{I}& \biggr) e^{\gamma}_{C} = \left( \frac{k_{I}}{k^{T}}e^{\gamma}_{T} + e^{\gamma}_{I} \right).
  \end{align}
\end{subequations}
Then the complete second term is,
\begin{subequations}\label{eq:right_term_eval_2}
  \begin{align}
    \begin{split}
    &-k^{A}k^{B}\omega^{I}_{AB}\left( \frac{k_{I}}{k^{T}}e^{\gamma}_{T} + e^{\gamma}_{I} \right) \\
    &= -k^{A}k^{B}\omega^{I}_{AB}k_{I}\frac{1}{k^{T}}e^{\gamma}_{T} -k^{A}k^{B}\omega^{I}_{AB}e^{\gamma}_{I} \end{split} \\
                                                                                             &= -k^{A}k^{B}\omega^{C}_{AB}e^{\gamma}_{C}. \label{eq:right_term_eval_2_last_line}
  \end{align}
\end{subequations}
To get (\ref{eq:right_term_eval_2_last_line}) we use the fact that,
\begin{equation}
    k^{A} k^{B} \omega^C_{AB} k_{C} = 0,
\end{equation}
which follows from the antisymmetry of $\omega_{ABC}$, and implies,
\begin{subequations}
  \begin{align}
    -k^{A} k^{B} \omega^I_{AB} k_{I} &= k^{A} k^{B} \omega^T_{AB} k_{T}\\
    &= -k^{A} k^{B} \omega^T_{AB} k^{T}.
  \end{align}
\end{subequations}
The two terms (\ref{eq:left_term_eval}) and (\ref{eq:right_term_eval_2}) are equal and opposite, so the bracketed term in (\ref{eq:rt_mul_k}) is zero.

Using this property, we multiply (\ref{eq:rt_cov_1}) by $k^\gamma = \nu n^\gamma$, allowing us to eliminate a power of $\nu^{-1}$,
\begin{equation}\label{eq:rt_cov_2}
  \begin{split}
    \frac{\tilde{D}}{d\tau} \left( \frac{n^\gamma n^{t} I_{\nu}}{\nu^{2}} \right) &= \nabla_\mu \left( \frac{n^\gamma n^{\mu} I_{\nu}}{\nu^{2}} \right) \\
      &+ \frac{\partial}{\partial k^{I}} \left( \frac{1}{\nu}(-k^{A}k^{B}\omega^{I}_{AB}) n^\gamma \frac{I_{\nu}}{\nu^{2}} \right).
  \end{split}
\end{equation}

We now adopt the polar $\nu,\theta,\phi$ coordinate system for the momentum space, and we will use the coordinate basis rather than the orthonormal basis for vector components in this coordinate system.
The tetrad vector components can then be derived using the chain rule,
\begin{subequations}\label{eq:I_to_nu_theta_phi}
  \begin{align}
    e_{I}^{\nu} &= \frac{\partial \nu}{\partial k^{I}} = n_{I} \\
    e_{I}^{\theta} &= \frac{\partial \theta}{\partial k^{I}} = \frac{\partial n^{J}}{\partial k^{J}}\frac{\partial}{\partial n^{I}}\left(\arccos{\left(\frac{n^{Z}}{\sqrt{n^{J}n_{J}}}\right)}\right) \nonumber \\
    &= \begin{cases}
                    \frac{1}{\nu} \cos{\theta}\cos{\phi}, & (I=X) \\
                    \frac{1}{\nu} \cos{\theta}\sin{\phi}, & (I=Y) \\
                    -\frac{1}{\nu} \sin{\theta}, & (I=Z)
                  \end{cases} \\
    e_{I}^{\phi} &= \frac{\partial \phi}{\partial k^{I}} = \frac{\partial n^{J}}{\partial k^{I}}\frac{\partial}{\partial n^{J}}\left(\arctan{\left(\frac{n^{Y}}{n^{X}}\right)}\right) \nonumber \\
                 &= \begin{cases}
                    -\frac{1}{\nu} \frac{\sin{\phi}}{\sin{\theta}}, & (I=X) \\
                    \frac{1}{\nu} \frac{\cos{\phi}}{\sin{\theta}}, & (I=Y) \\
                    0, & (I=Z).
                  \end{cases}
  \end{align}
\end{subequations}
In these spherical polar coordinates (\ref{eq:rt_cov_2}) is,
\begin{subequations}\label{eq:rt_cov_sph1}
    \begin{align}
    &\frac{\tilde{D}}{d\tau} \left( \frac{n^\gamma n^{t} I_{\nu}}{\nu^{2}} \right) = \nabla_\mu \left( \frac{n^\gamma n^{\mu} I_{\nu}}{\nu^{2}} \right) \\
    &+ \frac{1}{\nu^{2}}\frac{\partial}{\partial \nu}\left( \nu^{2} \frac{1}{\nu}(-k^{A}k^{B}\omega^I_{AB}e^\nu_{I}) n^\gamma \frac{I_\nu}{\nu^2} \right) \\
    &+ \frac{1}{\sin{(\theta)}}\frac{\partial}{\partial \theta}\left( \sin{(\theta)} \frac{1}{\nu}(-k^{A}k^{B}\omega^I_{AB}e^\theta_{I}) n^\gamma \frac{I_\nu}{\nu^2} \right) \\
    &+ \frac{\partial}{\partial \phi}\left( \frac{1}{\nu}(-k^{A}k^{B}\omega^I_{AB}e^\phi_{I}) n^\gamma \frac{I_\nu}{\nu^2} \right).
    \end{align}
\end{subequations}
Plugging in (\ref{eq:I_to_nu_theta_phi}) and using $k^\mu = \nu n^\mu$,
\begin{equation}\label{eq:rt_cov_sph2}
  \begin{split}
    &\frac{\tilde{D}}{d\tau} \left( \frac{n^\gamma n^{t} I_{\nu}}{\nu^{2}} \right) = \frac{1}{\nu^{2}}\nabla_\mu \left( n^\gamma n^{\mu} I_{\nu} \right) \\
    &+ \frac{1}{\nu^{2}}\frac{\partial}{\partial \nu}\left( -n^{A}n^{B}\omega^I_{AB} \nu n_I n^\gamma I_\nu \right) \\
    &+ \frac{1}{\nu^2}\frac{1}{\sin{(\theta)}}\frac{\partial}{\partial \theta}\left( \sin{(\theta)} (-n^{A}n^{B}\omega^I_{AB}\nu e^\theta_{I}) n^\gamma I_\nu \right) \\
    &+ \frac{1}{\nu^2}\frac{\partial}{\partial \phi}\left(-n^{A}n^{B}\omega^I_{AB}\nu e^\phi_{I} n^\gamma I_\nu \right).
  \end{split}
\end{equation}

There are many possibilities for the matter interaction term on the right hand side of the equation, but a simple one suffices to establish the correct form.
Consider a medium that absorbs radiation: the rate of packet absorption with respect to the tetrad-frame time at each $x^i,k^I$ point can be given by a specific absorption coefficient, $\alpha_\nu(x^i, k^I)$.
With only this right hand side term, (\ref{eq:boltzmann}) would become,
\begin{equation}\label{eq:boltzmann_with_abs}
  \frac{D f}{d \tau} = -\alpha_\nu \frac{dt^\prime}{dt} f = -\alpha_\nu \frac{dt^\prime}{d\lambda}\frac{d\lambda}{dt} f = -\alpha_\nu \frac{k^T}{k^t} f = -\alpha_\nu \frac{f}{n^t}.
\end{equation}
Then, if we apply the same operations to this right hand term that we did to the material derivative: replacement of $f$, division by $\sqrt{-g}$, multiplication by $k^\gamma$; we get,
\begin{equation}\label{eq:rt_cov_with_abs}
  \frac{\tilde{D}}{d\tau} \left( \frac{n^\gamma n^{t} I_{\nu}}{\nu^{2}} \right) = -\alpha_\nu \frac{n^\gamma I_{\nu}}{\nu^{2}}.
\end{equation}
The right hand side term is a rate of specific intensity absorption multiplied by $n^\gamma / \nu^2$, if we wanted to add intensity emission at a rate $j_\nu(x^i, k^I)$, we could simply do so as follows,
\begin{equation}\label{eq:boltzmann_with_emit_and_abs}
  \frac{\tilde{D}}{d\tau} \left( \frac{n^\gamma n^{t} I_{\nu}}{\nu^{2}} \right) = \frac{1}{\nu^2}n^\gamma(j_\nu -\alpha_\nu I_{\nu}).
\end{equation}

The penultimate step is to express (\ref{eq:boltzmann_with_emit_and_abs}) in a flux-conservative form that is appropriate for numerical treatment.
First, both sides are multiplied by $\nu^2$.
Then we apply the following identity for a rank-2 tensor divergence,
\begin{equation}\label{eq:rank2_divergence}
  \nabla_{\mu}\left(T^{\mu \gamma}\right) = \frac{1}{\sqrt{-g}}\partial_{\mu}(\sqrt{-g}T^{\mu \gamma}) + \Gamma^{\gamma}_{\mu \rho}T^{\mu \rho},
\end{equation}
and finally multiply both sides by $\sqrt{-g}$ to get,
\begin{widetext}
\begin{equation}\label{eq:rt_partial_full}
  \begin{split}
    \partial_\mu \left( n^\gamma n^{\mu} \sqrt{-g} I_{\nu} \right) &+ \frac{\partial}{\partial \nu}\left( -n^{A}n^{B}\omega^I_{AB} \nu n_I n^\gamma \sqrt{-g} I_\nu \right) \\
    &+ \frac{1}{\sin{(\theta)}}\frac{\partial}{\partial \theta}\left( \sin{(\theta)} (-n^{A}n^{B}\omega^I_{AB}\nu e^\theta_{I}) n^\gamma \sqrt{-g} I_\nu \right) + \frac{\partial}{\partial \phi}\left(-n^{A}n^{B}\omega^I_{AB}\nu e^\phi_{I} n^\gamma \sqrt{-g} I_\nu \right) \\
    &= n^\gamma \sqrt{-g} (j_\nu -\alpha_\nu I_{\nu}) -\Gamma^{\gamma}_{\mu \rho}n^{\mu} n^{\rho} \sqrt{-g} I_{\nu}\nonumber
  \end{split}
\end{equation}

\end{widetext}
So far we have left the choice of index $\gamma$ arbitrary, the better to highlight the compatibility of this equation with radiation stress-energy conservation, which can be derived by integrating (\ref{eq:rt_partial_full}) over angle and frequency.
However, to effectively solve the equation, we must avoid choices of $\gamma$ that would have regions where $n^\gamma = 0$, and when the $t$-slices are space-like this can be achieved by choosing $\gamma = t$.

Finally, to take the gray approximation we integrate (\ref{eq:rt_partial_full}) over $\nu$ from 0 to $\infty$.
For any finite temperature we expect the specific intensity to decay exponentially at sufficiently high frequencies, as in Planck's law, so we can assume that $\nu I_\nu$ must go to zero as $\nu \rightarrow \infty$, and the $\partial/\partial\nu$ term integrates to 0.
As noted previously, $\nu e^\theta_{I}$ and $\nu e^\phi_{I}$ are independent of $\nu$, so the effect of the integration on most terms is simply to replace $I_\nu$ and $j_\nu$ with their frequency integrals $I=\int_0^\infty I_\nu d\nu$ and $j=\int_0^\infty j_\nu d\nu$.
The only complication to this rule is the absorption term, due to its potential frequency dependence.
By defining $\alpha$ such that,
\begin{equation}\label{eq:gray_approx_abs}
    \alpha I \equiv \int^\infty_0 d\nu \alpha_\nu I_\nu,
\end{equation}
we thereby complete the derivation of (\ref{eq:rt_partial_grey}).
Depending on the matter being modeled, it is often difficult or impossible to determine the effective $\alpha$ that satisfies (\ref{eq:gray_approx_abs}) in all cases, and this leads to the errors of the gray approximation.

\section{Spin-weight spherical harmonic decompositions \& operator derivations\label{appendix:swsh_operators}}
First we compute the coefficients of the spherical harmonic decompositions of the constituent angle-dependent terms in (\ref{eq:rt_partial_grey_sw}).
The $\ell \leq 1$ spherical harmonics are\footnote{In this work we adopt the Condon-Shortley phase convention on the spherical harmonics.},
\begin{subequations}\label{eq:l_1_SH}
  \begin{align}
    ~_{0}\mathcal{Y}_0^{0}(\theta, \phi) &= \frac{1}{2}\sqrt{\frac{1}{\pi}} \\
    ~_{0}\mathcal{Y}_1^{-1}(\theta, \phi) &= \frac{1}{2}\sqrt{\frac{3}{2\pi}}\sin{\theta}e^{-i\phi} \\
    ~_{0}\mathcal{Y}_1^{0}(\theta, \phi) &= \frac{1}{2}\sqrt{\frac{3}{\pi}}\cos{\theta} \\
    ~_{0}\mathcal{Y}_1^{1}(\theta, \phi) &= -\frac{1}{2}\sqrt{\frac{3}{2\pi}}\sin{\theta}e^{i\phi}.
  \end{align}
\end{subequations}
The terms in (\ref{eq:theta_phi_def}) can then be decomposed as,
\begin{subequations}\label{eq:n_in_sph_harmonics}
  \begin{align}
    n^{T} &= 1 = 2\sqrt{\pi} ~_{0}\mathcal{Y}_0^0 \\
    n^{X} &= \sqrt{\frac{2\pi}{3}}(_{0}\mathcal{Y}_1^{-1} - ~_{0}\mathcal{Y}_1^{1}) \\
    n^{Y} &= i\sqrt{\frac{2\pi}{3}}(_{0}\mathcal{Y}_1^{-1} + ~_{0}\mathcal{Y}_1^{1}) \\
    n^{Z} &= 2\sqrt{\frac{\pi}{3}} ~_{0}\mathcal{Y}_1^0.
  \end{align}
\end{subequations}
Using the operator definitions (\ref{eq:eth}) and the spin-weight raising and lowering identities (\ref{eq:sYlm}), we can compute the spin weight $\pm 1$ spherical harmonics for $\ell \leq 1$,
\begin{subequations}\label{eq:swsh_s_pm1_l1}
  \begin{align}
    ~_{-1}\mathcal{Y}_1^{-1}(\theta, \phi) &= \frac{1}{4}\sqrt{\frac{3}{\pi}}(\cos{\theta} -1 )e^{-i\phi} \\
    ~_{-1}\mathcal{Y}_1^{0}(\theta, \phi) &= -\frac{1}{2}\sqrt{\frac{3}{2\pi}} \sin{\theta} \\
    ~_{-1}\mathcal{Y}_1^{1}(\theta, \phi) &= -\frac{1}{4}\sqrt{\frac{3}{\pi}}(\cos{\theta} +1 )e^{i\phi} \\
    ~_{1}\mathcal{Y}_1^{-1}(\theta, \phi) &= -\frac{1}{4}\sqrt{\frac{3}{\pi}}(\cos{\theta} +1 )e^{-i\phi} \\
    ~_{1}\mathcal{Y}_1^{0}(\theta, \phi) &= \frac{1}{2}\sqrt{\frac{3}{2\pi}} \sin{\theta} \\
    ~_{1}\mathcal{Y}_1^{1}(\theta, \phi) &= \frac{1}{4}\sqrt{\frac{3}{\pi}}(\cos{\theta} -1 )e^{i\phi}.
  \end{align}
\end{subequations}
Then (\ref{eq:e_omega_def}) become,
\begin{subequations}\label{eq:e_omega_def_swsh}
  \begin{align}
    e^{\sigma}_{X} &= \sqrt{\frac{2\pi}{3}}(~_{-1}\mathcal{Y}_1^{-1} - ~_{-1}\mathcal{Y}_1^1) \\
    e^{\overline{\sigma}}_{X} &= \sqrt{\frac{2\pi}{3}}(~_{1}\mathcal{Y}_1^1 - ~_{1}\mathcal{Y}_1^{-1}) \\
    e^{\sigma}_{Y} &= i\sqrt{\frac{2\pi}{3}}(~_{-1}\mathcal{Y}_1^{-1} + ~_{-1}\mathcal{Y}_1^1) \\
    e^{\overline{\sigma}}_{Y} &= -i\sqrt{\frac{2\pi}{3}}(~_{1}\mathcal{Y}_1^1 + ~_{1}\mathcal{Y}_1^{-1}) \\
    e^{\sigma}_{Z} &= 2\sqrt{\frac{\pi}{3}} ~_{-1}\mathcal{Y}_1^0 \\
    e^{\overline{\sigma}}_{Z} &= -2\sqrt{\frac{\pi}{3}} ~_{1}\mathcal{Y}_1^0.
  \end{align}
\end{subequations}

To derive how the equation governs the spherical harmonic decompositions of intensity, we multiply by each $~_{0}\mathcal{Y}_\ell^m$ and integrate over angle,
\begin{widetext}
\begin{subequations}\label{eq:rt_cov_grey3_integrated}
  \begin{align}
    \partial_{\mu}\left( \int_{S^{2}}~_{0}\mathcal{Y}_{\ell m} n^{\mu} n^{\gamma} \sqrt{-g} I d\Omega \right) &-\sqrt{\frac{1}{2}} \int_{S^{2}} ~_{0}\mathcal{Y}_\ell^m ( \dh(-n^{A}n^{B}\omega^{I}_{AB}\nu e^{\sigma}_{I} n^{\gamma} \sqrt{-g} I ) + \overline{\dh}(-n^{A}n^{B}\omega^{I}_{AB}\nu e^{\overline{\sigma}}_{I} n^{\gamma} \sqrt{-g} I )) d\Omega \\
    &= \int_{S^{2}} ~_{0}\mathcal{Y}_\ell^m n^{\gamma} \sqrt{-g} j d\Omega - \int_{S^{2}} ~_{0}\mathcal{Y}_\ell^m \alpha n^{\gamma} \sqrt{-g} I d\Omega.
  \end{align}
\end{subequations}
\end{widetext}
This can be simplified by adopting the notation (\ref{eq:decomp_notation}), and using the fact that $\omega^I_{AB}$ have no dependence on angle or momentum to move them outside the differential operators,
\begin{widetext}
\begin{subequations}\label{eq:rt_cov_grey_decomp}
  \begin{align}
    \partial_{\mu}\left( {\left[ n^{\mu} n^{\gamma} \sqrt{-g} I \right]}_{\ell m} \right) &- \omega^{I}_{AB} \sqrt{\frac{1}{2}} {\left[  \dh(-n^{A}n^{B}\nu e^{\sigma}_{I} n^{\gamma} \sqrt{-g} I ) + \overline{\dh}(-n^{A}n^{B}\nu e^{\overline{\sigma}}_{I} n^{\gamma} \sqrt{-g} I ) \right]}_{\ell m} \\
    &= {\left[n^{\gamma} \sqrt{-g} j \right]}_{\ell m} - {\left[ \alpha n^{\gamma} \sqrt{-g} I \right]}_{\ell m}.
  \end{align}
\end{subequations}
\end{widetext}
We now need to express the bracketed terms in (\ref{eq:rt_cov_grey_decomp}) in terms of the coefficients of the variable we wish to evolve, $[n^t n^t \sqrt{-g} I]_{\ell m}$.
All these terms feature products of two or more angle-dependent terms.
Consider angle-dependent functions $~_{s_1}f$ and $~_{s_2}g$, of spin-weights $s_1$ and $s_2$, respectively.
If we know the spin-weighted spherical harmonic decompositions of both, and they are both zero for all harmonics in orbitals above some $\ell_\mathrm{max}$, then for any $s_3, \ell_3, m_3$ we can extract the $~_{s_3}\mathcal{Y}^{m_3}_{\ell_3}$ component of $~_{s_1}f ~_{s_2}g$ as,
\begin{widetext}
\begin{subequations}\label{eq:swsh_prod}
  \begin{align}
    ~_{s_3}[~_{s_1}f ~_{s_2}g]_{\ell_3 m_3} &\equiv \int_{S^2} ~_{s_3}\overline{\mathcal{Y}}^{m_3}_{\ell_3} \left( \sum^{\ell_\mathrm{max}}_{\ell_1 = |s_1|} \sum_{m_1=-\ell_1}^{\ell_1} ~_{s_1}f_{\ell_1 m_1} ~_{s_1}\mathcal{Y}^{m_1}_{\ell_1} \right) \left( \sum^{\ell_\mathrm{max}}_{\ell_2 = |s_2|} \sum_{m_2=-\ell_2}^\ell ~_{s_2}g_{\ell_2 m_2} ~_{s_2}\mathcal{Y}^{m_2}_{\ell_2} \right) d\Omega \\
    &= \sum^{\ell_\mathrm{max}}_{\ell_1 = |s_1|} \sum_{m_1=-\ell_1}^{\ell_1} \sum^{\ell_\mathrm{max}}_{\ell_2 = |s_2|} \sum_{m_2=-\ell_2}^{\ell_2} ~_{s_1}f_{\ell_1 m_1} \left( \int_{S^2} ~_{s_3}\overline{\mathcal{Y}}^m_\ell ~_{s_1}\mathcal{Y}^{m_1}_{\ell_1} ~_{s_2}\mathcal{Y}^{m_2}_{\ell_2} d\Omega \right) ~_{s_2}g_{\ell_2 m_2}.
  \end{align}
\end{subequations}
\end{widetext}
If we were to extract all $\ell, m$ components of the product for some spin-weight $s_3$ via the operation in (\ref{eq:swsh_prod}), then the result can be expressed as a standard matrix multiplication by defining $~_{s_2}\vec{g} \equiv ~_{s_2}g_{\ell m}$ and,
\begin{equation}
\label{eq:f_mul_mat}
\begin{split}&\phantom{.}_{s_3}\overleftrightarrow{[_{s_1}f]} \equiv \\
                                                             &\sum_{\ell_1 = |s_1|}^{\ell_\mathrm{max}} \sum_{m_1 = -\ell_1}^{\ell_1} \phantom{.}_{s_1}f_{\ell_1 m_1} \int_{S^2} \phantom{.}_{s_3}\overline{\mathcal{Y}}^m_\ell \phantom{.}_{s_1}\mathcal{Y}^{m_1}_{\ell_1} \phantom{.}_{s_2}\mathcal{Y}^{m_2}_{\ell_2} d\Omega.
                                                               \end{split}
\end{equation}
Then (\ref{eq:swsh_prod}) is,
\begin{equation}
\label{eq:f_mul_mat_times_g}
~_{s_3}[~_{s_1}f ~_{s_2}g]_{\ell m} = ~_{s_3}\overleftrightarrow{[~_{s_1}f]} \cdot ~_{s_2}\vec{g}.
\end{equation}
By plugging any of the sets of coefficients from (\ref{eq:n_in_sph_harmonics}) or (\ref{eq:e_omega_def_swsh}) into $~_{s_1}f_{\ell_1 m_1}$ and $~_{s_2}g_{\ell_2 m_2}$ in (\ref{eq:f_mul_mat_times_g}) we can derive the spin-weighted spherical harmonic coefficients of the products of these terms.
Repeating this process with the derived coefficients, we can ultimately derive the spin-weighted spherical harmonic decompositions of every combination of $n^A$, $e^\sigma_{I}$, and $e^{\overline{\sigma}}_{I}$ that appears in (\ref{eq:rt_cov_grey_decomp}).
Whenever any of these terms multiplies the evolved variable $n^t n^t \sqrt{-g} I$, we can plug its coefficients into $~_{s_1}f_{\ell_1 m_1}$ in (\ref{eq:f_mul_mat}) to derive the effective operator acting upon $[ n^t n^t \sqrt{-g} I]_{\ell m}$ that accounts for the term.
To fully evaluate (\ref{eq:f_mul_mat}) we use the following formula for the spin-weighted spherical harmonic triple-product integral\footnote{The alternating sign terms $(-1)^{s_3}(-1)^{m_3}$ arise because we take the complex conjugate of the first harmonic.},
\begin{equation}\label{eq:product_decomp_2}
  \begin{aligned}
    & \int_{S^2} ~_{s_3}\overline{\mathcal{Y}}^{m_3}_{\ell_3} ~_{s_{1}}\mathcal{Y}_{\ell_{1}}^{m_{1}} ~_{s_{2}}\mathcal{Y}_{\ell_{2}}^{m_{2}} d\Omega \\
    &= (-1)^{s_{3}}(-1)^{m_{3}} \sqrt{\frac{(2\ell_{1}+1)(2\ell_{2}+1)(2\ell_3+1)}{4\pi}}\\
    &\hphantom{=}\begin{pmatrix}
      \ell_{1} & \ell_{2} & \ell_3 \\
      -s_{1} & -s_{2} & s_{3}
    \end{pmatrix}
    \begin{pmatrix}
    \ell_{1} & \ell_{2} & \ell_3 \\
    m_{1} & m_{2} & -m_{3}
  \end{pmatrix}.
  \end{aligned}
\end{equation}
The final two terms are Wigner 3$j$ symbols, denoted as,
\begin{equation}
\label{eq:wigner3j}
\begin{pmatrix}
  j_1 & j_2 & j_3 \\
  m_1 & m_2 & m_3
\end{pmatrix}.
\end{equation}
These have well known symmetries and each can be computed exactly as square roots of rational numbers by algorithms available in many computer algebra packages.
The Wigner 3$j$ symbols are zero whenever the bottom row in (\ref{eq:wigner3j}) does not sum to zero, and this implies that $m_3 = m_1 + m_2$ and $s_3 = s_1 + s_2$ whenever (\ref{eq:product_decomp_2}) is not zero.

Finally, the effect of $\dh$ and $\overline{\dh}$ can be deduced from the raising and lowering identities (\ref{eq:sYlm}).
The argument of $\dh$ is spin-weight $-1$, and $\dh$ raises it to spin-weight 0, while $\overline{\dh}$ acts to lower its spin-weight $+1$ argument to 0 as well.
If, for simplicity, we denote the $-n^A n^B \nu e^\sigma_{I}$  and $-n^A n^B \nu e^{\overline{\sigma}}_{I}$ as $~_{-1}f$ and $~_{+1}f$, and the spin-weight 0 term they act on as $g$, then the $\dh$ and $\overline{\dh}$ terms become the following operator matrices,
\begin{subequations}\label{eq:edth_ops_matform}
\begin{align}
  \overleftrightarrow{[\dh{~_{-1}f}]} \cdot \vec{g} &\equiv ~_0[\dh{(~_{-1}f ~ g)}]_{\ell m} \nonumber \\
                                                       &= \sqrt{(\ell+1)\ell} ~_{-1}[~_{-1}f ~ g]_{\ell m} \\
  \overleftrightarrow{[\overline{\dh}{~_{+1}f}]} \cdot \vec{g} &\equiv ~_0[\overline{\dh}{(~_{+1}f ~ g)}]_{\ell m} \nonumber \\
                                                       &= -\sqrt{(\ell+1)\ell} ~_{+1}[~_{+1}f ~ g]_{\ell m}.
\end{align}
\end{subequations}

Now, writing the evolved variable as,
\begin{equation}
  \label{eq:U_def}
  \vec{U} \equiv [n^t n^t \sqrt{-g} I]_{\ell m},
\end{equation}
we can define the flux and source operators from (\ref{eq:rt_standard_flux_cons_form}) as,
\begin{subequations}\label{eq:rt_flux_and_source_defs}
  \begin{align}
    \vec{F}^i(\vec{U}) &\equiv [n^i n^t \sqrt{-g} I]_{\ell m} = \frac{1}{n^t} \overleftrightarrow{n^i} \cdot \vec{U} \nonumber \\
    &= \frac{1}{n^t} e^i_{A} \overleftrightarrow{n^A} \cdot \vec{U} \label{eq:flux_op_def}\\
    \vec{S}_\Gamma(\vec{U}) &\equiv -\Gamma^t_{\mu \rho} [n^\mu n^\rho I \sqrt{-g}]_{\ell m} = -\frac{\Gamma^t_{\mu \rho}}{(n^t)^2} \overleftrightarrow{n^\mu n^\rho} \cdot \vec{U} \nonumber \\
    &= -\frac{\Gamma^t_{\mu \rho}}{(n^t)^2} e^\mu_{A} e^\rho_{B} \overleftrightarrow{n^A n^B} \cdot \vec{U} \label{eq:christoffel_op_def} \\
    \vec{S}_\mathrm{mat}(\vec{U}) &\equiv [n^{t}\sqrt{-g}j]_{\ell m} - [ \alpha n^{t} \sqrt{-g} I]_{\ell m} \nonumber \\
    &= n^{t}\sqrt{-g}\vec{j} - \frac{1}{n^t}\overleftrightarrow{\alpha} \cdot \vec{U}, \label{eq:matter_op_def}
  \end{align}
\end{subequations}
and,
\begin{equation}
\label{eq:fictitious_force_op}
\begin{aligned}
  &\vec{S}_{ff}(\vec{U}) \equiv \\
  &-\frac{\omega^I_{AB}}{n^t} \sqrt{\frac{1}{2}} (\overleftrightarrow{[\dh (n^A n^B \nu e^\sigma_{I})]} + \overleftrightarrow{[\overline{\dh} (n^A n^B \nu e^{\overline{\sigma}}_{I})]}) \cdot \vec{U}.
\end{aligned}
\end{equation}
With these operators thus defined, we may compactly express (\ref{eq:rt_cov_grey_decomp}) in standard flux conservative form as (\ref{eq:rt_standard_flux_cons_form}).

It is important to note that all the operators in (\ref{eq:rt_flux_and_source_defs}) and (\ref{eq:fictitious_force_op}) posses $1/n^t$ terms.
Strictly speaking, these terms should be written as $\overleftrightarrow{1/n^t} = (\overleftrightarrow{n^t})^{-1}$, since products with angle-varying quantities become operators in our formalism.
However, $(\overleftrightarrow{n^t})^{-1}$ turn out to be problematic: their matrices are dense in general, and at finite $\ell_\mathrm{max}$ they can be hard to accurately compute, becomming ill-defined in extreme cases.
It is best to avoid them.
Using the tetrad we have $\overleftrightarrow{n^\mu} = e^\mu_{A}\overleftrightarrow{n^A}$.
Since $n^T = 1$ by construction, then by choosing the tetrad $\mathbf{e}_{A}$ such that $\overleftrightarrow{n^t} = e^t_{A}\overleftrightarrow{n^A} = e^t_{T} n^T = e^t_{T}$, we can ensure that $n^t$ doesn't vary with angle, greatly simplifying the operators.
Therefore, we will always choose a tetrad gauge such that,
\begin{equation}
\label{eq:tetrad_frame_condition}
e^t_{I} = 0,
\end{equation}
ensuring that $1/n^t$ is a simple scalar.

With this choice of tetrad made, the final expressions of the operators (\ref{eq:flux_op_def}), (\ref{eq:christoffel_op_def}), and (\ref{eq:fictitious_force_op}) all have the variations over space and time collected into scalar coefficients that multiply fixed sub-operators\footnote{In order to do the same for (\ref{eq:matter_op_def}) we would need explicit expressions for the absorption term $\alpha$ and emission term $j$. However, the focus of this paper is radiation transport in vacuum, where $\vec{S}_\mathrm{mat}=0$, and so we defer discussion of the matter interaction operator implementation to future work.}.
These formulations make implementing the operators simple, since the fixed sub-operator matrices can easily be pre-computed and then at runtime the result of applying each pre-computed matrix to $\vec{U}$ can be weighted by the local values of the scalar coefficients and added to produce the full term.

Finally, although the derivation here has used complex spherical harmonics, now that the vector (\ref{eq:U_def}) and operators (\ref{eq:rt_flux_and_source_defs}) \& (\ref{eq:fictitious_force_op}) have been defined, there is nothing stopping us from transforming them into a different basis.
Since the radiation pattern is real-valued, using complex spherical harmonics complicates the implementation, and it also turns out that the operators are much more efficient to apply if we use the basis of the \textit{real} spherical harmonics.
These functions are purely real, but share all other important properties of the complex spherical harmonics.
In terms of the complex spherical harmonics the real spherical harmonics are,
\begin{equation}
  \label{eq:real_sph_def}
    Y_{\ell m}(\theta, \phi) \equiv \begin{cases}
        \frac{i}{\sqrt{2}}(\mathcal{Y}_\ell^{m}(\theta, \phi) - (-1)^m \mathcal{Y}_\ell^{-m}(\theta, \phi)), & m < 0\\
        \mathcal{Y}_\ell^0(\theta, \phi), & m=0\\
        \frac{1}{\sqrt{2}}(\mathcal{Y}_\ell^{-m}(\theta, \phi) + (-1)^m \mathcal{Y}_\ell^{m}(\theta, \phi)), & m > 0.
    \end{cases}
\end{equation}
The fact that the functions defined in this way are purely real can be shown from the identity $\overline{\mathcal{Y}_\ell^m}(\theta, \phi) = (-1)^m\mathcal{Y}_\ell^{-m}(\theta, \phi)$ for complex spherical harmonics with the Condon-Shortley phase.
For example, the real spherical harmonics for $\ell \leq 1$ are,
\begin{subequations}\label{eq:l_1_real_SH}
  \begin{align}
    Y_{0 \hphantom{+}0}(\theta, \phi) &= \frac{1}{2}\sqrt{\frac{1}{\pi}}  \\
    Y_{1 -1}(\theta, \phi) &= \frac{1}{2}\sqrt{\frac{3}{\pi}} \sin(\theta) \sin(\phi) \\
    Y_{1 \hphantom{+}0}(\theta, \phi) &= \frac{1}{2}\sqrt{\frac{3}{\pi}} \cos(\theta) \\
    Y_{1 +1}(\theta, \phi) &= \frac{1}{2}\sqrt{\frac{3}{\pi}} \sin(\theta) \cos(\phi).
  \end{align}
\end{subequations}
In this basis, the decomposition of $n^A$ is just,
\begin{subequations}\label{eq:n_in_real_sph_harmonics}
  \begin{align}
    n^{T} &= 1 = 2\sqrt{\pi} Y_{0 0} \\
    n^{X} &= 2\sqrt{\frac{\pi}{3}} Y_{1 +1} \\
    n^{Y} &= 2\sqrt{\frac{\pi}{3}} Y_{1 \hphantom{+}0} \\
    n^{Z} &= 2\sqrt{\frac{\pi}{3}} Y_{1 -1}.
  \end{align}
\end{subequations}
From (\ref{eq:n_in_real_sph_harmonics}) one can derive especially simple relationships between the $\ell \leq 2$ real harmonics and the angle-averaged 4-momentum and stress-energy components.
More generally, given a spherical harmonic decomposition in the complex basis, $a^m_\ell$, it is straightforward to show that the corresponding decomposition in the real basis is,
\begin{equation}
  \label{eq:to_real_sph}
    A_{\ell m} = \begin{cases}
        \frac{-i}{\sqrt{2}}(a^{m}_{\ell} - (-1)^{m} a^{-m}_{\ell}), & m < 0\\
        a^0_{\ell}, & m=0\\
        \frac{1}{\sqrt{2}}(a^{-m}_{\ell} + (-1)^{m} a^{m}_{\ell}), & m > 0.
    \end{cases}
\end{equation}
The reverse transformation is,
\begin{equation}
  \label{eq:from_real_sph}
    a^m_\ell = \begin{cases}
        \frac{1}{\sqrt{2}}(A_{\ell -m} + i A_{\ell m}), & m < 0\\
        A_{\ell 0}, & m=0\\
        \frac{(-1)^m}{\sqrt{2}}(A_{\ell m} - i A_{\ell -m}), & m > 0.
    \end{cases}
\end{equation}
By sandwiching all the operators defined above between (\ref{eq:from_real_sph}) and (\ref{eq:to_real_sph}), we can convert them to the real spherical harmonic basis, which is what we will use in the implementation of our radiation transport code.

\section{Proof that $P_L U P_L \succeq 0$ implies the WEC for $L\geq1$\label{appendix:wec_proof}}
The $P_1 U P_1$ matrix and stress-energy tensor are,
\begin{widetext}
\begin{equation}\label{eq:Pl_U_Pl_L1_mat}
  P_1 U P_1 = \left[\begin{matrix}\frac{U_{0,0}}{2 \sqrt{\pi}} & \frac{U_{1,-1}}{2 \sqrt{\pi}} & \frac{U_{1,0}}{2 \sqrt{\pi}} & \frac{U_{1,1}}{2 \sqrt{\pi}}\\
    \frac{U_{1,-1}}{2 \sqrt{\pi}} & \frac{5 U_{0,0} - \sqrt{5} U_{2,0} - \sqrt{15} U_{2,2}}{10 \sqrt{\pi}} & \frac{\sqrt{15} U_{2,-1}}{10 \sqrt{\pi}} & \frac{\sqrt{15} U_{2,-2}}{10 \sqrt{\pi}}\\
    \frac{U_{1,0}}{2 \sqrt{\pi}} & \frac{\sqrt{15} U_{2,-1}}{10 \sqrt{\pi}} & \frac{\frac{U_{0,0}}{2} + \frac{\sqrt{5} U_{2,0}}{5}}{\sqrt{\pi}} & \frac{\sqrt{15} U_{2,1}}{10 \sqrt{\pi}}\\
    \frac{U_{1,1}}{2 \sqrt{\pi}} & \frac{\sqrt{15} U_{2,-2}}{10 \sqrt{\pi}} & \frac{\sqrt{15} U_{2,1}}{10 \sqrt{\pi}} & \frac{5 U_{0,0} - \sqrt{5} U_{2,0} + \sqrt{15} U_{2,2}}{10 \sqrt{\pi}}\end{matrix}\right]
\end{equation}
\begin{equation}\label{eq:stress_energy_U}
    T^{A B} = \left[\begin{matrix}2 \sqrt{\pi} U_{0,0} & \frac{2 \sqrt{3} \sqrt{\pi} U_{1,-1}}{3} & \frac{2 \sqrt{3} \sqrt{\pi} U_{1,0}}{3} & \frac{2 \sqrt{3} \sqrt{\pi} U_{1,1}}{3}\\
    \frac{2 \sqrt{3} \sqrt{\pi} U_{1,-1}}{3} & \frac{2 \sqrt{\pi} \left(5 U_{0,0} - \sqrt{5} U_{2,0} - \sqrt{15} U_{2,2}\right)}{15} & \frac{2 \sqrt{15} \sqrt{\pi} U_{2,-1}}{15} & \frac{2 \sqrt{15} \sqrt{\pi} U_{2,-2}}{15}\\
    \frac{2 \sqrt{3} \sqrt{\pi} U_{1,0}}{3} & \frac{2 \sqrt{15} \sqrt{\pi} U_{2,-1}}{15} & \frac{2 \sqrt{\pi} \left(5 U_{0,0} + 2 \sqrt{5} U_{2,0}\right)}{15} & \frac{2 \sqrt{15} \sqrt{\pi} U_{2,1}}{15}\\
    \frac{2 \sqrt{3} \sqrt{\pi} U_{1,1}}{3} & \frac{2 \sqrt{15} \sqrt{\pi} U_{2,-2}}{15} & \frac{2 \sqrt{15} \sqrt{\pi} U_{2,1}}{15} & \frac{2 \sqrt{\pi} \left(5 U_{0,0} - \sqrt{5} U_{2,0} + \sqrt{15} U_{2,2}\right)}{15}\end{matrix}\right].
\end{equation}
\end{widetext}
The components of these two objects are strikingly similar (in this section we write the spacetime basis components in an unusual order, $T, Y, Z, X$, to make this clearer).

A shorthand notation will allow the differences between these two objects to be succinctly expressed.
Define,
\begin{subequations}
  \begin{align}
    a &\equiv \frac{U_{0,0}}{2 \sqrt{\pi}}\\
    \mathbf{B} &\equiv \left[\begin{matrix} \frac{U_{1,-1}}{2 \sqrt{\pi}} & \frac{U_{1,0}}{2 \sqrt{\pi}} & \frac{U_{1,1}}{2 \sqrt{\pi}} \end{matrix}\right]
  \end{align}
\end{subequations}
Then, (\ref{eq:Pl_U_Pl_L1_mat}) can be rewritten as,
\begin{equation}
  P_1 U P_1 = \left[\begin{array}{c|ccc} a &  & \mathbf{B} & \\
    \midrule
     &  &  & \\
    \mathbf{B}^T & & \mathbf{D} & \\
     & & & \end{array}\right],
\end{equation}
where $\mathbf{D}$ is the bottom-right corner of $P_1 U P_1$ from (\ref{eq:Pl_U_Pl_L1_mat}).
With these terms we may write (\ref{eq:stress_energy_U}) as,
\begin{equation}
  T^{A B} = \left[\begin{array}{c|ccc} 4 \pi a & & \frac{4 \pi}{\sqrt{3}}\mathbf{B} & \\
    \midrule
     &  &  & \\
    \frac{4 \pi}{\sqrt{3}}\mathbf{B}^T & & \frac{4 \pi}{3} \mathbf{D} & \\
     & & & \end{array}\right].
\end{equation}
Now, $P_1 U P_1 \succeq 0$ is equivalent to the statement that,
\begin{equation}\label{eq:x_M_x_prod}
  x^T (P_1 U P_1) x \geq 0, \forall \vec{x} \in \mathbb{R}^4.
\end{equation}
On the other hand, in order to show that $T^{AB}$ obeys WEC, we must show that,
\begin{equation}
  u_A T^{AB} u_B \geq 0, \forall \text{ timelike 4-vectors } u^A.
\end{equation}
For any given 4-velocity $u^A$, we can expand this as,
\begin{equation}\label{eq:wec_expanded}
  \begin{split}
    &u_{A} T^{A B} u_{B} =\\
    &4 \pi a (u_T)^2 + 2 u_T \frac{4 \pi}{\sqrt{3}} \left[\begin{matrix} u_Y & u_Z & u_X \end{matrix}\right] \mathbf{B}^T \\
    &+ \left[\begin{matrix} u_Y & u_Z & u_X \end{matrix}\right] \frac{4 \pi}{3} \mathbf{D} \left[\begin{matrix} u_Y & u_Z & u_X \end{matrix}\right]^T,
  \end{split}
\end{equation}

Our goal is now to construct a lower bound to this that is guaranteed to be non-negative for any timelike $u^A$.

The key is to note that (\ref{eq:x_M_x_prod}) holds for \textit{any} $\vec{x}$, so we will try to find an $\vec{x}$ that turns (\ref{eq:x_M_x_prod}) into the lower bound we need for any given $u^A$.
First, choose $\vec{x}$ such that the last three components match the 4-velocity components: $\vec{x} = (x_0, u_Y, u_Z, u_X)$.
Then applying that to (\ref{eq:x_M_x_prod}) we get,
\begin{equation}
  \begin{split}
    x^T (P_1 U P_1) x &= a (x_0)^2 + 2 x_0 \left[\begin{matrix} x_1 & x_2 & x_3 \end{matrix}\right] \mathbf{B}^T \\
    &+ \left[\begin{matrix} x_1 & x_2 & x_3 \end{matrix}\right] \mathbf{D} \left[\begin{matrix} x_1 & x_2 & x_3 \end{matrix}\right]^T\\
                      &= a (x_0)^2 + 2 x_0 \left[\begin{matrix} u_Y & u_Z & u_X \end{matrix}\right] \mathbf{B}^T \\
    &+ \left[\begin{matrix} u_Y & u_Z & u_X \end{matrix}\right] \mathbf{D} \left[\begin{matrix} u_Y & u_Z & u_X \end{matrix}\right]^T.
  \end{split}
\end{equation}

A natural thing to do is to multiply this by $\frac{4 \pi}{3}$ so that the final term matches that in (\ref{eq:wec_expanded}). Then $P_1 U P_1 \succeq 0$ implies,
\begin{equation}
  \begin{split}
    0 &\leq \frac{4 \pi}{3} a (x_0)^2 + 2 x_0 \frac{4 \pi}{3} \left[\begin{matrix} u_Y & u_Z & u_X \end{matrix}\right] \mathbf{B}^T \\
    &+ \left[\begin{matrix} u_Y & u_Z & u_X \end{matrix}\right] \frac{4 \pi}{3} \mathbf{D} \left[\begin{matrix} u_Y & u_Z & u_X \end{matrix}\right]^T.
    \end{split}
\end{equation}
Next we must pick a value for $x_0$. For any choice of the spatial components $u_I$, the time component of the timelike 4-velocity will be,
\begin{equation}
  \begin{split}
    -1 &= u^A u_A = -(u_T)^2 + (u_X)^2 + (u_Y)^2 + (u_Z)^2\\
    &\implies u_T = -\sqrt{1 + (u_X)^2 + (u_Y)^2 + (u_Z)^2},
  \end{split}
\end{equation}
where the negative root must be chosen in order for the 4-velocity vector to be future-directed.

Now, if we choose $x_0 = \sqrt{3} u_T$, with $u_T$ computed from $u_I$ as above, then the expression becomes,
\begin{equation}
  \begin{split}
    0 &\leq \frac{4 \pi}{3} a (\sqrt{3} u_T)^2 \\
      &\hphantom{\leq} + 2 \sqrt{3} u_T \frac{4 \pi}{3} \left[\begin{matrix} u_Y & u_Z & u_X \end{matrix}\right] \mathbf{B}^T \\
      &+ \left[\begin{matrix} u_Y & u_Z & u_X \end{matrix}\right] \frac{4 \pi}{3} \mathbf{D} \left[\begin{matrix} u_Y & u_Z & u_X \end{matrix}\right]^T\\
      &\phantom{\leq} = 4 \pi a (u_T)^2 + 2 u_T \frac{4 \pi}{\sqrt{3}} \left[\begin{matrix} u_Y & u_Z & u_X \end{matrix}\right] \mathbf{B}^T \\
      &+ \left[\begin{matrix} u_Y & u_Z & u_X \end{matrix}\right] \frac{4 \pi}{3} \mathbf{D} \left[\begin{matrix} u_Y & u_Z & u_X \end{matrix}\right]^T\\
      &\phantom{\leq} = u_A T^{AB} u_B,
  \end{split}
\end{equation}
where the last line comes from comparing this to (\ref{eq:wec_expanded}). $P_L U P_L \succeq 0$ for any $L \geq 1$ implies that it is true for $L=1$, we have thus proven that,
\begin{equation}
  \begin{split}
    P_L U P_L \succeq 0 &\text{ for } L \geq 1 \\
    &\implies T^{AB} \text{ of } U \text{ satisfies the WEC. }
    \end{split}
\end{equation}

\section{Angular convergence rate bounds\label{appendix:ang_convergence_bounds}}
Convergent asymptotic bounds on the error of $FP_N$ schemes in flat space were proven by~\cite{frank_convergence_2016}, where they show that if the exact solution of the intensity satisfies,
\begin{subequations}\label{eq:convergence_reg_props}
\begin{align}
I(t, x, y, z, \theta, \phi) &\in C^0([0, T]; L^2(\mathbb{R}^3; H^q(\mathbb{S}^2)))\\
  \partial_i I(t, x, y, z, \theta, \phi) &\in C^0([0, T]; L^2(\mathbb{R}^3; H^r(\mathbb{S}^2))) \notag \\
                            &\hphantom{====} \forall i\in\{1, 2, 3\},
\end{align}
\end{subequations}
then the asymptotic convergence rate of an $FP_N$ scheme approximating this solution is bounded to be,
\begin{equation}
  \label{eq:loose_rate_bounds}
\begin{split}
  &{||I_\mathrm{exact}(t,\cdot,\cdot,\cdot) - I_{FP_N(\ell_\mathrm{max})}(t,\cdot,\cdot,\cdot)||}_{L^2(\mathbb{R}^3;L^2(\mathbb{S}^2))}\\
  &\sim \begin{cases}
(\ell_\mathrm{max})^{-(\mathrm{min}{(q, r)})}, &\text{zero filter strength,}\\
(\ell_\mathrm{max})^{-(\mathrm{min}{(q-\frac{1}{2}, r, \zeta)})}, &\text{any finite filter strength.}
\end{cases}
  \end{split}
\end{equation}
Here $\zeta$ is the order of the filter, which is the rate at which the filter opacity at $\ell=1$ goes to zero as $\ell_\mathrm{max} \rightarrow \infty$.
$H^q(\mathbb{S}^2)$ and $H^r(\mathbb{S}^2)$ denote the set of functions on the 2-sphere with well-defined Sobolev norms of orders $q$ and $r$, respectively.
The Sobolev norm of function $f$ on the domain $\mathbb{S}^2$ is,
\begin{equation}
\label{eq:sobolev_norm}
||f||_{H^q(\mathbb{S}^2)} = \sqrt{\sum_{|\mathbf{n}|\leq q} \int_{\mathbb{S}^2} |D^\mathbf{n} f(\Omega)|^2 d \Omega},
\end{equation}
where $\mathbf{n}$ here is a multi-index and $|\mathbf{n}| = n_1 + n_2 + \cdots + n_i$ and $D$ is a differential operator in the domain $\mathbb{S}^2$.
Therefore, $||f||_{H^q(\mathbb{S}^2)}$ is well-defined if the $L^2$ norm of every combination of derivatives with respect to positions on $\mathbb{S}^2$ up to order $q$ is well-defined.
So $f \in H^q(\mathbb{S}^2)$ is a family of regularity conditions that can be slightly weaker than demanding continuity.

In another proof~\cite{frank_convergence_2016}, a sharper bound on the convergence rates is shown to hold if the spherical harmonic coefficients of the exact solution and its spatial gradient can be shown to go to zero at known rates as $\ell \rightarrow \infty$.
Instead of considering the Sobolev spaces, we may define effective $q$ and $r$ values via,
\begin{subequations}\label{eq:q_and_r_est}
\begin{align}
q &\approx -\frac{\log(B_{\ell_1}) - \log(B_{\ell_2})}{\log(\ell_1) - \log(\ell_2)} - \frac{1}{2}\\
r &\approx -\frac{\log(D_{\ell_1}) - \log(D_{\ell_2})}{\log(\ell_1) - \log(\ell_2)} - \frac{1}{2},
\end{align}
\end{subequations}
where,
\begin{subequations}\label{eq:orbital_amp_norms}
\begin{align}
B_\ell &\equiv \sqrt{\sum_{m=-\ell}^\ell I_{\mathrm{exact},\ell m}^2} \\
D_\ell &\equiv \sqrt{\sum_{i=1}^3 \left| \sum_{m=-\ell}^\ell \partial_i I_{\mathrm{exact},\ell m}^2 \right| }.
\end{align}
\end{subequations}
Given these falloff conditions and the associated effective $q$ and $r$, the convergence rate obeys the following slightly sharper bound,
\begin{equation}
  \label{eq:sharp_rate_bounds}
  \begin{split}
    ||I_\mathrm{exact}(t,\cdot,\cdot,\cdot) &- I_{FP_N(\ell_\mathrm{max})}(t,\cdot,\cdot,\cdot)||_{L^2(\mathbb{R}^3;L^2(\mathbb{S}^2))} \\
                                             &\sim (\ell_\mathrm{max})^{-(\mathrm{min}{(q, r+\frac{1}{2}, \zeta)})}.
  \end{split}
\end{equation}

Our equations differ substantially from the flat space $FP_N$ schemes for which these bounds were proven.
However, we do not expect the modifications and new terms to alter the leading-order error terms in the proofs of~\cite{frank_convergence_2016}, so the bounds should still hold.
For a more detailed justification, see 7.3.2 of~\cite{wessel_numerical_2026}.

\FloatBarrier
\bibliography{Paper}

\end{document}